\documentclass[pdflatex,sn-mathphys-num,iicol]{sn-jnl}
\AtBeginDocument{\ifdefined\hypersetup\hypersetup{pdftitle={Contrastive Embedding Density Estimation with Locality Sensitive Hashing for Triggering, Targeted and General Searches at the HL-LHC},pdfauthor={Amir Farbin},pdfsubject={}}\fi}
\input{glyphtounicode}\pdfgentounicode=1
\usepackage{graphicx}
\newbox\placedbox\let\origincludegraphics\includegraphics%
\renewcommand{\includegraphics}[2][]{\setbox\placedbox=\hbox{\origincludegraphics[#1]{#2}}\typeout{PLACED #2 \the\wd\placedbox\space x \the\ht\placedbox}\leavevmode\box\placedbox}%
\usepackage{multirow}
\usepackage{amsmath,amssymb,amsfonts}
\usepackage{amsthm}
\usepackage{mathrsfs}
\usepackage[title]{appendix}
\usepackage{xcolor}
\usepackage{textcomp}
\usepackage{manyfoot}
\usepackage{booktabs}
\usepackage{url}

\AtBeginDocument{}%
\usepackage{array}
\definecolor{placeholderred}{rgb}{0.63,0,0}
\newlength{\alw}%
\newcommand{\ALi}[2]{\settowidth{\alw}{#1}\makebox[\alw][r]{#2}}\newcommand{\ALd}[2]{\settowidth{\alw}{#1}\makebox[\alw][l]{#2}}
\newlength{\alww}\newcommand{\ALw}[2]{\settowidth{\alww}{#1}\makebox[\alww][l]{#2}}\newcommand{\ALr}[2]{\settowidth{\alww}{#1}\makebox[\alww][r]{#2}}\newcommand{\ALwb}[2]{\settowidth{\alww}{\boldmath\bfseries #1}\makebox[\alww][l]{#2}}\newcommand{\ALc}[2]{\settowidth{\alw}{#1}\makebox[\alw][c]{#2}}\newcommand{\ALcb}[2]{\settowidth{\alw}{\boldmath\bfseries #1}\makebox[\alw][c]{#2}}\newcommand{\ALib}[2]{\settowidth{\alw}{\boldmath\bfseries #1}\makebox[\alw][r]{#2}}\newcommand{\ALdb}[2]{\settowidth{\alw}{\boldmath\bfseries #1}\makebox[\alw][l]{#2}}
\makeatletter
\newcommand{\famlabel}[1]{\begingroup\edef\@currentlabel{\arabic{table}}\label{#1}\endgroup}
\makeatother
\newcommand{\firstref}[1]{\label{fr:#1}}\newcommand{\placemark}[1]{\label{at:#1}}
\newcommand{\runin}[2]{\par\refstepcounter{subsubsection}\label{#1}\textbf{\thesubsubsection\ #2}\ }

\usepackage{dblfloatfix}

\providecommand{\ALtwo}[3]{\leavevmode\setbox0\hbox{#1}\vtop{\baselineskip=8pt\copy0\hbox to \wd0{\hfill\fontsize{6}{7}\selectfont #3}}}
\begin{document}

\title{Contrastive Embedding Density Estimation with Locality Sensitive Hashing for Triggering, Targeted and General Searches at the HL-LHC}

\author*[1]{\fnm{Amir} \sur{Farbin}}\email{afarbin@uta.edu}
\affil[1]{\orgdiv{Department of Physics}, \orgname{University of Texas at Arlington}, \orgaddress{\city{Arlington}, \state{Texas} \postcode{76019}, \country{USA}}}

\abstract{We propose density hashing, locality sensitive hashing in a contrastive embedding trained on simulated signal and background, for triggering and searches at the HL-LHC. As a trigger, the Density Hash Trigger (DHT) runs novelty lines, which keep the events where the background density, counted from the stream, is lowest, and targeted lines, which compare that density with a model of signals. We find in HL-LHC simulation that an anomaly trigger has more to gain at the high-level trigger (HLT) than at Level-1. There, at a small fixed rate beyond the standard trigger, the DHT's novelty lines add a large and significant share of the signal of processes never used in training, far more than loosening the standard trigger to the same rate. Its targeted lines come close to a targeted supervised classifier. Hashing gains most on the embedding, less on a classifier's output at small budgets, and even on the standard trigger's own quantities beats loosening the cuts. It is competitive with other density estimators, at about a microsecond per event. Offline, the events the DHT adds strengthen searches for some signals. Its counts are a compact record of the full stream, untriggered events included, that can be used to estimate backgrounds and to search, though a discovery would need a more precise background estimate. We find density hashing a compelling tool for triggering and offline searches.}

\maketitle

\section{Introduction}\label{sec:1}

From 2010 to 2026, the Large Hadron Collider (LHC) gave each of its two general-purpose experiments, ATLAS and CMS, more than an exabyte of data~\cite{Rucio:2026Exabyte}, all of it so far consistent with the Standard Model of particle physics. The experiments seek the rare telltale signatures of theories such as supersymmetry or extra dimensions, which could offer an alternative to the Standard Model's fine tuning and explain dark matter~\cite{deBlas:2025gyz}. To extend the search, the High-Luminosity LHC (HL-LHC), starting in 2030~\cite{CERN:2024Schedule}, will raise the pileup, the number of collisions each time bunches of protons cross, 40 million times a second, from about 60 to up to about 200~\cite{CERN:2026Courier,CERN:2026LS3,ATLAS:2026HiLumi}. Each crossing then holds much more to read out, reconstruct and select, so the experiments are upgrading their detectors, electronics and triggers to cope.

\placemark{fig:1}%
\begin{figure}[!tbp]
\centering
\includegraphics{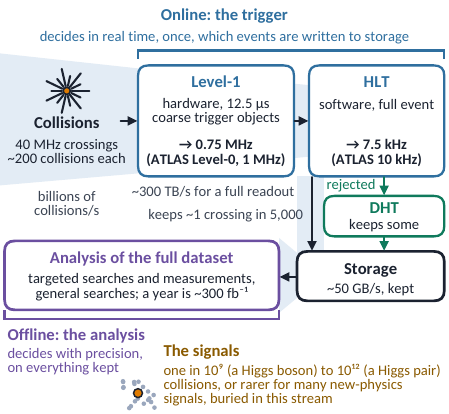}
\caption{From the stream to a discovery. The stream of bunch crossings narrows through the Level-1 trigger and the high-level trigger (HLT) to storage (rates of the CMS Phase-2 design, ATLAS in brackets). The offline analysis then works on everything that was kept. The DHT keeps some of the events the HLT menu rejects and grows the output by that fixed added rate, its budget.}
\label{fig:1}
\end{figure}

The ATLAS and CMS detectors record the particles produced in these collisions in hundreds of millions to billions of readout channels, resulting in hundreds of terabytes per second, well beyond what can be recorded, or even read out of the front-end electronics~\cite{CMS:2021TDR022}. Online data reduction systems, the triggers, therefore choose in real time which crossings, called events, to keep: about one in four to five thousand, while the processes they seek can be as rare as one in 10\ensuremath{^{12}} collisions, or rarer still. The triggers work in two levels. Every crossing is digitised at 40~MHz and held in buffers on or near the detector. At CMS, Level-1, in hardware, reads out up to 750~kHz on coarse information, and the high-level trigger (HLT), in software, reads those events in full and writes up to 7.5~kHz. ATLAS's two levels have similar, slightly higher design rates (Fig.~\ref{fig:1}\firstref{fig:1})~\cite{ATLAS:2026HiLumi,ATLAS:2025eii,deBlas:2025gyz,Zabi:2020gjd,Tomei:2003.06460,FernandezPerezTomei:2022saj,Xiotidis:2026versal}.

A rare signal travels one path from the detector to a result (Fig.~\ref{fig:1}). Online, the trigger decides once which events are written to storage. The standard trigger does so with a menu of selections, called lines (Sect.~\ref{sec:2.1}, Tab.~S7). Each trigger line keeps an event when it detects a signature: a set of objects, such as two electrons, or jets with missing transverse momentum, each above a momentum threshold. The menu aims to keep as much of the signal as it can, with only a coarse understanding of the background. Offline, the analysis fully reconstructs the stored events and selects with precision, aiming for the most significant result, requiring a much more detailed understanding of the background. We propose a new method that can be applied both online and offline.

During Run 3, autoencoder-based anomaly triggers were added to the standard trigger, to capture signals that its existing lines would miss: AXOL1TL and CICADA at CMS and GELATO at ATLAS (Sect.~\ref{sec:2}). The method we propose can also serve as an anomaly trigger, but it identifies anomalies by a different means: their rarity, counted directly as the density of the background. Any such trigger added to the standard menu competes with it for the same output rate, so its figure of merit is how much of each signal it uniquely captures, for the unique background rate it adds (Sect.~\ref{sec:3.1}).

Offline, most analyses are targeted: precision measurements of known processes, and searches for final states that a model predicts, which usually set limits. General searches, which assume no model, are few~\cite{H1:2004general,CDF:2008vista,ATLAS:2018general,CMS:2020music}. They must know the background everywhere, pay a look-elsewhere penalty, or trials factor~\cite{Gross:2010qma}, and are less sensitive than a search built for one signature. Density estimates and weakly supervised classifiers drive such searches~\cite{Nachman:2020anode,Hallin:2021cathode,Collins:2018cwolahunt,Kasieczka:2021xcg,Belis:2023mqs} (Sect.~\ref{sec:2}). While these combine representation and estimation, we factorize them.

\placemark{fig:2}%
\begin{figure*}[t]
\centering
\includegraphics{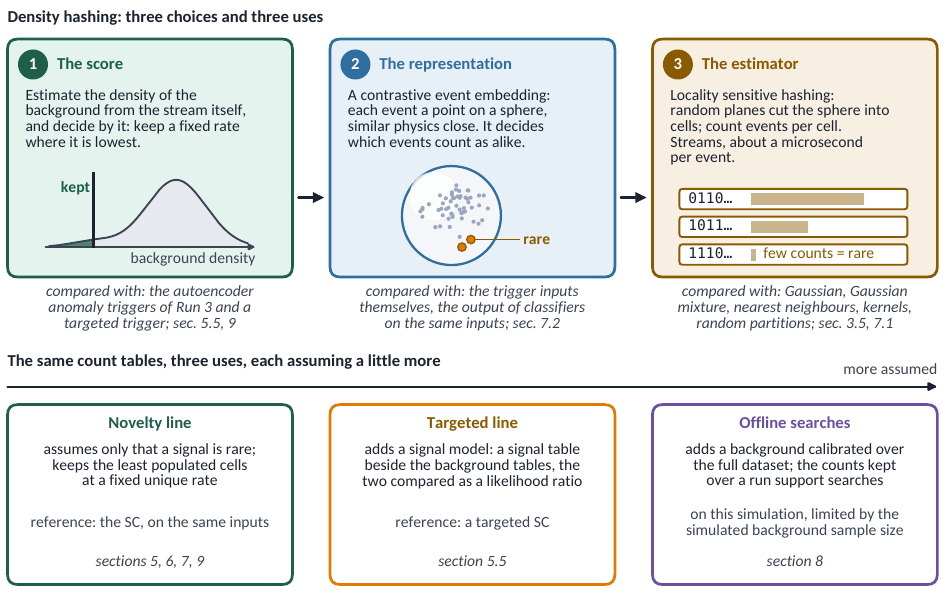}
\caption{The three choices of the method and the three uses of the counts. Top: the three choices, each with its alternatives and the section that compares them. The score keeps a fixed unique rate of the events where the background is least dense (the shaded tail on the left). The representation is a contrastive embedding that separates events of different physics on a sphere. The estimator is locality sensitive hashing, which counts events in cells. Bottom: the same count tables serve three uses, from left to right each assuming a little more. A novelty line assumes only that a signal is rare, a targeted line adds a signal model, and offline searches add a background calibrated over the full dataset.}
\label{fig:2}
\end{figure*}

For triggering, we propose the Density Hash Trigger (DHT), which treats the trigger decision as density estimation. It rests on three choices (Fig.~\ref{fig:2}\firstref{fig:2}). The first is the score: novelty lines keep the events where the background density is lowest, needing no signal model, while targeted lines compare each event's background density with that of a model of signals, as a likelihood ratio (Sects.~\ref{sec:3.1} and \ref{sec:3.5.3}). The second is the representation in which the density is counted: a contrastive embedding, trained on simulated signal and background so that events of different physics lie apart, and events of similar physics close together (Sects.~\ref{sec:3.4} and \ref{sec:4}). The third is the estimator: locality sensitive hashing cuts the embedding into cells and counts the events of the stream in each, in constant time per event (Sect.~\ref{sec:3.5}). The DHT runs the novelty and targeted lines simultaneously from the same counts (Sect.~\ref{sec:3}). For offline analysis, we propose using those counts, rejected events included, as a compact record of the untriggered data.

In this paper, we evaluate the DHT and compare it with other methods on the following questions:

\begin{enumerate}
\item What do the DHT's novelty and targeted lines add beside the standard trigger, at a fixed share of the output rate, measured against giving that rate to the standard trigger, and against reference supervised classifiers (Sect.~\ref{sec:5})?
\item Where in the trigger chain does an added anomaly trigger gain most: at Level-1, at the HLT, or at both (Sect.~\ref{sec:6})?
\item What should a trigger assume about the signal, from only that it is rare to a full model of it, and what is gained and lost as it assumes more (Sects.~\ref{sec:3} and \ref{sec:5})?
\item Having factorized the representation and the density estimate, how does each choice matter: the contrastive embedding against the trigger inputs or a classifier's output, and hashing against other density estimators (Sects.~\ref{sec:8.1} and \ref{sec:8.2})?
\item How stable are the DHT and the other methods, the supervised classifier among them, from one training to the next, and how can a training be validated and chosen when the signals it must catch were never used in training (Sect.~\ref{sec:5.3})?
\item How well can the counts, rejected events included, serve offline searches: predicting the background without false excesses, handling the look-elsewhere effect, and gaining from the events the DHT adds (Sect.~\ref{sec:9})?
\item Does the DHT work on real data: on recorded Run 3 data at Level-1, what does it add beside the rebuilt Level-1 menu and the AXOL1TL autoencoder, and does it hold the rate it adds as its counts update from block to block (Sect.~\ref{sec:10})?
\end{enumerate}

This paper is a proof of concept on simulation (Sect.~\ref{sec:4}), with a first validation on recorded data. Contrastive representations trained on known processes have been used in high energy physics, and so has locality sensitive hashing, though not for density estimation (Sect.~\ref{sec:2}). Their combination applied to a trigger is new, with one set of counts serving the novelty lines, the targeted lines and offline searches alike. Taking all the results of this paper together, we find that density hashing is competitive with the alternatives we compare while meeting a broader set of trigger requirements (Sect.~\ref{sec:11}).

\section{Related work}\label{sec:2}

The trigger we propose counts the events of the stream in hashed cells of a learned representation, and keeps the events that fall where the background is thinnest. This section reviews, in turn, the work it stands beside, the work it builds on, and the context in which it would run.

\subsection{Triggers and offline searches}\label{sec:2.1}

\runin{sec:2.1.1}{Trigger menus.} The menu of the standard trigger run by the LHC experiments, which we call the standard menu, is a set of lines, each built on a signature and thresholds (Tab.~S7). It has served the LHC well: each line runs within the latency, and its rate is measured online. Some lines are built for a single process: the vector-boson-fusion (VBF) Higgs-to-invisible trigger, for example, requires two forward jets, collimated sprays of particles, with a large invariant mass or a large rapidity gap; the Higgs-pair trigger requires several jets tagged as coming from b quarks; and displaced-vertex triggers select long-lived particles. A signal whose signature no line was built for is kept only if it happens to pass one. End-to-end optimisation has also been proposed, training all stages of a hardware trigger together against one physics objective~\cite{ClarkeHall:2026e2e}. In this work the menu is both the baseline the trigger adds to and, loosened to spend the same rate, the alternative it is measured against. To loosen the menu, at the HL-LHC we multiply the thresholds of all 20 lines of the standard HLT menu by one common factor, set so that the rate it adds equals the budget.

\runin{sec:2.1.2}{Reduced-content streams.} The experiments also record a reduced event, the objects the trigger has already reconstructed, for many more events than the full readout allows: trigger-level analysis at ATLAS~\cite{ATLAS:2024trigrun3}, data scouting at CMS at the HLT~\cite{CMS:2024zhe} and the Turbo stream at LHCb~\cite{Aaij:2019rta}. During Run 3, CMS also recorded the Level-1 trigger objects of every crossing; a first search, for heavy long-lived charged particles spanning several crossings, has been made on these data~\cite{CMS:2026l1scout}. Because the event recorded is small, such streams reach lower thresholds on signatures chosen in advance, as in the ATLAS search for electroweak-scale dijet resonances using trigger-level analysis~\cite{ATLAS:2025tladijet}. The DHT is a different lever: it chooses which events get the full readout by how thin the background is where they fall, and it needs no signature. The two are complementary and partly overlap (Sect.~\ref{sec:5.1}).

\runin{sec:2.1.3}{Anomaly triggers.} Because a signal no one anticipated may pass no line, anomaly triggers keep events that look unlike the background, with no signal in mind. Three ran during Run 3, AXOL1TL and CICADA at CMS~\cite{Vami:2026cmsad} and GELATO at ATLAS~\cite{ATLAS:2025GELATO}, each scoring events with an autoencoder, in some versions after a learned embedding, at Level-1 and at the HLT~\cite{Gonski:2026mlhequpp}. They show that an unsupervised score can run within the latency and spend a controlled rate. These autoencoders cut on a score from their latent space or their reconstruction error, a learned proxy for the background density. The DHT instead cuts on the density itself, counted live from the stream. Following GELATO, we budget the trigger by its unique rate: the rate of events it keeps that the standard trigger does not already write.

\runin{sec:2.1.4}{Density estimation in offline searches.} Offline, model-agnostic searches look for excesses in recorded data~\cite{ATLAS:2020cwola,ATLAS:2023yxh,ATLAS:2023ae2body,ATLAS:2025wsdijet,ATLAS:2025svj,ATLAS:2025multilep} without a signal hypothesis, using density estimates~\cite{Nachman:2020anode,Hallin:2021cathode,Raine:2022curtains,Hallin:2022lacathode,Golling:2022feta,Das:2023ranode,Bai:2023nonres}, weak supervision~\cite{Metodiev:2017cwola,Collins:2018cwolahunt,Andreassen:2020salad,Cheng:2508.13566} or comparisons with the predicted background across many final states~\cite{H1:2004general,H1:2009general,CDF:2008vista,CDF:2009global,ATLAS:2018general,CMS:2020music}, or testing the data against a reference sample~\cite{DAgnolo:2018cun,dAgnolo:2021imperfect}. The DHT's cell counts serve such searches directly (Sect.~\ref{sec:9}). The CMS dijet search and its methods paper compare five methods on recorded data, from unsupervised and weakly supervised ones to QUAK, which takes a set of example signals as a prior~\cite{Park:2020quak}, and find that no single method is the most sensitive to every signal, while the scores of the methods are only weakly correlated~\cite{CMS:2024adijet,CMS:2025mlgdijet}. Like QUAK, this paper uses known signals without assuming a model of the one sought. Here the known signals train the embedding and a supervised reference classifier, and in one variant they choose the hash planes.

\subsection{Density estimates, representations and hashing}\label{sec:2.2}

\runin{sec:2.2.1}{Density estimates as trigger scores.} A density estimate can itself be the trigger score. Normalising flows have been proposed for this at 40~MHz~\cite{Vaselli:2026fad,Tahseen:2026distil}, trained without labels on simulated~\cite{Govorkova:2021hqu} and recorded Level-1 events~\cite{Bergh:2026openlab}, and distilled into decision trees or quantised networks to reach nanosecond latencies on FPGAs~\cite{Abson:2026mnp}. Autoencoder scores have been distilled the same way~\cite{Cohen:2026chop,Gerlach:2025kd,Gerlach:2025lgn}. Each of these is trained in advance and then frozen. Other methods follow the stream: a normalising flow trained online learns the background as it comes, as a record of the data the trigger did not write~\cite{Butter:2022ephemeral}, while a self-driving controller~\cite{Emami:2026zhi}, a reinforcement-learning agent~\cite{Ding:2026rltrigger} and autoencoders built to run online~\cite{Mikuni:2021online} adapt the trigger itself. The DHT differs from both. Its density follows the stream, but by counting alone, with no training or controller, while holding a fixed unique rate. Like the online flow, its stored counts also keep a record of the data the trigger did not write (Sect.~\ref{sec:9}).

\runin{sec:2.2.2}{Contrastive representations for anomaly detection.} Contrastive training separates events of different physics. Metzger et al., whose recipe we reimplement (Sect.~\ref{sec:3.4}), trained such an embedding on the labels of known Standard Model processes, so that anomalies land in its sparse regions~\cite{Metzger:2025ecl}, building on Bright-Thonney et al.~\cite{BrightThonney:2025autoscidact} and AnomalyCLR~\cite{Dillon:2023zac}. The closest works train supervised contrastive spaces on simulated collisions, finding supervised objectives better than self-supervised ones on held-out processes, and score them with an autoencoder~\cite{Genovese:2026localdiag}, a weakly supervised classifier~\cite{Li:2026azw} or a distance from the main background cluster, offline or in a CMS Level-1 scouting pipeline~\cite{Scheuller:2026aidascout,Ardino:2023l1ds,Meschi:2025l1ds}. ORCA also attributes anomalies to known processes~\cite{Jia:2026pes}. DECADE, close in spirit, decorrelates its selection from what the menu already cuts on~\cite{ClarkeHall:2025oiz}. The DHT uses the same kind of representation but scores it with a hashed density at a fixed rate, adding a targeted trigger from a ratio of densities. Other self-supervised representations~\cite{Dillon:2021jetclr,Dillon:2022ssad,Favaro:2023darkclr,Gandrakota:2024ruu,Tong:2026covclr}, VICReg among them~\cite{Bardes:2021vicreg}, as in AXOL1TL version 5~\cite{TechStudent24:axol1tl}, and foundation models for collider data~\cite{Golling:2024mpm,Harris:2024rs3l,Birk:2024omnijet,Hsu:2026evenet} are also possible choices for the representation.

\runin{sec:2.2.3}{Density estimators.} Once events are embedded, the density can also be estimated directly: with a normalising flow, a Gaussian mixture or a kernel density; with distances to the training data, such as k-th neighbour and Mahalanobis scores~\cite{Sun:2022knn,Bergman:2020dn2,Lee:2018mahalanobis,Sehwag:2021ssd,Ruff:2018deepsvdd,Tack:2020csi}; or with random partitions of the space, such as isolation forest~\cite{Liu:2008iforest}, half-space trees~\cite{Tan:2011hstrees}, xStream~\cite{Manzoor:2018xstream} and RS-Hash~\cite{Sathe:2016rshash}, itself a hashing estimator. We run those that need no new network on the same embedding (Sect.~\ref{sec:8.1}; on Run 3, Tab.~S15); of the random partitions, only RS-Hash is shown.

\runin{sec:2.2.4}{Hashed counts as a density and as a selection.} Counting events in the cells of locality sensitive hashes, a family from outside particle physics~\cite{Indyk:1998ann,Charikar:2002simhash,Datar:2004pstable}, has a direct precedent in ACE, which marks a record of a stream as an outlier when its mean count is low~\cite{Luo:2018ace}. RACE showed that the same counts estimate a kernel density with error bounds~\cite{Coleman:2020race} (Sect.~\ref{sec:3.5.1}). Others keep the items of a stream whose hashed count is low~\cite{Rastogi:2020US10778707,Coleman:2022onepass,Zhang:2018dbslsh}, at a rate set by a threshold rather than relative to another selection. In particle physics, hashing has been used for tracking, for attention~\cite{Amrouche:2021tlm,Miao:2024oqy,Govil:2025hept,Miao:2026heptv2} and as a cryptographic key for trigger decisions~\cite{Jawahar:2025phaze}, but not as a density or an anomaly score.

\raggedbottom
\subsection{Context and baseline}\label{sec:2.3}

\runin{sec:2.3.1}{Computing in the trigger.} Trigger computing now spans nanoseconds in firmware, with networks compiled by hls4ml~\cite{Duarte:2018ite} or vectorised for Versal AI engines~\cite{Xiotidis:2026versal}, to a fraction of a millisecond on GPUs. Whole software triggers already run on GPUs, such as LHCb's Allen~\cite{Aaij:2019zbu} and CMS pixel tracking~\cite{Bocci:2020pmi}, and a GPU stage beside the fixed-latency hardware has been proposed~\cite{Xiotidis:2026aghost}. This range supports running an embedding live at the HLT, or possibly at Level-1.

\runin{sec:2.3.2}{Classifiers.} Deep networks trained on low-level inputs learn their own features, and match or beat hand-built ones, as first shown by Baldi, Sadowski and Whiteson~\cite{Baldi:2014kfa}. A supervised classifier trained on a signal is therefore close to the separation that signal allows with a given architecture, and we use it as the reference for the novelty and targeted triggers (Sect.~\ref{sec:5}). Classifiers already run in the trigger, mostly to identify objects~\cite{ATLAS:2306.09738}. Whole-event classifiers for single signals are only beginning to appear. Scaling may raise a classifier's separation further: larger models trained on more data, such as foundation models for collider data, tend to separate signals better~\cite{Golling:2024mpm,Harris:2024rs3l,Birk:2024omnijet,Hsu:2026evenet,Scaling:2602.15781,Scaling:2607.23377}. Because scale matters, we hold the model's scale fixed here: the classifiers and the embedding share the same inputs and transformer architecture and have comparable capacity, so the comparison between them reflects the training objective, not the size of the network; the supervised classifier (SC) of Sect.~\ref{sec:3.4.5} is given more training data.

\section{The Density Hash Trigger}\label{sec:3}

\placemark{fig:3}%
\begin{figure*}[t]
\centering
\includegraphics{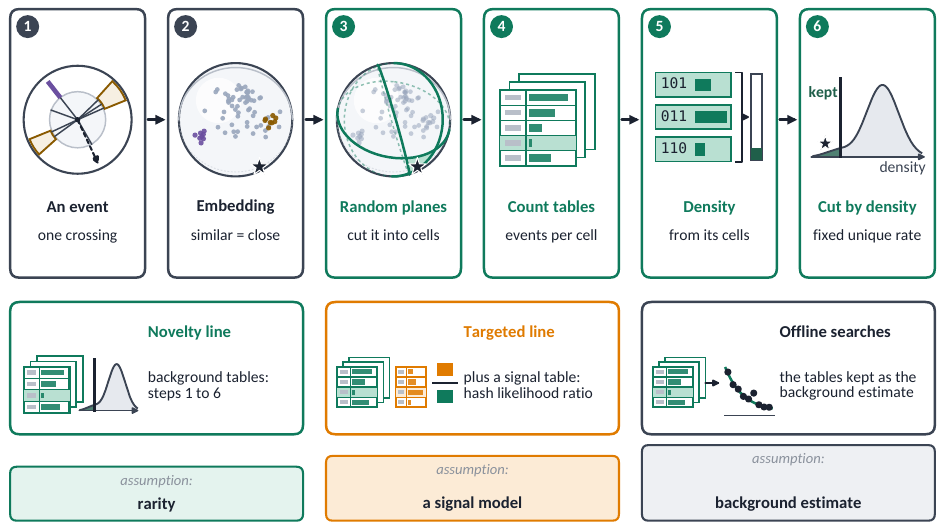}
\caption{The method in six steps. (1) An event's particles are (2) mapped by the contrastive embedding to a point on a sphere, where events of different physics lie apart. (3) Random hyperplanes cut the sphere into cells, one bit per plane. (4) Several count tables, each with its own planes, count the events in every cell, and the count of the event's cell in each table rises by one. (5) The background density at the event comes from the counts in its cells, and few counts mean rare. (6) The event is kept when that density falls below the threshold set to spend the fixed unique rate. The bottom row shows each use and its assumption. The novelty line assumes only that a signal is rare. The targeted line assumes a signal model, whose density in the same cells is built once from simulation and preloaded, and sets it against the background density as the hash likelihood ratio. Offline searches assume the tables kept over a run as its background estimate.}
\label{fig:3}
\end{figure*}

The Density Hash Trigger selects events using its estimates of the signal and background densities in a representation of the event. A learned embedding places each event at a point where events of different physics lie apart, and events of similar physics close together, and hashed counts estimate the densities there. This section first defines the selection in terms of those densities, then describes the embedding and the hashing. Fig.~\ref{fig:3}\firstref{fig:3} sets out the method in six steps, from the event to the decision.
\flushbottom

\subsection{Scores and figures of merit}\label{sec:3.1}

We build the DHT's selection on two densities, the signal density \textit{p}\textsubscript{S} and the background density \textit{p}\textsubscript{B}. A targeted line keeps an event when the ratio \textit{p}\textsubscript{S}/\textit{p}\textsubscript{B} rises above a threshold: by the Neyman--Pearson lemma, the most powerful selection at a fixed background rate for the true densities~\cite{Neyman:1933}. A novelty line, with no signal model, keeps it when \textit{p}\textsubscript{B} alone falls below a threshold, as if \textit{p}\textsubscript{S} were flat (Fig.~\ref{fig:3}, step 6). Each threshold is set so that the events kept beyond the standard menu, which is itself left unchanged, add a fixed rate, the unique rate or budget. We state it as a percentage of the 7.5~kHz HLT output. With the rate fixed, the figure of merit is the \textit{unique capture}: the fraction of a signal's events reaching the HLT that the trigger keeps and the standard menu does not. The physics reach depends on the \textit{total capture}, standard plus unique, but the unique capture measures what the DHT adds.

\subsection{Online density estimation}\label{sec:3.2}

The background density itself comes from the data. As in the online flow of Sect.~\ref{sec:2.2.1}, it is learned from the stream itself. In our design, the trigger measures \textit{p}\textsubscript{B} live during data taking, in blocks of the run. It scores the events of block \textit{n} with the density measured in block \textit{n} \ensuremath{-} 1, while it measures block \textit{n}'s density to score block \textit{n} + 1. Section~\ref{sec:10.4} tests the block size on Run 3 data, and we find that once a block holds about a million crossings, its size no longer matters. On a farm of trigger nodes, the counts can be summed over the nodes. To get the most statistical power from the simulation, we fill the tables once, weighting each background event by the number of crossings it stands for, and we find that this agrees with filling them in blocks down to a quarter of the sample (Tab.~S16).

\subsection{A ladder of assumptions}\label{sec:3.3}

\placemark{tab:1}%
\begin{table*}[t]
\footnotesize\setlength{\tabcolsep}{4pt}
\caption{The assumptions each method of this paper makes: the first row, which all of them make, about the physics inputs; the next four about the signal, from the fewest to the most; and the last rows about the background. AXOL1TL version 5 is an autoencoder-based rarity trigger, but its settings were chosen on one signal, so we place it on the steering rung.}
\label{tab:1}
\begin{tabular}{>{\raggedright\arraybackslash}p{52.3pt}>{\centering\arraybackslash}p{71.0pt}>{\centering\arraybackslash}p{118.2pt}>{\centering\arraybackslash}p{181.2pt}}
\toprule
\hyphenpenalty=10000\exhyphenpenalty=10000 assumption & \hyphenpenalty=10000\exhyphenpenalty=10000 meaning & \hyphenpenalty=10000\exhyphenpenalty=10000 in this paper & \hyphenpenalty=10000\exhyphenpenalty=10000 elsewhere\\
\midrule
physics-chosen inputs & objects or variables chosen by physics as the space & \multicolumn{2}{p{307.4pt}}{\raggedright every method, in this paper and cited, uses inputs chosen by physics}\\\addlinespace[3pt]
rarity & the signal falls where the background is rarely populated, and only counts are used & the DHT with random planes (Sects.~\ref{sec:3.5.2} and \ref{sec:5}), or with other count-based density estimators on the same embedding, such as RS-Hash~\cite{Sathe:2016rshash} (Sect.~\ref{sec:8.1}), isolation forest~\cite{Liu:2008iforest}, half-space trees~\cite{Tan:2011hstrees} and xStream~\cite{Manzoor:2018xstream} & counts on streams, such as ACE, RACE and low-count selection~\cite{Luo:2018ace,Coleman:2020race,Rastogi:2020US10778707,Coleman:2022onepass,Zhang:2018dbslsh}\\\addlinespace[3pt]
steering & known signals choose or weight where to look & the standard menu and the menu loosened to the same rate (Sect.~\ref{sec:5}); the DHT with planes chosen on the trained signals (Sects.~\ref{sec:7.1} and \ref{sec:8.1}); AXOL1TL version 5 (Sect.~\ref{sec:10}) & QUAK, with example signals as a prior~\cite{Park:2020quak}; reduced-content streams on signatures chosen in advance~\cite{ATLAS:2024trigrun3,CMS:2024zhe,Aaij:2019rta}\\\addlinespace[3pt]
signal supervision & known signals train the representation in which the density is estimated & the contrastive embedding (Sect.~\ref{sec:3.4}); SC (Sect.~\ref{sec:3.4.5}) & supervised contrastive embeddings~\cite{BrightThonney:2025autoscidact,Metzger:2025ecl,Genovese:2026localdiag,Jia:2026pes,Li:2026azw,Scheuller:2026aidascout} and DECADE, close in spirit~\cite{ClarkeHall:2025oiz}; foundation models when fine-tuned on signals (Sect.~\ref{sec:2.3.2}), hence on two rungs~\cite{Golling:2024mpm,Harris:2024rs3l,Birk:2024omnijet,Hsu:2026evenet}\\\addlinespace[3pt]
signal model & a model of the specific signal sought & the DHT's targeted line (Sect.~\ref{sec:3.5.3}); SC, in its training (Sect.~\ref{sec:3.4.5}); the targeted SC (Sect.~\ref{sec:7.1}); the hand-built Higgs-to-invisible lines (Sect.~\ref{sec:7.2}) & classifiers trained on a signal~\cite{Baldi:2014kfa}; lines built for one process (Sect.~\ref{sec:2.1.1}); end-to-end training for one objective~\cite{ClarkeHall:2026e2e}\\\addlinespace[3pt]
\midrule
\multicolumn{4}{l}{\textit{about the background}}\\\addlinespace[3pt]
none & nothing about the background's shape; counts in random cells & the DHT with random planes (Sects.~\ref{sec:3.5.2} and \ref{sec:5}), and the other count-based estimators (Sect.~\ref{sec:8.1}) & counts on streams, such as ACE, RACE and low-count selection~\cite{Luo:2018ace,Coleman:2020race,Rastogi:2020US10778707,Coleman:2022onepass,Zhang:2018dbslsh}\\\addlinespace[3pt]
background tails & positions set from quantiles of the background tail & whitened planes at tail quantiles (Sects.~\ref{sec:8.1} and \ref{sec:8.2}) & \\\addlinespace[3pt]
background shape & a shape or a full density model of the background & the Gaussian, the Gaussian mixture, nearest neighbours and kernel densities (Sect.~\ref{sec:8.1}); autoencoders (Sect.~\ref{sec:10}) & autoencoder triggers, in use and distilled for FPGAs~\cite{Vami:2026cmsad,ATLAS:2025GELATO,Cohen:2026chop,Gerlach:2025kd,Gerlach:2025lgn,Govorkova:2021hqu,Bergh:2026openlab}; flows, at 40~MHz and distilled for FPGAs~\cite{Vaselli:2026fad,Tahseen:2026distil,Abson:2026mnp}; triggers that learn or adapt online~\cite{Emami:2026zhi,Mikuni:2021online,Butter:2022ephemeral}; offline density estimates, weak supervision and tests against a reference~\cite{Nachman:2020anode,Metodiev:2017cwola,H1:2004general,DAgnolo:2018cun,dAgnolo:2021imperfect}; self-supervised and foundation representations trained on mostly-background data~\cite{Dillon:2023zac,Dillon:2021jetclr,Golling:2024mpm,Harris:2024rs3l,Birk:2024omnijet,Hsu:2026evenet}; k-th neighbour and Mahalanobis scores~\cite{Sun:2022knn,Bergman:2020dn2,Lee:2018mahalanobis,Sehwag:2021ssd,Ruff:2018deepsvdd,Tack:2020csi}\\
\botrule
\end{tabular}
\end{table*}

We order the assumptions a trigger can make about the signal as a ladder, from the fewest to the most. We propose the DHT at its two ends. Its novelty lines assume the least beyond the embedding, that a signal is rare, and its targeted lines the most, a full model of the signal. Table~\ref{tab:1}\firstref{tab:1} sets out the ladder. The rungs of the ladder, in order, are these.

\begin{enumerate}
\item \textit{Rarity}, the minimal assumption: a signal sits in the tails, where the background is thin. A density estimate that uses no signal assumes nothing more.
\item \textit{Steering}: known signals choose where to look. The standard menu assumes steering, since its signatures and thresholds select where planned signals are expected. We also consider a steering version of the DHT, with planes chosen on the trained signals (Sect.~\ref{sec:3.5.2}).
\item \textit{Signal supervision}: known signals train the representation in which the density is estimated. SC, like an autoencoder, learns its representation and its density together. The DHT instead keeps the two apart: it counts the density in whatever representation it is given, here the contrastive embedding, or the trigger inputs, which use no signal (Sect.~\ref{sec:8.2}).
\item \textit{A signal model}: the density of the specific signal sought is supplied, as in the targeted line. While SC makes this assumption in training, together with signal supervision, the DHT factorizes the two. A new signal needs no new network: its simulated events are passed through the same embedding to fill a signal table, which can be loaded even during data taking.
\end{enumerate}

The methods also differ in what they assume about the background. Counts in random cells assume nothing about its shape. Whitened planes assume its tails, set from quantiles. Gaussians, mixtures, nearest neighbours, kernel densities and autoencoders model its full shape. Table~\ref{tab:1} lists both sets of assumptions for each method.

Fewer assumptions do not mean a wider view. Even the lowest rung sees only what its representation sets apart: a signal the embedding places among ordinary events is not rare there, and the DHT cannot see it~\cite{Finke:2021aeoad,Fraser:2021lxm,AbreuDeSouza:2025untunable,Hein:2025argos,Amram:2026review}. Signal supervision gives a richer representation, but one shaped by the signals it was trained on. A signal that is not rare there can be found only by supplying what distinguishes it, such as a mass, a signal model in one variable, or by training a representation in which it becomes rare.

\subsection{Contrastive embedding}\label{sec:3.4}

The densities \textit{p}\textsubscript{B} and \textit{p}\textsubscript{S} are taken in a learned representation of the event, and that representation decides which events count as alike. We use an embedding trained so that events of the same physics process lie close together and events of different processes lie apart (Fig.~\ref{fig:3}, step 2).

\runin{sec:3.4.1}{Inputs.} Each event enters as a set of tokens, each carrying its kinematics and type, up to a fixed maximum per event. In this study, the HLT embedding reads the particle-flow candidates of the Delphes detector simulation (Sect.~\ref{sec:4}), the particles from which its jets are clustered, including tracks, up to 256 per event, all of offline quality. In training, the reconstructed objects of the same event, jets, electrons, photons, muons, taus and the missing transverse momentum, enter as a second view of it (Sect.~\ref{sec:3.4.2}). The HLT embedding is trained on events that pass the emulated Level-1 selection, the population the HLT sees. For the placement study (Sect.~\ref{sec:6}), each embedding is trained on the population of the level where it runs, on the same inputs.

\runin{sec:3.4.2}{Encoder and objective.} We adopt the approach of Metzger et al.~\cite{Metzger:2025ecl}: a set transformer~\cite{Lee:2018settransformer}, a network that reads an unordered set of objects and lets each attend to the others, trained with the supervised contrastive objective~\cite{Khosla:2020supcon} at a temperature of 0.1. It reads the tokens together with a classification token, an extra input whose output summarises the event. A projection head maps that summary to a point \textit{x} on a 32-dimensional unit sphere, the embedding of the event. Training the encoder with embeddings of 8 to 512 dimensions, we find that embeddings wider than 32 do not raise the capture of the never-trained processes (Tabs.~S8 and S9). Embeddings with fewer dimensions keep more of the dark photons but less of Tier C (Tab.~S8). The labels are 56 classes, background processes and known signals together. Training pulls events of the same class together and pushes events of different classes apart. Each event also enters twice, as its particle-flow candidates and as its reconstructed objects, and the two count as a matching pair, so the embedding learns the same physics from either input. The 13 processes we measure on are never shown to the encoder (Sect.~\ref{sec:4}).

\runin{sec:3.4.3}{Independent trainings.} We train the embedding eight times and quote results as means over the eight. Each training has its own random seed, which sets the network's starting weights and the order of the events in training. Each training ran for 60,000 steps, with a snapshot taken every 3,000. We use the earliest snapshot whose validation loss is close to its minimum, which we find falls between 18,000 and 24,000 steps.

\runin{sec:3.4.4}{Training sample.} We simulate about 264 million events before Level-1 in all; Tabs.~S1 to S3 list those the results read. To limit the imbalance between classes, each trained class is capped at about 9,400 events that pass Level-1. That gives about 415,000 training events in all. Early studies with 8.5 times more signal events in training found no change in capture. Each training batch draws four events from every class.

The events of each trained class are split once into training, validation and test sets, shared by all trainings. The embedding is trained on the training set, and the validation set chooses its snapshot and sets the hashing's bits and tables. A class left out of training goes wholly to the test set, so for the signal every result is measured on events used in none of these. The background we measure against is the validation and test events that pass Level-1. We split it in alternate halves: one fills the density, and the other sets the threshold. For the background, statistics are our limit, so the validation events stay in it. Removing them, we find that they barely change the unique capture.

\runin{sec:3.4.5}{Supervised classifier (SC).} The supervised reference SC is a classifier trained to separate the background from each of the 35 signal processes used in training, 36 classes in all, with all background processes merged into one class, unlike the embedding. None of the 13 never-trained processes is among them. SC is built to match the embedding: the same set transformer, reading the same inputs, with a small classification head added, so that any difference between them reflects the training objective rather than the network or its capacity. SC is trained from scratch. SC sets the expected reach of supervision for signals like those it was trained on. We give SC more training data: half of the full background sample, and 14,000 signal events per process. We train four copies of SC from independent seeds and pick each one's snapshot on its validation loss, as for the embedding. To trigger, we form from its output the likelihood ratio of signal to background, and set its threshold, as for the DHT, to spend the budget. We find that classifiers that start from the embedding perform no better, whether a head is trained on its frozen output or the whole network is fine-tuned (Tab.~S10).

\subsection{Hashing as a density estimator}\label{sec:3.5}

\placemark{tab:2}%
\begin{table*}[t]
\footnotesize\setlength{\tabcolsep}{4pt}
\caption{Cost per event on one core: whether each method streams, its update and score times, and its model size.}
\label{tab:2}
\begin{threeparttable}
\begin{tabular}{>{\raggedright\arraybackslash}p{90.2pt}>{\centering\arraybackslash}p{43.8pt}>{\centering\arraybackslash}p{65.1pt}>{\centering\arraybackslash}p{78.9pt}>{\centering\arraybackslash}p{136.8pt}}
\toprule
\hyphenpenalty=10000\exhyphenpenalty=10000 method & \hyphenpenalty=10000\exhyphenpenalty=10000 streams & \hyphenpenalty=10000\exhyphenpenalty=10000 update, \ensuremath{\mu}s & \hyphenpenalty=10000\exhyphenpenalty=10000 score, \ensuremath{\mu}s & \hyphenpenalty=10000\exhyphenpenalty=10000 model size\\
\midrule
DHT, 14 bits \ensuremath{\times} 20 tables & yes & \mbox{\ALi{0}{1}.\ALd{000}{061}\ALc{~$\pm$~}{~\ensuremath{\pm}~}\ALi{0}{0}.\ALd{000}{014}} & \mbox{\ALi{0}{1}.\ALd{000}{061}\ALc{~$\pm$~}{~\ensuremath{\pm}~}\ALi{0}{0}.\ALd{000}{007}} & 1.25~MiB\\\addlinespace[3pt]
DHT, 8 bits \ensuremath{\times} 20 tables & yes & \mbox{\ALi{0}{0}.\ALd{000}{553}\ALc{~$\pm$~}{~\ensuremath{\pm}~}\ALi{0}{0}.\ALd{000}{010}} & \mbox{\ALi{0}{0}.\ALd{000}{682}\ALc{~$\pm$~}{~\ensuremath{\pm}~}\ALi{0}{0}.\ALd{000}{010}} & 20~KiB\\\addlinespace[3pt]
DHT, 14 bits \ensuremath{\times} 80 tables & yes & \mbox{\ALi{0}{4}.\ALd{000}{593}\ALc{~$\pm$~}{~\ensuremath{\pm}~}\ALi{0}{0}.\ALd{000}{012}} & \mbox{\ALi{0}{4}.\ALd{000}{370}\ALc{~$\pm$~}{~\ensuremath{\pm}~}\ALi{0}{0}.\ALd{000}{015}} & 5.00~MiB\\\addlinespace[3pt]
RS-Hash, 1,000 & no\ensuremath{\dagger} & \mbox{11.3 [10.8--11.6]} & \mbox{16.2 [16.2--16.2]} & 400~KiB built at once; 193~KiB growing to 1.27~MiB when streamed\\\addlinespace[3pt]
Gaussian, full covariance & yes & one pass & \mbox{0.100 [0.0994--0.101]} & 4.38~KiB\\\addlinespace[3pt]
Gaussian mixture, K 8 & no\ensuremath{\dagger} & not streaming (refit) & \mbox{\ALi{0}{4}.\ALd{000}{434}\ALc{~$\pm$~}{~\ensuremath{\pm}~}\ALi{0}{0}.\ALd{000}{032}} & 43.3~KiB\\\addlinespace[3pt]
nearest neighbours, k 128 & no & not streaming & \mbox{9,680 [9,670--9,680]} & 155~MiB\\\addlinespace[3pt]
kernel density & no\ensuremath{\dagger} & not streaming & \mbox{10,500 [10,500--10,500]} & 155~MiB\\\addlinespace[3pt]
standard menu & not applicable & not applicable & \mbox{0.106 [0.106--0.137]} & not applicable\\
\botrule
\end{tabular}
{\removelastskip\vskip3pt\tablefootnotefont\raggedright Times are the median [min--max], or the mean \ensuremath{\pm} the SD over repetitions. \ensuremath{\dagger} See Sect.~\ref{sec:8.1}.\par}
\end{threeparttable}
\end{table*}

We estimate \textit{p}\textsubscript{B}(\textit{x}) and \textit{p}\textsubscript{S}(\textit{x}) with locality sensitive hashing, a natural choice for the contrastive embedding, since both measure similarity by the angle between points on the sphere. An estimator streams if it updates in one pass, in fixed memory, at the rate of the stream. For the trigger, the estimator must stream, and hashing meets all three. We compare it with other density estimators on the same embedding (Sect.~\ref{sec:8.1}). We also evaluate the same hashing applied directly to the trigger inputs, without an embedding (Sect.~\ref{sec:8.2}).

\placemark{fig:4}%
\begin{figure*}[t]
\centering
\includegraphics{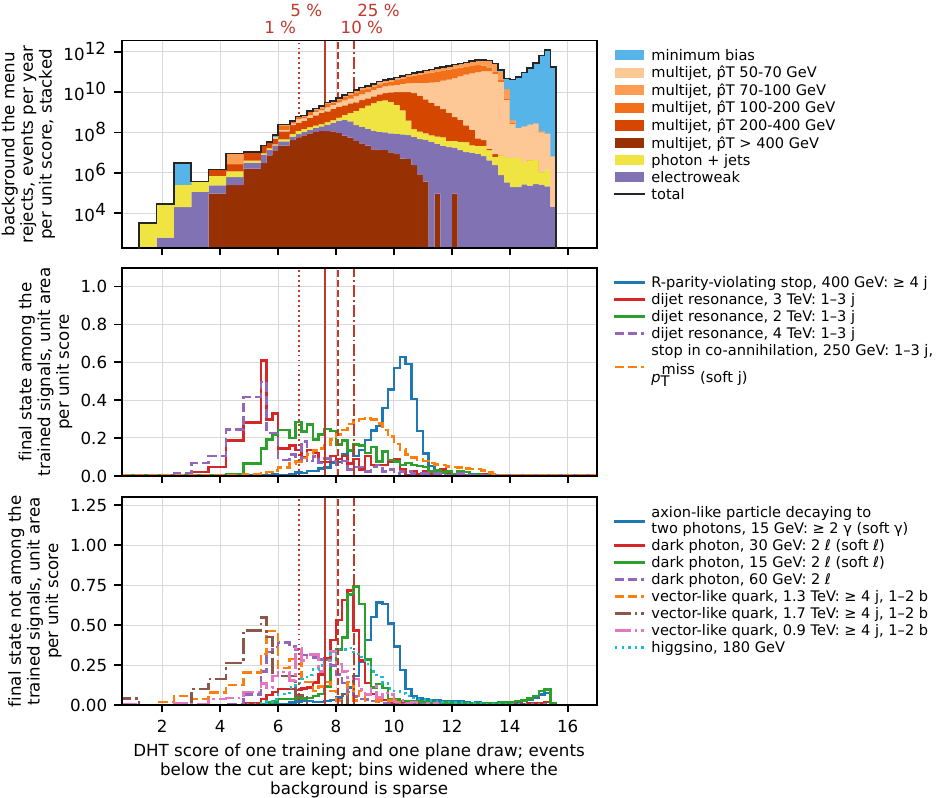}
\caption{The DHT score, the estimate of the background density \textit{p}\textsubscript{B} from the hashed counts, for one typical training and plane draw. Upper: the background the standard menu rejects, per year, stacked by class, with the total outlined. Middle and lower: the never-trained processes the menu rejects, each at unit area, whose final state is (middle) or is not (lower) among the trained signals. The events below the cut, drawn at 1, 5, 10 and 25~\% of the HLT output, are kept.}
\label{fig:4}
\end{figure*}

\runin{sec:3.5.1}{Planes, cells and tables.} T sets of b random hyperplanes cut the sphere of the embedding into cells, so that nearby points tend to share a cell. Each plane gives one bit, the side the event falls on, and the b bits name its cell. Counting the events in each cell represents the data as T tables of 2\textsuperscript{b} cells. Filling and scoring each cost one hash and one memory access per table: an increment to fill, a read to score, of the background count and, for a targeted line, the signal count of the same cell. The memory is fixed by b and T and does not grow with the stream (Fig.~\ref{fig:3}, steps 4 and 5).

The DHT's tables follow ACE~\cite{Luo:2018ace}, but differ in the score. ACE and RACE~\cite{Coleman:2020race} average the counts over the tables, an unbiased estimate of an angular kernel density. The DHT averages their logarithms instead, so that a table where the event's cell is crowded cannot outvote those where it is sparse. That gives up the unbiased density, but we find it keeps more rare events (Tab.~S10). The addition of one to each count keeps the logarithm finite. The logarithm matters only where counts are combined across tables: for a single density estimate, such as a Gaussian, a mixture, nearest neighbours or a kernel, it does not change which events pass a cut. RS-Hash combines its counts the same way (Sect.~\ref{sec:8.1}).

\placemark{tab:3}%
\begin{table*}[t]
\footnotesize\setlength{\tabcolsep}{4pt}
\caption{Throughput of the networks' forward pass, per event, median over batches, excluding moving and preparing the inputs.}
\label{tab:3}
\begin{threeparttable}
\begin{tabular}{>{\raggedright\arraybackslash}p{139.6pt}>{\centering\arraybackslash}p{147.8pt}>{\centering\arraybackslash}p{21.4pt}>{\centering\arraybackslash}p{69.9pt}>{\centering\arraybackslash}p{36.0pt}}
\toprule
\hyphenpenalty=10000\exhyphenpenalty=10000 network & \hyphenpenalty=10000\exhyphenpenalty=10000 device & \hyphenpenalty=10000\exhyphenpenalty=10000 batch & \hyphenpenalty=10000\exhyphenpenalty=10000 time per event, \ensuremath{\mu}s & \hyphenpenalty=10000\exhyphenpenalty=10000 one batch\\
\midrule
HLT embedding & one NVIDIA A30 GPU & 1,024 & 473 (200 batches) & 0.48~s\\
smaller network, on AXOL1TL's inputs & one NVIDIA A30 GPU & 4,096 & 26.4 (200 batches) & 0.11~s\\
HLT embedding & one core of a Xeon Gold 6330, one thread & \leavevmode\phantom{0}\phantom{,}\phantom{0}\phantom{0}1 & 36,080 (200 events) & 0.036~s\\
smaller network, on AXOL1TL's inputs & one core of a Xeon Gold 6330, one thread & 1,024 & 1,688 (200 batches) & 1.7~s\\
\botrule
\end{tabular}
{\removelastskip\vskip3pt\tablefootnotefont\raggedright Each time is a throughput per event within a batch, not a latency, since an event waits for its whole batch. Moving and preparing the inputs and the hash lookup are not included. SC reads the same inputs through a network of the same architecture, so its cost is close to the embedding's.\par}
\end{threeparttable}
\end{table*}

Fig.~\ref{fig:4}\firstref{fig:4} shows the resulting score, evaluated on the background and on the never-trained signals. As expected, the background piles up where events are common, and the signals reach further into the sparse end, which the cut keeps.

At the HL-LHC, scanning on the trained signals alone, we find that more tables capture more. We use 14 bits and 20 tables for cost, and show 80 tables beside them (Sect.~\ref{sec:5.1}), which raise the unique capture only slightly at about four times the update time (Table~\ref{tab:2}\firstref{tab:2}). For Run 3, a similar scan led to 16 bits and 20 tables.

\runin{sec:3.5.2}{Choice of planes.} We consider three ways to draw the b hyperplanes of each table (Fig.~\ref{fig:3}, step 3). First, at random, the default, which uses no information about the signal or background (Sect.~\ref{sec:5}). We repeat every measurement over 20 draws of the random planes. Second, chosen on the trained signals, to see whether steering the cells toward known signals raises the unique capture (Sect.~\ref{sec:5.1}). Third, whitened at tail quantiles, designed for hashing the trigger inputs directly (Sect.~\ref{sec:8.2}), where the space is not a sphere and the background has a scale and shape to follow (Sects.~\ref{sec:5.1} and \ref{sec:8.1}).

\runin{sec:3.5.3}{Hash likelihood ratio.} A targeted line scores each event by the hash likelihood ratio, the logarithm of its signal count minus that of its background count, averaged over tables. The signal tables are filled once, offline, from simulation of the signal model, and preloaded beside the background tables, where they stay fixed. Such sketches were proposed for likelihood-ratio classification on streams (RACE), and here we apply them to a trigger.

\runin{sec:3.5.4}{Streaming cost.} Table~\ref{tab:2} gives the cost per event of each estimator, timed on one core of a Xeon Gold 6330. Hashing updates and scores in about 1~\ensuremath{\mu}s per event. The full-covariance Gaussian also streams, while the mixture, nearest neighbours and kernel densities refit or keep the whole reference set. The cost in the trigger lies in the embedding's forward pass, timed on one NVIDIA A30 GPU and on the same core (Table~\ref{tab:3}\firstref{tab:3}). A streaming GPU system beside the fixed-latency hardware, of the kind A-GHOST proposes~\cite{Xiotidis:2026aghost}, could fill and read count tables of fixed size, potentially at the full crossing rate.

\section{Samples and trigger emulation}\label{sec:4}

We study the DHT on simulated HL-LHC collisions at a pileup of 200, behind Level-1 and HLT menus emulated to the rates of the Phase-2 design, and validate it on recorded Run 3 data (Sect.~\ref{sec:10}). This section first describes the simulated sample, then the emulated trigger, and then the processes held out of training on which the reach is measured. The supplementary material lists every sample (Tabs.~S1 to S3).

\placemark{fig:5}%
\begin{figure}[!tbp]
\centering
\includegraphics{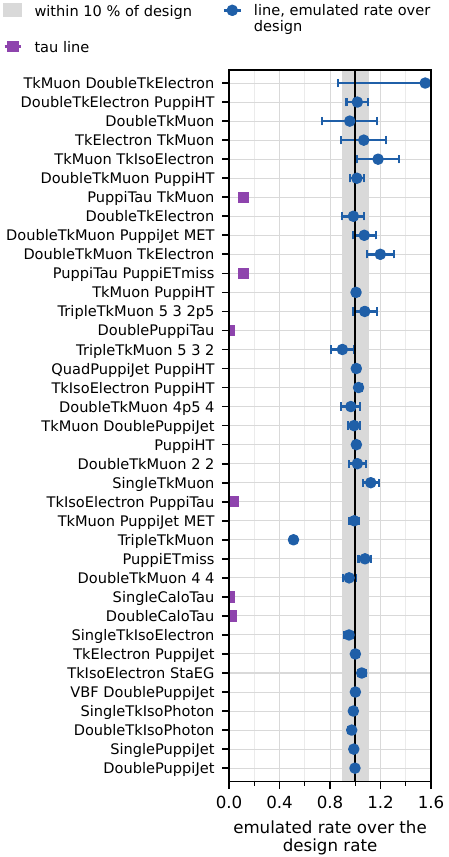}
\caption{Rate of each Level-1 line over its design rate, with the thresholds moved. Most lines without a tau fire within 10~\% of their design rates. The six tau lines, squares, fire far below, since taus are not modelled correctly here (Sect.~\ref{sec:4.2}).}
\label{fig:5}
\end{figure}

\subsection{HL-LHC sample}\label{sec:4.1}

We generate proton collisions at 14~TeV with the event generators MadGraph5~\cite{Alwall:2014mg5amc} and Pythia 8~\cite{Bierlich:2022pythia83}. We pass them through Delphes 3~\cite{deFavereau:2014delphes3}, a fast parametrised simulation of the detector, with an HL-LHC detector card at a mean pileup of 200, tuned to the CMS Phase-2 design~\cite{Zabi:2020gjd,CMS:2021TDR022}. All samples draw their pileup from one shared library of minimum-bias entries, which holds more hard entries than an independent Pythia 8 prediction, so any offset of the hard pileup rate is common to all of them. We generate the background classes of Tab.~S1, mostly minimum bias, with hard QCD in bins of transverse momentum. Bunches cross at 40~MHz, but not every bunch is filled, so crossings with collisions arrive at about 31~MHz~\cite{Apollinari:1705.08830}. Each simulated background event enters the sample once, with a weight equal to the number of crossings it stands for. The weighted sample represents 60~s of the Level-1 accept stream at its design rate, split into two halves (Sect.~\ref{sec:3.4}).

\subsection{Emulated Level-1 and HLT}\label{sec:4.2}

Delphes alone does not reproduce the trigger rates of the Phase-2 design. We tuned it as far as a fast simulation allows, and closed the rest by matching thresholds. The aim is a consistent and representative trigger environment at the HL-LHC, not physics predictions. We did this in six steps:

\begin{enumerate}
\item We tuned the Delphes card toward the Phase-2 design, with a cap on the tail of the calorimeter resolution.
\item We reproduced 37 of the 41 lines of the Phase-2 Level-1 design menu from Delphes objects, first at their published design thresholds; the other four select only events that lines already in the menu accept, so they add nothing to the OR.
\item We apply one lepton isolation to every lepton, rather than per leg of each line. Jets are corrected for pileup, but we apply no pileup-jet identification.
\item Our Delphes card models fake electrons. We added fake photon and fake muon objects, their scale fitted so that the Level-1 photon and muon lines fire at their design rates. In this study, taus are not modelled correctly at Level-1. Modelling them correctly afterwards, we find that the unique capture of the never-trained processes moves negligibly, since few of the chosen signals have taus in the final state.
\item We scaled each line's thresholds by one factor so that it fires at its design rate in this simulation (Tab.~S5). Most lines without a tau land within 10~\% of it (Fig.~\ref{fig:5}\firstref{fig:5}). We normalize the OR of the lines to 350~kHz. This is close to the total rate of the Phase-2 Level-1 design menu itself~\cite{Zabi:2020gjd} and below the 750~kHz the hardware is designed to read out (Sect.~\ref{sec:1}). We move the thresholds rather than weight each crossing, for far better statistics, and check the main results against the weighting.
\item Behind Level-1, we took the CMS Phase-2 simplified HLT menu~\cite{CMS:2021TDR022} and re-matched its thresholds so that its 20 lines together fill the 7.5~kHz output (Tab.~S7). The DHT's budget is added on top of that output.
\end{enumerate}

Both emulated levels are optimistic. Level-1 uses tracks as precise as offline, which a Level-1 trigger will not have. The HLT reads objects as precise as offline, with no HLT reconstruction inefficiency, and a pair of tau-tagged jets stands in for the selection on two tau leptons.

\subsection{The signal processes}\label{sec:4.3}

\placemark{tab:4}%
\begin{table*}[t]
\footnotesize\setlength{\tabcolsep}{4pt}
\caption{The 13 never-trained processes, Tier B (the first fold) and Tier C (the second), with the final state of each, as in Tab.~S20. A prime on the tier marks a process whose final state no trained signal has.}
\label{tab:4}
\begin{tabular}{>{\raggedright\arraybackslash}p{132.2pt}>{\centering\arraybackslash}p{120.3pt}>{\centering\arraybackslash}p{12.1pt}>{\centering\arraybackslash}p{158.1pt}}
\toprule
\hyphenpenalty=10000\exhyphenpenalty=10000 process & \hyphenpenalty=10000\exhyphenpenalty=10000 defining setting & \hyphenpenalty=10000\exhyphenpenalty=10000 tier & \hyphenpenalty=10000\exhyphenpenalty=10000 final state\\
\midrule
R-parity-violating stop, 400~GeV & stop pair 400~GeV, stop to two jets & B & \ensuremath{\geq} 4 j\\\addlinespace[3pt]
dark photon, 30~GeV & Z\textsubscript{d} 30~GeV to ee, \ensuremath{\mu}\ensuremath{\mu}, epsilon 0.03 & B\ensuremath{'} & 2 \ensuremath{\ell} (soft \ensuremath{\ell})\\\addlinespace[3pt]
dark photon, 15~GeV & Z\textsubscript{d} 15~GeV to ee, \ensuremath{\mu}\ensuremath{\mu} & B\ensuremath{'} & 2 \ensuremath{\ell} (soft \ensuremath{\ell})\\\addlinespace[3pt]
dark photon, 60~GeV & Z\textsubscript{d} 60~GeV to ee, \ensuremath{\mu}\ensuremath{\mu} & B\ensuremath{'} & 2 \ensuremath{\ell}\\\addlinespace[3pt]
vector-like quark, 1.3~TeV & T 1.3~TeV, T to W b & B\ensuremath{'} & \ensuremath{\geq} 4 j, 1--2 b\\\addlinespace[3pt]
vector-like quark, 1.7~TeV & T 1.7~TeV, T to W b & B\ensuremath{'} & \ensuremath{\geq} 4 j, 1--2 b\\\addlinespace[3pt]
vector-like quark, 0.9~TeV & T 0.9~TeV, T to W b & B\ensuremath{'} & \ensuremath{\geq} 4 j, 1--2 b\\\addlinespace[3pt]
higgsino, 180~GeV & chargino/neutralino 180~GeV, LSP 165~GeV & B\ensuremath{'} & \ensuremath{\geq} 4 j, \textit{p}\textsubscript{T}\textsuperscript{miss} (soft j) or 1--3 j, 2 \ensuremath{\ell}, \textit{p}\textsubscript{T}\textsuperscript{miss} (soft j, \ensuremath{\ell}) or 2 \ensuremath{\ell}, \textit{p}\textsubscript{T}\textsuperscript{miss} (soft \ensuremath{\ell})\\\addlinespace[3pt]
axion-like particle decaying to two photons, 15~GeV & gg to a, \textit{m}\textsubscript{a} 15~GeV, a to \ensuremath{\gamma}\ensuremath{\gamma} & C\ensuremath{'} & \ensuremath{\geq} 2 \ensuremath{\gamma} (soft \ensuremath{\gamma})\\\addlinespace[3pt]
dijet resonance, 3~TeV & W\ensuremath{'} 3~TeV to qq & C & 1--3 j\\\addlinespace[3pt]
dijet resonance, 2~TeV & W\ensuremath{'} 2~TeV to qq & C & 1--3 j\\\addlinespace[3pt]
dijet resonance, 4~TeV & W\ensuremath{'} 4~TeV to qq & C & 1--3 j\\\addlinespace[3pt]
stop in co-annihilation, 250~GeV & stop 250~GeV, LSP 230~GeV, stop to c LSP & C & 1--3 j, \textit{p}\textsubscript{T}\textsuperscript{miss} (soft j)\\
\botrule
\end{tabular}
\end{table*}

Table~\ref{tab:4}\firstref{tab:4} and Tab.~S20 list the signal processes we produce for this study. They fall into three tiers, drawn at random by family, within four groups of similar signature, before any training. Tier A holds the 35 trained signals. Tiers B and C are two folds of the 13 never-trained processes, on which we measure the reach. No Tier B or C sample enters any training or decision, except where a study explicitly uses one for a specific test. Each fold holds both kinds of never-trained process. Some share a final state with a trained signal, in at least 20~\% of its events, but come from another model. Others have a final state no trained signal has. In Table~\ref{tab:4}, a prime on the tier marks a process whose final state no trained signal has.

\placemark{fig:6}%
\begin{figure}[!tbp]
\centering
\includegraphics{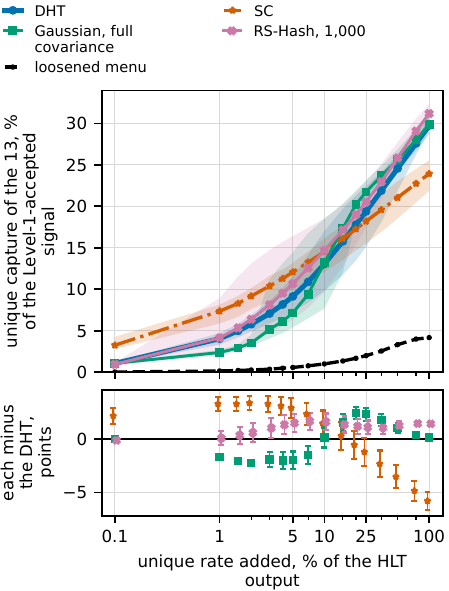}
\caption{Unique capture of the 13 never-trained processes against the unique rate added to the standard menu. Bands span the lowest to the highest training. Lower: the difference from the DHT, in percentage points. The number after RS-Hash is its sample-size parameter.}
\label{fig:6}
\end{figure}

For the targeted lines (Sect.~\ref{sec:7.1}), each of the 13 never-trained processes serves as a channel. Each is split into a discovery half, which builds its signal table or trains its targeted SC, a classifier for that channel alone, and a test half, on which it is measured. The standard menu already accepts between about 6~\% and 99~\% of a channel's test half (Tab.~S3), which limits what each channel can gain. Vector-boson-fusion Higgs to invisible, a trained process with events held out, serves as a control and is not in the 13-channel mean.

\placemark{fig:7}%
\begin{figure*}[!tp]
\centering
\includegraphics{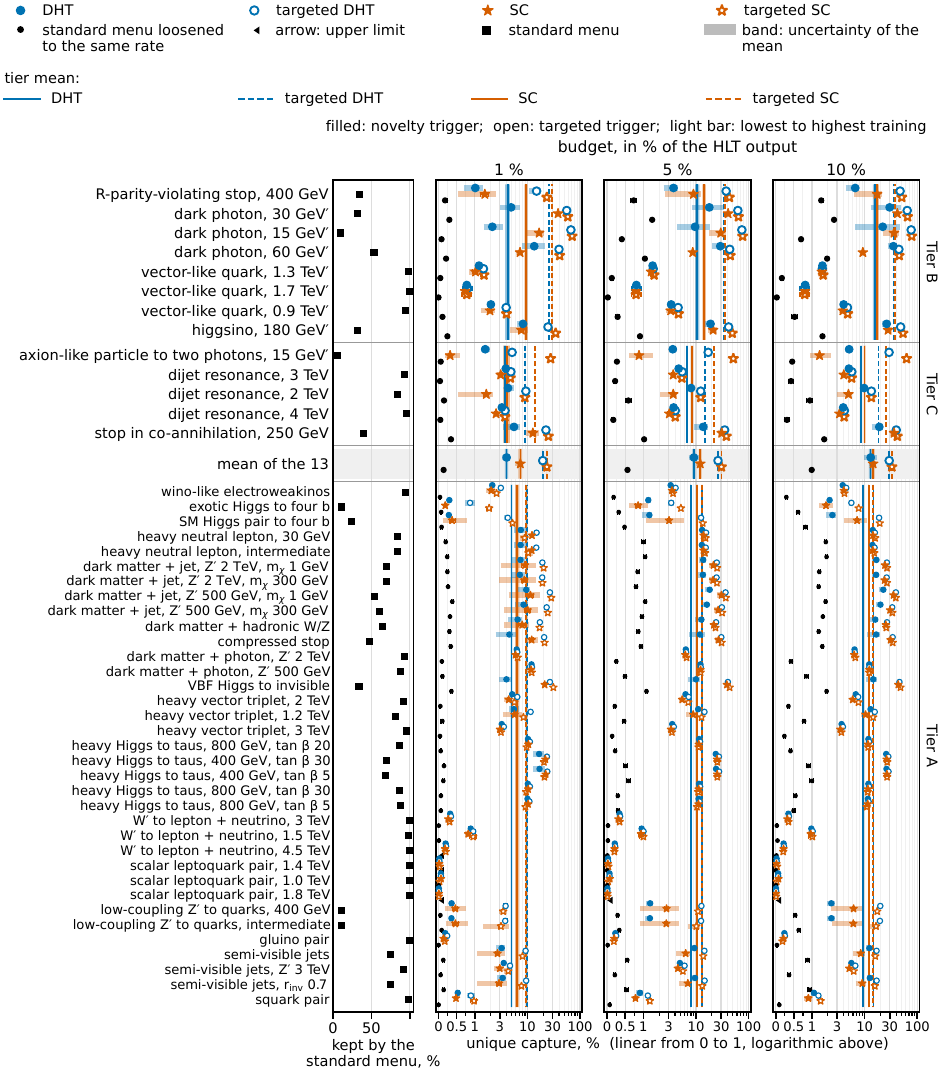}
\caption{Unique capture of each process beyond the standard menu, at three budgets, grouped by tier, with the mean of the never-trained processes shaded and the trained processes below. Filled markers are the novelty trigger, and open markers the targeted trigger. Left: the share of each process the standard menu keeps. Vertical lines mark the mean of each tier. Shaded bands around them give the uncertainty of the mean. Error bars are the statistical uncertainty, and light bars span the trainings. The axis is linear at small capture and logarithmic above. A prime marks a process whose final state no trained signal has, as in Table~\ref{tab:4}.}
\label{fig:7}
\end{figure*}

\placemark{fig:8}%
\begin{figure*}[t]
\centering
\includegraphics{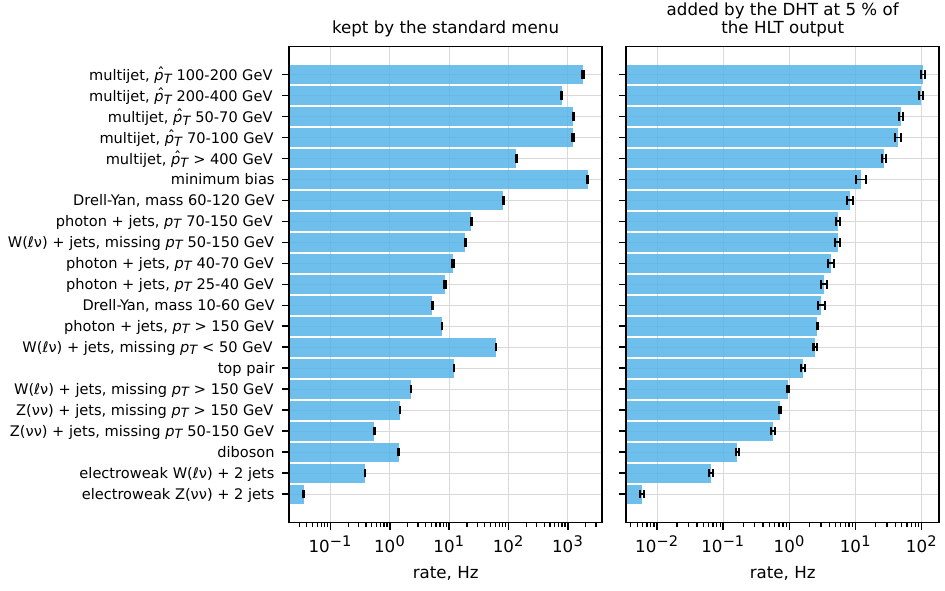}
\caption{Left: the background rate the standard menu keeps, by process. Right: the background rate the DHT adds beyond it at 5~\% of the HLT output. Errors: the statistical uncertainty for the menu, and the statistical uncertainty and spread over plane draws joined for the DHT.}
\label{fig:8}
\end{figure*}

\placemark{fig:9}%
\begin{figure}[!tbp]
\centering
\includegraphics{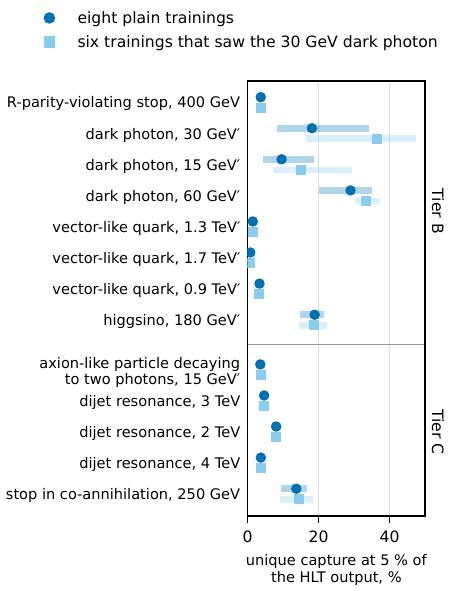}
\caption{Unique capture at 5~\% of the HLT output, process by process, for the eight plain trainings and for the six that saw the 30~GeV dark photon. Points mark the mean, and lines span the lowest to the highest training.}
\label{fig:9}
\end{figure}

\placemark{fig:10}%
\begin{figure}[!tbp]
\centering
\includegraphics{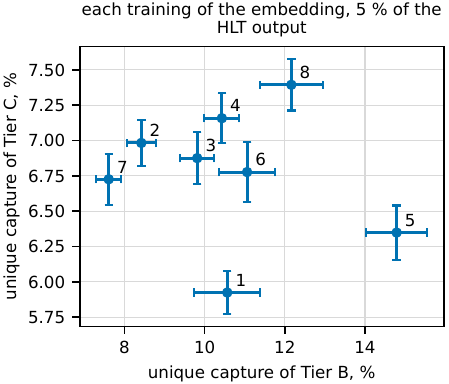}
\caption{Unique capture of Tier C against Tier B at 5~\% of the HLT output, for each of the eight trainings. Each bar joins the statistical uncertainty and the spread over plane draws.}
\label{fig:10}
\end{figure}

\placemark{fig:12}%
\begin{figure}[!tbp]
\centering
\includegraphics{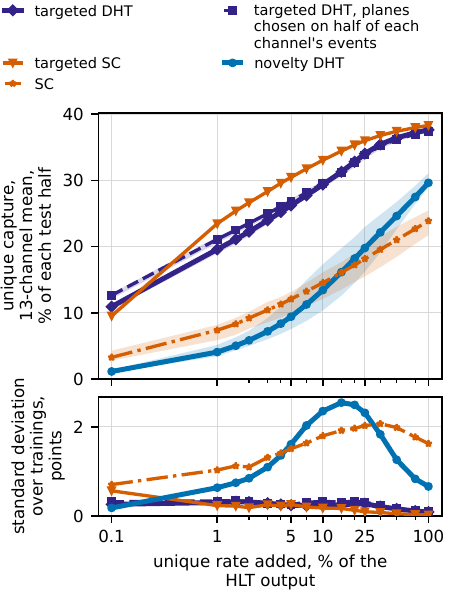}
\caption{The targeted trigger: mean unique capture of the 13 channels against the unique rate added. Shown are the targeted DHT, with random planes and with planes chosen on each channel, the targeted SC, the novelty DHT and SC. Bands span the lowest to the highest training. Lower: the standard deviation over trainings, in percentage points.}
\label{fig:12}
\end{figure}

\placemark{fig:14}%
\begin{figure*}[t]
\centering
\includegraphics{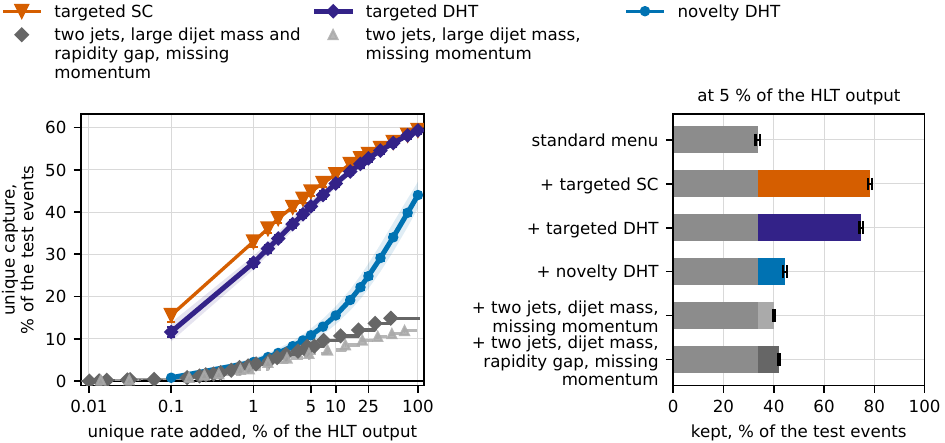}
\caption{Higgs to invisible, on held-out test events that pass Level-1. Left: what each trigger keeps beyond the standard menu, against the unique background rate added, for the targeted DHT, the novelty DHT, the targeted SC and two hand-built lines: two jets with a large dijet mass and missing momentum, without and with a large rapidity gap. Right: at 5~\% of the HLT output, the standard menu's share with each trigger's added share stacked on it. Bands span one standard deviation over the trainings of the DHT.}
\label{fig:14}
\end{figure*}

\section{The novelty and targeted triggers at the HLT}\label{sec:5}

\placemark{fig:11}%
\begin{figure*}[t]
\centering
\includegraphics{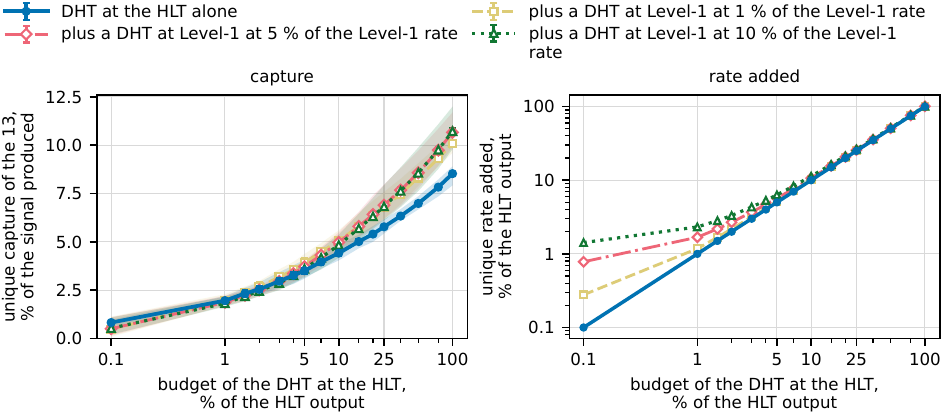}
\caption{Unique capture of the 13 never-trained processes, in \% of the signal produced, against the budget of the DHT at the HLT, alone and with a DHT at Level-1 at 1, 5 or 10~\% of the Level-1 rate. Right: the unique rate each adds. Bands span the lowest to the highest training. The two DHTs take shares of different rates, Level-1's and the HLT's.}
\label{fig:11}
\end{figure*}

This section evaluates the novelty trigger and the targeted trigger at the HLT. For the novelty trigger, it first shows what the trigger adds beside the standard menu, then what it keeps, signal and background, then how much that depends on the training of the embedding, and last how it depends on matching the emulated Level-1. Every capture is the unique capture, averaged with equal weight over the 13 never-trained processes and over the trainings. In the figures, the band spans the lowest to the highest training.

\placemark{tab:5}%
\begin{table*}[t]
\footnotesize\setlength{\tabcolsep}{3pt}
\caption{Unique capture of the 13 never-trained processes beyond the standard menu, in \% of their signal accepted at Level-1, at four budgets. Below the first row, each row is an alternative minus the DHT, positive where it keeps more, bold beyond two errors.}
\label{tab:5}
\begin{tabular}{>{\raggedright\arraybackslash}p{58mm}>{\centering\arraybackslash}p{\dimexpr(\textwidth-58mm-10\tabcolsep)/4\relax}>{\centering\arraybackslash}p{\dimexpr(\textwidth-58mm-10\tabcolsep)/4\relax}>{\centering\arraybackslash}p{\dimexpr(\textwidth-58mm-10\tabcolsep)/4\relax}>{\centering\arraybackslash}p{\dimexpr(\textwidth-58mm-10\tabcolsep)/4\relax}}
\toprule
\hyphenpenalty=10000 the 13 never-trained processes & \hyphenpenalty=10000 1~\% of the HLT output (75~Hz) & \hyphenpenalty=10000 5~\% of the HLT output (375~Hz) & \hyphenpenalty=10000 10~\% of the HLT output (750~Hz) & \hyphenpenalty=10000 25~\% of the HLT output (1,875~Hz)\\
\midrule
DHT, mean of eight trainings by 20 plane draws & \ALtwo{\ALwb{{\boldmath\bfseries +0.00\kern2pt$\pm$\kern2pt0.00}}{\ALib{{\boldmath\bfseries +0}}{4}.03\kern2pt$\pm$\kern2pt0.12}}{{\boldmath\bfseries +0.00\kern2pt$\pm$\kern2pt0.00}}{$\pm$\,0.06\,$\pm$\,0.18} & \ALtwo{\ALwb{{\boldmath\bfseries +0.00\kern2pt$\pm$\kern2pt0.00}}{\ALib{{\boldmath\bfseries +0}}{9}.13\kern2pt$\pm$\kern2pt0.13}}{{\boldmath\bfseries +0.00\kern2pt$\pm$\kern2pt0.00}}{$\pm$\,0.13\,$\pm$\,0.46} & \ALtwo{\ALwb{{\boldmath\bfseries +00.00\kern2pt$\pm$\kern2pt0.00}}{\ALib{{\boldmath\bfseries +00}}{13}.05\kern2pt$\pm$\kern2pt0.14}}{{\boldmath\bfseries +00.00\kern2pt$\pm$\kern2pt0.00}}{$\pm$\,0.17\,$\pm$\,0.77} & \ALtwo{\ALwb{{\boldmath\bfseries +00.00\kern2pt$\pm$\kern2pt0.00}}{\ALib{{\boldmath\bfseries +00}}{19}.38\kern2pt$\pm$\kern2pt0.11}}{{\boldmath\bfseries +00.00\kern2pt$\pm$\kern2pt0.00}}{$\pm$\,0.18\,$\pm$\,0.80}\\\addlinespace[2pt]
\multicolumn{5}{l}{\textit{references}}\\[1pt]
SC, cut directly, four trainings & {\boldmath\bfseries \ALwb{{\boldmath\bfseries +0.00\kern2pt$\pm$\kern2pt0.00}}{\ALib{{\boldmath\bfseries +0}}{+3}.32\kern2pt$\pm$\kern2pt0.64}} & {\boldmath\bfseries \ALwb{{\boldmath\bfseries +0.00\kern2pt$\pm$\kern2pt0.00}}{\ALib{{\boldmath\bfseries +0}}{+2}.94\kern2pt$\pm$\kern2pt0.92}} & \ALwb{{\boldmath\bfseries +00.00\kern2pt$\pm$\kern2pt0.00}}{\ALib{{\boldmath\bfseries +00}}{+1}.48\kern2pt$\pm$\kern2pt1.22} & \ALwb{{\boldmath\bfseries +00.00\kern2pt$\pm$\kern2pt0.00}}{\ALib{{\boldmath\bfseries +00}}{\ensuremath{-}1}.20\kern2pt$\pm$\kern2pt1.31}\\\addlinespace[2pt]
standard menu loosened to the same rate & {\boldmath\bfseries \ALwb{{\boldmath\bfseries +0.00\kern2pt$\pm$\kern2pt0.00}}{\ALib{{\boldmath\bfseries +0}}{\ensuremath{-}3}.89\kern2pt$\pm$\kern2pt0.23}} & {\boldmath\bfseries \ALwb{{\boldmath\bfseries +0.00\kern2pt$\pm$\kern2pt0.00}}{\ALib{{\boldmath\bfseries +0}}{\ensuremath{-}8}.57\kern2pt$\pm$\kern2pt0.50}} & {\boldmath\bfseries \ALwb{{\boldmath\bfseries +00.00\kern2pt$\pm$\kern2pt0.00}}{\ALib{{\boldmath\bfseries +00}}{\ensuremath{-}12}.06\kern2pt$\pm$\kern2pt0.80}} & {\boldmath\bfseries \ALwb{{\boldmath\bfseries +00.00\kern2pt$\pm$\kern2pt0.00}}{\ALib{{\boldmath\bfseries +00}}{\ensuremath{-}17}.39\kern2pt$\pm$\kern2pt0.83}}\\\addlinespace[2pt]
\multicolumn{5}{l}{\textit{other density estimates on the embedding}}\\[1pt]
Gaussian mixture, eight components, one fit per training\ensuremath{\dagger} & \ALwb{{\boldmath\bfseries +0.00\kern2pt$\pm$\kern2pt0.00}}{\ALib{{\boldmath\bfseries +0}}{+2}.08\kern2pt$\pm$\kern2pt1.28} & \ALwb{{\boldmath\bfseries +0.00\kern2pt$\pm$\kern2pt0.00}}{\ALib{{\boldmath\bfseries +0}}{+1}.88\kern2pt$\pm$\kern2pt1.54} & \ALwb{{\boldmath\bfseries +00.00\kern2pt$\pm$\kern2pt0.00}}{\ALib{{\boldmath\bfseries +00}}{+1}.43\kern2pt$\pm$\kern2pt1.37} & \ALwb{{\boldmath\bfseries +00.00\kern2pt$\pm$\kern2pt0.00}}{\ALib{{\boldmath\bfseries +00}}{\ensuremath{-}0}.49\kern2pt$\pm$\kern2pt1.50}\\\addlinespace[2pt]
RS-Hash, 100,000\ensuremath{\dagger} & \ALwb{{\boldmath\bfseries +0.00\kern2pt$\pm$\kern2pt0.00}}{\ALib{{\boldmath\bfseries +0}}{+0}.29\kern2pt$\pm$\kern2pt0.29} & {\boldmath\bfseries \ALwb{{\boldmath\bfseries +0.00\kern2pt$\pm$\kern2pt0.00}}{\ALib{{\boldmath\bfseries +0}}{+1}.22\kern2pt$\pm$\kern2pt0.50}} & {\boldmath\bfseries \ALwb{{\boldmath\bfseries +00.00\kern2pt$\pm$\kern2pt0.00}}{\ALib{{\boldmath\bfseries +00}}{+1}.90\kern2pt$\pm$\kern2pt0.54}} & {\boldmath\bfseries \ALwb{{\boldmath\bfseries +00.00\kern2pt$\pm$\kern2pt0.00}}{\ALib{{\boldmath\bfseries +00}}{+1}.94\kern2pt$\pm$\kern2pt0.59}}\\\addlinespace[2pt]
RS-Hash, 1,000 & \ALwb{{\boldmath\bfseries +0.00\kern2pt$\pm$\kern2pt0.00}}{\ALib{{\boldmath\bfseries +0}}{+0}.10\kern2pt$\pm$\kern2pt0.63} & \ALwb{{\boldmath\bfseries +0.00\kern2pt$\pm$\kern2pt0.00}}{\ALib{{\boldmath\bfseries +0}}{+1}.52\kern2pt$\pm$\kern2pt0.85} & {\boldmath\bfseries \ALwb{{\boldmath\bfseries +00.00\kern2pt$\pm$\kern2pt0.00}}{\ALib{{\boldmath\bfseries +00}}{+1}.63\kern2pt$\pm$\kern2pt0.79}} & \ALwb{{\boldmath\bfseries +00.00\kern2pt$\pm$\kern2pt0.00}}{\ALib{{\boldmath\bfseries +00}}{+1}.12\kern2pt$\pm$\kern2pt0.64}\\\addlinespace[2pt]
angular kernel, exponent \ensuremath{\kappa} 22\ensuremath{\dagger} & {\boldmath\bfseries \ALwb{{\boldmath\bfseries +0.00\kern2pt$\pm$\kern2pt0.00}}{\ALib{{\boldmath\bfseries +0}}{\ensuremath{-}1}.32\kern2pt$\pm$\kern2pt0.22}} & {\boldmath\bfseries \ALwb{{\boldmath\bfseries +0.00\kern2pt$\pm$\kern2pt0.00}}{\ALib{{\boldmath\bfseries +0}}{\ensuremath{-}3}.36\kern2pt$\pm$\kern2pt0.42}} & {\boldmath\bfseries \ALwb{{\boldmath\bfseries +00.00\kern2pt$\pm$\kern2pt0.00}}{\ALib{{\boldmath\bfseries +00}}{\ensuremath{-}4}.88\kern2pt$\pm$\kern2pt0.69}} & {\boldmath\bfseries \ALwb{{\boldmath\bfseries +00.00\kern2pt$\pm$\kern2pt0.00}}{\ALib{{\boldmath\bfseries +00}}{\ensuremath{-}6}.41\kern2pt$\pm$\kern2pt0.96}}\\\addlinespace[2pt]
angular kernel, exponent \ensuremath{\kappa} 18\ensuremath{\dagger} & {\boldmath\bfseries \ALwb{{\boldmath\bfseries +0.00\kern2pt$\pm$\kern2pt0.00}}{\ALib{{\boldmath\bfseries +0}}{\ensuremath{-}1}.66\kern2pt$\pm$\kern2pt0.21}} & {\boldmath\bfseries \ALwb{{\boldmath\bfseries +0.00\kern2pt$\pm$\kern2pt0.00}}{\ALib{{\boldmath\bfseries +0}}{\ensuremath{-}3}.95\kern2pt$\pm$\kern2pt0.42}} & {\boldmath\bfseries \ALwb{{\boldmath\bfseries +00.00\kern2pt$\pm$\kern2pt0.00}}{\ALib{{\boldmath\bfseries +00}}{\ensuremath{-}5}.71\kern2pt$\pm$\kern2pt0.73}} & {\boldmath\bfseries \ALwb{{\boldmath\bfseries +00.00\kern2pt$\pm$\kern2pt0.00}}{\ALib{{\boldmath\bfseries +00}}{\ensuremath{-}7}.41\kern2pt$\pm$\kern2pt0.86}}\\\addlinespace[2pt]
angular kernel, exponent \ensuremath{\kappa} 12 & {\boldmath\bfseries \ALwb{{\boldmath\bfseries +0.00\kern2pt$\pm$\kern2pt0.00}}{\ALib{{\boldmath\bfseries +0}}{\ensuremath{-}1}.98\kern2pt$\pm$\kern2pt0.21}} & {\boldmath\bfseries \ALwb{{\boldmath\bfseries +0.00\kern2pt$\pm$\kern2pt0.00}}{\ALib{{\boldmath\bfseries +0}}{\ensuremath{-}4}.98\kern2pt$\pm$\kern2pt0.45}} & {\boldmath\bfseries \ALwb{{\boldmath\bfseries +00.00\kern2pt$\pm$\kern2pt0.00}}{\ALib{{\boldmath\bfseries +00}}{\ensuremath{-}6}.97\kern2pt$\pm$\kern2pt0.81}} & {\boldmath\bfseries \ALwb{{\boldmath\bfseries +00.00\kern2pt$\pm$\kern2pt0.00}}{\ALib{{\boldmath\bfseries +00}}{\ensuremath{-}9}.23\kern2pt$\pm$\kern2pt0.76}}\\\addlinespace[2pt]
Gaussian, full covariance & {\boldmath\bfseries \ALwb{{\boldmath\bfseries +0.00\kern2pt$\pm$\kern2pt0.00}}{\ALib{{\boldmath\bfseries +0}}{\ensuremath{-}1}.67\kern2pt$\pm$\kern2pt0.18}} & {\boldmath\bfseries \ALwb{{\boldmath\bfseries +0.00\kern2pt$\pm$\kern2pt0.00}}{\ALib{{\boldmath\bfseries +0}}{\ensuremath{-}1}.99\kern2pt$\pm$\kern2pt0.83}} & \ALwb{{\boldmath\bfseries +00.00\kern2pt$\pm$\kern2pt0.00}}{\ALib{{\boldmath\bfseries +00}}{+0}.16\kern2pt$\pm$\kern2pt0.94} & {\boldmath\bfseries \ALwb{{\boldmath\bfseries +00.00\kern2pt$\pm$\kern2pt0.00}}{\ALib{{\boldmath\bfseries +00}}{+2}.35\kern2pt$\pm$\kern2pt0.60}}\\\addlinespace[2pt]
nearest neighbours, k 128 & {\boldmath\bfseries \ALwb{{\boldmath\bfseries +0.00\kern2pt$\pm$\kern2pt0.00}}{\ALib{{\boldmath\bfseries +0}}{\ensuremath{-}1}.81\kern2pt$\pm$\kern2pt0.20}} & {\boldmath\bfseries \ALwb{{\boldmath\bfseries +0.00\kern2pt$\pm$\kern2pt0.00}}{\ALib{{\boldmath\bfseries +0}}{\ensuremath{-}4}.72\kern2pt$\pm$\kern2pt0.43}} & {\boldmath\bfseries \ALwb{{\boldmath\bfseries +00.00\kern2pt$\pm$\kern2pt0.00}}{\ALib{{\boldmath\bfseries +00}}{\ensuremath{-}7}.14\kern2pt$\pm$\kern2pt0.74}} & {\boldmath\bfseries \ALwb{{\boldmath\bfseries +00.00\kern2pt$\pm$\kern2pt0.00}}{\ALib{{\boldmath\bfseries +00}}{\ensuremath{-}10}.67\kern2pt$\pm$\kern2pt0.72}}\\\addlinespace[2pt]
\multicolumn{5}{l}{\textit{the training}}\\[1pt]
six trainings that also saw the 30~GeV dark photon, minus the eight plain trainings on the same events\textsuperscript{c} & {\boldmath\bfseries \ALwb{{\boldmath\bfseries +0.00\kern2pt$\pm$\kern2pt0.00}}{\ALib{{\boldmath\bfseries +0}}{+0}.90\kern2pt$\pm$\kern2pt0.41}} & {\boldmath\bfseries \ALwb{{\boldmath\bfseries +0.00\kern2pt$\pm$\kern2pt0.00}}{\ALib{{\boldmath\bfseries +0}}{+2}.26\kern2pt$\pm$\kern2pt0.91}} & \ALwb{{\boldmath\bfseries +00.00\kern2pt$\pm$\kern2pt0.00}}{\ALib{{\boldmath\bfseries +00}}{+2}.26\kern2pt$\pm$\kern2pt1.13} & \ALwb{{\boldmath\bfseries +00.00\kern2pt$\pm$\kern2pt0.00}}{\ALib{{\boldmath\bfseries +00}}{+1}.81\kern2pt$\pm$\kern2pt1.03}\\\addlinespace[2pt]
\multicolumn{5}{l}{\textit{the hash}}\\[1pt]
DHT, planes chosen on the trained signals, which assumes steering & {\boldmath\bfseries \ALwb{{\boldmath\bfseries +0.00\kern2pt$\pm$\kern2pt0.00}}{\ALib{{\boldmath\bfseries +0}}{+0}.66\kern2pt$\pm$\kern2pt0.15}} & {\boldmath\bfseries \ALwb{{\boldmath\bfseries +0.00\kern2pt$\pm$\kern2pt0.00}}{\ALib{{\boldmath\bfseries +0}}{+3}.10\kern2pt$\pm$\kern2pt0.39}} & {\boldmath\bfseries \ALwb{{\boldmath\bfseries +00.00\kern2pt$\pm$\kern2pt0.00}}{\ALib{{\boldmath\bfseries +00}}{+4}.74\kern2pt$\pm$\kern2pt0.54}} & {\boldmath\bfseries \ALwb{{\boldmath\bfseries +00.00\kern2pt$\pm$\kern2pt0.00}}{\ALib{{\boldmath\bfseries +00}}{+3}.32\kern2pt$\pm$\kern2pt0.79}}\\\addlinespace[2pt]
DHT, 80 tables in place of 20\ensuremath{\dagger} & {\boldmath\bfseries \ALwb{{\boldmath\bfseries +0.00\kern2pt$\pm$\kern2pt0.00}}{\ALib{{\boldmath\bfseries +0}}{+0}.48\kern2pt$\pm$\kern2pt0.12}} & \ALwb{{\boldmath\bfseries +0.00\kern2pt$\pm$\kern2pt0.00}}{\ALib{{\boldmath\bfseries +0}}{+0}.62\kern2pt$\pm$\kern2pt0.33} & {\boldmath\bfseries \ALwb{{\boldmath\bfseries +00.00\kern2pt$\pm$\kern2pt0.00}}{\ALib{{\boldmath\bfseries +00}}{+0}.88\kern2pt$\pm$\kern2pt0.40}} & {\boldmath\bfseries \ALwb{{\boldmath\bfseries +00.00\kern2pt$\pm$\kern2pt0.00}}{\ALib{{\boldmath\bfseries +00}}{+1}.72\kern2pt$\pm$\kern2pt0.41}}\\\addlinespace[2pt]
DHT, whitened planes at tail quantiles & {\boldmath\bfseries \ALwb{{\boldmath\bfseries +0.00\kern2pt$\pm$\kern2pt0.00}}{\ALib{{\boldmath\bfseries +0}}{\ensuremath{-}1}.25\kern2pt$\pm$\kern2pt0.19}} & {\boldmath\bfseries \ALwb{{\boldmath\bfseries +0.00\kern2pt$\pm$\kern2pt0.00}}{\ALib{{\boldmath\bfseries +0}}{\ensuremath{-}2}.52\kern2pt$\pm$\kern2pt0.29}} & {\boldmath\bfseries \ALwb{{\boldmath\bfseries +00.00\kern2pt$\pm$\kern2pt0.00}}{\ALib{{\boldmath\bfseries +00}}{\ensuremath{-}3}.14\kern2pt$\pm$\kern2pt0.42}} & {\boldmath\bfseries \ALwb{{\boldmath\bfseries +00.00\kern2pt$\pm$\kern2pt0.00}}{\ALib{{\boldmath\bfseries +00}}{\ensuremath{-}2}.53\kern2pt$\pm$\kern2pt0.53}}\\\addlinespace[2pt]
\multicolumn{5}{l}{\textit{other representations}}\\[1pt]
DHT on the output sphere of SC, four trainings of SC, minus the DHT on the same rows\textsuperscript{c} & {\boldmath\bfseries \ALwb{{\boldmath\bfseries +0.00\kern2pt$\pm$\kern2pt0.00}}{\ALib{{\boldmath\bfseries +0}}{\ensuremath{-}1}.79\kern2pt$\pm$\kern2pt0.33}} & {\boldmath\bfseries \ALwb{{\boldmath\bfseries +0.00\kern2pt$\pm$\kern2pt0.00}}{\ALib{{\boldmath\bfseries +0}}{\ensuremath{-}2}.27\kern2pt$\pm$\kern2pt0.68}} & \ALwb{{\boldmath\bfseries +00.00\kern2pt$\pm$\kern2pt0.00}}{\ALib{{\boldmath\bfseries +00}}{+0}.73\kern2pt$\pm$\kern2pt1.53} & \ALwb{{\boldmath\bfseries +00.00\kern2pt$\pm$\kern2pt0.00}}{\ALib{{\boldmath\bfseries +00}}{+1}.89\kern2pt$\pm$\kern2pt1.11}\\\addlinespace[2pt]
\textit{total uncertainty of the DHT row, the three joined} & \ALwb{{\boldmath\bfseries +0.00\kern2pt$\pm$\kern2pt0.00}}{\ALib{{\boldmath\bfseries +0}}{0}.23} & \ALwb{{\boldmath\bfseries +0.00\kern2pt$\pm$\kern2pt0.00}}{\ALib{{\boldmath\bfseries +0}}{0}.49} & \ALwb{{\boldmath\bfseries +00.00\kern2pt$\pm$\kern2pt0.00}}{\ALib{{\boldmath\bfseries +00}}{0}.80} & \ALwb{{\boldmath\bfseries +00.00\kern2pt$\pm$\kern2pt0.00}}{\ALib{{\boldmath\bfseries +00}}{0}.83}\\\addlinespace[2pt]
\botrule
\end{tabular}
{\removelastskip\vskip3pt\tablefootnotefont\raggedright \textit{c: the difference from the DHT on the same events}\par}
{\removelastskip\vskip3pt\tablefootnotefont\raggedright \textit{Errors: first row, value \ensuremath{\pm} statistical uncertainty \ensuremath{\pm} spread over plane draws \ensuremath{\pm} spread over trainings; other rows, the full uncertainty of the difference; \ensuremath{\dagger}, an upper bound.}\par}
\end{table*}

Given a model of a signal, or of a family of signals sharing a final state, the DHT can preload the signal's density in the same cells from simulation, and score each event by the ratio of the signal density to the background density. This is the trigger-level counterpart of a targeted analysis, and the top rung of the ladder of assumptions (Sect.~\ref{sec:3.3}). We call this the targeted DHT. Here we treat each of the 13 processes held out of training in Tiers B and C as a target, or channel: half of its events build the signal model, and the other half measure the capture. We also treat Higgs to invisible as a target, a benchmark for the HL-LHC programme, for which experiments already run a dedicated trigger line. Sections~\ref{sec:7.1} and \ref{sec:7.2} compare the targeted DHT with a targeted SC, then with the dedicated line for Higgs to invisible.

\subsection{Unique signal capture}\label{sec:5.1}

\placemark{tab:6}%
\begin{table*}[t]
\footnotesize\setlength{\tabcolsep}{3pt}
\caption{Unique capture of the two folds, in the form of Table~\ref{tab:5}: Tier B in the upper block and Tier C in the lower. A dash marks a cell not measured.}
\label{tab:6}
\begin{tabular}{>{\raggedright\arraybackslash}p{58mm}>{\centering\arraybackslash}p{\dimexpr(\textwidth-58mm-10\tabcolsep)/4\relax}>{\centering\arraybackslash}p{\dimexpr(\textwidth-58mm-10\tabcolsep)/4\relax}>{\centering\arraybackslash}p{\dimexpr(\textwidth-58mm-10\tabcolsep)/4\relax}>{\centering\arraybackslash}p{\dimexpr(\textwidth-58mm-10\tabcolsep)/4\relax}}
\toprule
\hyphenpenalty=10000  & \hyphenpenalty=10000 1~\% of the HLT output (75~Hz) & \hyphenpenalty=10000 5~\% of the HLT output (375~Hz) & \hyphenpenalty=10000 10~\% of the HLT output (750~Hz) & \hyphenpenalty=10000 25~\% of the HLT output (1,875~Hz)\\
\midrule
\multicolumn{5}{l}{{\boldmath\bfseries Tier B, eight processes}}\\[1pt]
DHT, mean of eight trainings by 20 plane draws & \ALtwo{\ALwb{{\boldmath\bfseries +0.00\kern2pt$\pm$\kern2pt0.00}}{\ALib{{\boldmath\bfseries +0}}{4}.23\kern2pt$\pm$\kern2pt0.14}}{{\boldmath\bfseries +0.00\kern2pt$\pm$\kern2pt0.00}}{$\pm$\,0.09\,$\pm$\,0.31} & \ALtwo{\ALwb{{\boldmath\bfseries +00.00\kern2pt$\pm$\kern2pt0.00}}{\ALib{{\boldmath\bfseries +00}}{10}.61\kern2pt$\pm$\kern2pt0.17}}{{\boldmath\bfseries +00.00\kern2pt$\pm$\kern2pt0.00}}{$\pm$\,0.21\,$\pm$\,0.76} & \ALtwo{\ALwb{{\boldmath\bfseries +00.00\kern2pt$\pm$\kern2pt0.00}}{\ALib{{\boldmath\bfseries +00}}{15}.84\kern2pt$\pm$\kern2pt0.18}}{{\boldmath\bfseries +00.00\kern2pt$\pm$\kern2pt0.00}}{$\pm$\,0.28\,$\pm$\,1.26} & \ALtwo{\ALwb{{\boldmath\bfseries +00.00\kern2pt$\pm$\kern2pt0.00}}{\ALib{{\boldmath\bfseries +00}}{24}.09\kern2pt$\pm$\kern2pt0.14}}{{\boldmath\bfseries +00.00\kern2pt$\pm$\kern2pt0.00}}{$\pm$\,0.28\,$\pm$\,1.27}\\\addlinespace[1.6pt]
\multicolumn{5}{l}{\textit{references}}\\[1pt]
SC, cut directly, four trainings & {\boldmath\bfseries \ALwb{{\boldmath\bfseries +0.00\kern2pt$\pm$\kern2pt0.00}}{\ALib{{\boldmath\bfseries +0}}{+5}.18\kern2pt$\pm$\kern2pt0.75}} & {\boldmath\bfseries \ALwb{{\boldmath\bfseries +00.00\kern2pt$\pm$\kern2pt0.00}}{\ALib{{\boldmath\bfseries +00}}{+3}.72\kern2pt$\pm$\kern2pt1.34}} & \ALwb{{\boldmath\bfseries +00.00\kern2pt$\pm$\kern2pt0.00}}{\ALib{{\boldmath\bfseries +00}}{+1}.52\kern2pt$\pm$\kern2pt1.88} & \ALwb{{\boldmath\bfseries +00.00\kern2pt$\pm$\kern2pt0.00}}{\ALib{{\boldmath\bfseries +00}}{\ensuremath{-}1}.93\kern2pt$\pm$\kern2pt1.99}\\\addlinespace[1.6pt]
standard menu loosened to the same rate & {\boldmath\bfseries \ALwb{{\boldmath\bfseries +0.00\kern2pt$\pm$\kern2pt0.00}}{\ALib{{\boldmath\bfseries +0}}{\ensuremath{-}4}.08\kern2pt$\pm$\kern2pt0.35}} & {\boldmath\bfseries \ALwb{{\boldmath\bfseries +00.00\kern2pt$\pm$\kern2pt0.00}}{\ALib{{\boldmath\bfseries +00}}{\ensuremath{-}9}.98\kern2pt$\pm$\kern2pt0.80}} & {\boldmath\bfseries \ALwb{{\boldmath\bfseries +00.00\kern2pt$\pm$\kern2pt0.00}}{\ALib{{\boldmath\bfseries +00}}{\ensuremath{-}14}.71\kern2pt$\pm$\kern2pt1.31}} & {\boldmath\bfseries \ALwb{{\boldmath\bfseries +00.00\kern2pt$\pm$\kern2pt0.00}}{\ALib{{\boldmath\bfseries +00}}{\ensuremath{-}21}.81\kern2pt$\pm$\kern2pt1.31}}\\\addlinespace[1.6pt]
\multicolumn{5}{l}{\textit{other density estimates on the embedding}}\\[1pt]
Gaussian mixture, eight components, one fit per training\ensuremath{\dagger} & \ALwb{{\boldmath\bfseries +0.00\kern2pt$\pm$\kern2pt0.00}}{\ALib{{\boldmath\bfseries +0}}{+3}.36\kern2pt$\pm$\kern2pt2.13} & \ALwb{{\boldmath\bfseries +00.00\kern2pt$\pm$\kern2pt0.00}}{\ALib{{\boldmath\bfseries +00}}{+2}.89\kern2pt$\pm$\kern2pt2.54} & \ALwb{{\boldmath\bfseries +00.00\kern2pt$\pm$\kern2pt0.00}}{\ALib{{\boldmath\bfseries +00}}{+2}.12\kern2pt$\pm$\kern2pt2.28} & \ALwb{{\boldmath\bfseries +00.00\kern2pt$\pm$\kern2pt0.00}}{\ALib{{\boldmath\bfseries +00}}{\ensuremath{-}0}.48\kern2pt$\pm$\kern2pt2.49}\\\addlinespace[1.6pt]
RS-Hash, 100,000\ensuremath{\dagger} & \ALwb{{\boldmath\bfseries +0.00\kern2pt$\pm$\kern2pt0.00}}{\ALib{{\boldmath\bfseries +0}}{+0}.44\kern2pt$\pm$\kern2pt0.42} & {\boldmath\bfseries \ALwb{{\boldmath\bfseries +00.00\kern2pt$\pm$\kern2pt0.00}}{\ALib{{\boldmath\bfseries +00}}{+1}.91\kern2pt$\pm$\kern2pt0.80}} & {\boldmath\bfseries \ALwb{{\boldmath\bfseries +00.00\kern2pt$\pm$\kern2pt0.00}}{\ALib{{\boldmath\bfseries +00}}{+2}.94\kern2pt$\pm$\kern2pt0.88}} & {\boldmath\bfseries \ALwb{{\boldmath\bfseries +00.00\kern2pt$\pm$\kern2pt0.00}}{\ALib{{\boldmath\bfseries +00}}{+2}.76\kern2pt$\pm$\kern2pt1.00}}\\\addlinespace[1.6pt]
RS-Hash, 1,000 & \ALwb{{\boldmath\bfseries +0.00\kern2pt$\pm$\kern2pt0.00}}{\ALib{{\boldmath\bfseries +0}}{+0}.43\kern2pt$\pm$\kern2pt1.02} & {\boldmath\bfseries \ALwb{{\boldmath\bfseries +00.00\kern2pt$\pm$\kern2pt0.00}}{\ALib{{\boldmath\bfseries +00}}{+2}.85\kern2pt$\pm$\kern2pt1.39}} & {\boldmath\bfseries \ALwb{{\boldmath\bfseries +00.00\kern2pt$\pm$\kern2pt0.00}}{\ALib{{\boldmath\bfseries +00}}{+2}.73\kern2pt$\pm$\kern2pt1.30}} & \ALwb{{\boldmath\bfseries +00.00\kern2pt$\pm$\kern2pt0.00}}{\ALib{{\boldmath\bfseries +00}}{+0}.93\kern2pt$\pm$\kern2pt1.01}\\\addlinespace[1.6pt]
angular kernel, exponent \ensuremath{\kappa} 22\ensuremath{\dagger} & {\boldmath\bfseries \ALwb{{\boldmath\bfseries +0.00\kern2pt$\pm$\kern2pt0.00}}{\ALib{{\boldmath\bfseries +0}}{\ensuremath{-}2}.21\kern2pt$\pm$\kern2pt0.30}} & {\boldmath\bfseries \ALwb{{\boldmath\bfseries +00.00\kern2pt$\pm$\kern2pt0.00}}{\ALib{{\boldmath\bfseries +00}}{\ensuremath{-}5}.36\kern2pt$\pm$\kern2pt0.65}} & {\boldmath\bfseries \ALwb{{\boldmath\bfseries +00.00\kern2pt$\pm$\kern2pt0.00}}{\ALib{{\boldmath\bfseries +00}}{\ensuremath{-}7}.95\kern2pt$\pm$\kern2pt1.09}} & {\boldmath\bfseries \ALwb{{\boldmath\bfseries +00.00\kern2pt$\pm$\kern2pt0.00}}{\ALib{{\boldmath\bfseries +00}}{\ensuremath{-}11}.10\kern2pt$\pm$\kern2pt1.49}}\\\addlinespace[1.6pt]
angular kernel, exponent \ensuremath{\kappa} 18\ensuremath{\dagger} & {\boldmath\bfseries \ALwb{{\boldmath\bfseries +0.00\kern2pt$\pm$\kern2pt0.00}}{\ALib{{\boldmath\bfseries +0}}{\ensuremath{-}2}.67\kern2pt$\pm$\kern2pt0.29}} & {\boldmath\bfseries \ALwb{{\boldmath\bfseries +00.00\kern2pt$\pm$\kern2pt0.00}}{\ALib{{\boldmath\bfseries +00}}{\ensuremath{-}6}.16\kern2pt$\pm$\kern2pt0.66}} & {\boldmath\bfseries \ALwb{{\boldmath\bfseries +00.00\kern2pt$\pm$\kern2pt0.00}}{\ALib{{\boldmath\bfseries +00}}{\ensuremath{-}9}.35\kern2pt$\pm$\kern2pt1.19}} & {\boldmath\bfseries \ALwb{{\boldmath\bfseries +00.00\kern2pt$\pm$\kern2pt0.00}}{\ALib{{\boldmath\bfseries +00}}{\ensuremath{-}13}.10\kern2pt$\pm$\kern2pt1.32}}\\\addlinespace[1.6pt]
angular kernel, exponent \ensuremath{\kappa} 12 & {\boldmath\bfseries \ALwb{{\boldmath\bfseries +0.00\kern2pt$\pm$\kern2pt0.00}}{\ALib{{\boldmath\bfseries +0}}{\ensuremath{-}3}.12\kern2pt$\pm$\kern2pt0.31}} & {\boldmath\bfseries \ALwb{{\boldmath\bfseries +00.00\kern2pt$\pm$\kern2pt0.00}}{\ALib{{\boldmath\bfseries +00}}{\ensuremath{-}7}.60\kern2pt$\pm$\kern2pt0.73}} & {\boldmath\bfseries \ALwb{{\boldmath\bfseries +00.00\kern2pt$\pm$\kern2pt0.00}}{\ALib{{\boldmath\bfseries +00}}{\ensuremath{-}11}.22\kern2pt$\pm$\kern2pt1.28}} & {\boldmath\bfseries \ALwb{{\boldmath\bfseries +00.00\kern2pt$\pm$\kern2pt0.00}}{\ALib{{\boldmath\bfseries +00}}{\ensuremath{-}15}.91\kern2pt$\pm$\kern2pt1.18}}\\\addlinespace[1.6pt]
Gaussian, full covariance & {\boldmath\bfseries \ALwb{{\boldmath\bfseries +0.00\kern2pt$\pm$\kern2pt0.00}}{\ALib{{\boldmath\bfseries +0}}{\ensuremath{-}2}.36\kern2pt$\pm$\kern2pt0.25}} & {\boldmath\bfseries \ALwb{{\boldmath\bfseries +00.00\kern2pt$\pm$\kern2pt0.00}}{\ALib{{\boldmath\bfseries +00}}{\ensuremath{-}2}.68\kern2pt$\pm$\kern2pt1.29}} & \ALwb{{\boldmath\bfseries +00.00\kern2pt$\pm$\kern2pt0.00}}{\ALib{{\boldmath\bfseries +00}}{+0}.72\kern2pt$\pm$\kern2pt1.52} & {\boldmath\bfseries \ALwb{{\boldmath\bfseries +00.00\kern2pt$\pm$\kern2pt0.00}}{\ALib{{\boldmath\bfseries +00}}{+3}.93\kern2pt$\pm$\kern2pt0.91}}\\\addlinespace[1.6pt]
nearest neighbours, k 128 & {\boldmath\bfseries \ALwb{{\boldmath\bfseries +0.00\kern2pt$\pm$\kern2pt0.00}}{\ALib{{\boldmath\bfseries +0}}{\ensuremath{-}2}.29\kern2pt$\pm$\kern2pt0.28}} & {\boldmath\bfseries \ALwb{{\boldmath\bfseries +00.00\kern2pt$\pm$\kern2pt0.00}}{\ALib{{\boldmath\bfseries +00}}{\ensuremath{-}6}.41\kern2pt$\pm$\kern2pt0.67}} & {\boldmath\bfseries \ALwb{{\boldmath\bfseries +00.00\kern2pt$\pm$\kern2pt0.00}}{\ALib{{\boldmath\bfseries +00}}{\ensuremath{-}9}.98\kern2pt$\pm$\kern2pt1.17}} & {\boldmath\bfseries \ALwb{{\boldmath\bfseries +00.00\kern2pt$\pm$\kern2pt0.00}}{\ALib{{\boldmath\bfseries +00}}{\ensuremath{-}14}.97\kern2pt$\pm$\kern2pt1.12}}\\\addlinespace[1.6pt]
\multicolumn{5}{l}{\textit{the hash}}\\[1pt]
DHT, planes chosen on the trained signals, which assumes steering & \ALwb{{\boldmath\bfseries +0.00\kern2pt$\pm$\kern2pt0.00}}{\ALib{{\boldmath\bfseries +0}}{\ensuremath{-}0}.07\kern2pt$\pm$\kern2pt0.20} & {\boldmath\bfseries \ALwb{{\boldmath\bfseries +00.00\kern2pt$\pm$\kern2pt0.00}}{\ALib{{\boldmath\bfseries +00}}{+3}.60\kern2pt$\pm$\kern2pt0.59}} & {\boldmath\bfseries \ALwb{{\boldmath\bfseries +00.00\kern2pt$\pm$\kern2pt0.00}}{\ALib{{\boldmath\bfseries +00}}{+6}.20\kern2pt$\pm$\kern2pt0.90}} & {\boldmath\bfseries \ALwb{{\boldmath\bfseries +00.00\kern2pt$\pm$\kern2pt0.00}}{\ALib{{\boldmath\bfseries +00}}{+3}.37\kern2pt$\pm$\kern2pt1.31}}\\\addlinespace[1.6pt]
DHT, 80 tables in place of 20\ensuremath{\dagger} & \ALwb{{\boldmath\bfseries +0.00\kern2pt$\pm$\kern2pt0.00}}{\hfill{}--\hfill{}} & \ALwb{{\boldmath\bfseries +00.00\kern2pt$\pm$\kern2pt0.00}}{\ALib{{\boldmath\bfseries +00}}{+0}.70\kern2pt$\pm$\kern2pt0.49} & \ALwb{{\boldmath\bfseries +00.00\kern2pt$\pm$\kern2pt0.00}}{\ALib{{\boldmath\bfseries +00}}{+1}.12\kern2pt$\pm$\kern2pt0.61} & {\boldmath\bfseries \ALwb{{\boldmath\bfseries +00.00\kern2pt$\pm$\kern2pt0.00}}{\ALib{{\boldmath\bfseries +00}}{+2}.40\kern2pt$\pm$\kern2pt0.66}}\\\addlinespace[1.6pt]
DHT, whitened planes at tail quantiles & {\boldmath\bfseries \ALwb{{\boldmath\bfseries +0.00\kern2pt$\pm$\kern2pt0.00}}{\ALib{{\boldmath\bfseries +0}}{\ensuremath{-}1}.90\kern2pt$\pm$\kern2pt0.27}} & {\boldmath\bfseries \ALwb{{\boldmath\bfseries +00.00\kern2pt$\pm$\kern2pt0.00}}{\ALib{{\boldmath\bfseries +00}}{\ensuremath{-}3}.82\kern2pt$\pm$\kern2pt0.40}} & {\boldmath\bfseries \ALwb{{\boldmath\bfseries +00.00\kern2pt$\pm$\kern2pt0.00}}{\ALib{{\boldmath\bfseries +00}}{\ensuremath{-}4}.67\kern2pt$\pm$\kern2pt0.58}} & {\boldmath\bfseries \ALwb{{\boldmath\bfseries +00.00\kern2pt$\pm$\kern2pt0.00}}{\ALib{{\boldmath\bfseries +00}}{\ensuremath{-}3}.23\kern2pt$\pm$\kern2pt0.78}}\\\addlinespace[1.6pt]
\multicolumn{5}{l}{\textit{other representations}}\\[1pt]
DHT on the output sphere of SC, four trainings of SC, minus the DHT on the same rows\textsuperscript{c} & {\boldmath\bfseries \ALwb{{\boldmath\bfseries +0.00\kern2pt$\pm$\kern2pt0.00}}{\ALib{{\boldmath\bfseries +0}}{\ensuremath{-}2}.75\kern2pt$\pm$\kern2pt0.43}} & {\boldmath\bfseries \ALwb{{\boldmath\bfseries +00.00\kern2pt$\pm$\kern2pt0.00}}{\ALib{{\boldmath\bfseries +00}}{\ensuremath{-}3}.64\kern2pt$\pm$\kern2pt1.20}} & \ALwb{{\boldmath\bfseries +00.00\kern2pt$\pm$\kern2pt0.00}}{\ALib{{\boldmath\bfseries +00}}{+0}.84\kern2pt$\pm$\kern2pt2.55} & \ALwb{{\boldmath\bfseries +00.00\kern2pt$\pm$\kern2pt0.00}}{\ALib{{\boldmath\bfseries +00}}{+2}.38\kern2pt$\pm$\kern2pt1.69}\\\addlinespace[1.6pt]
\textit{total uncertainty of the DHT row, the three joined} & \ALwb{{\boldmath\bfseries +0.00\kern2pt$\pm$\kern2pt0.00}}{\ALib{{\boldmath\bfseries +0}}{0}.35} & \ALwb{{\boldmath\bfseries +00.00\kern2pt$\pm$\kern2pt0.00}}{\ALib{{\boldmath\bfseries +00}}{0}.80} & \ALwb{{\boldmath\bfseries +00.00\kern2pt$\pm$\kern2pt0.00}}{\ALib{{\boldmath\bfseries +00}}{1}.31} & \ALwb{{\boldmath\bfseries +00.00\kern2pt$\pm$\kern2pt0.00}}{\ALib{{\boldmath\bfseries +00}}{1}.31}\\\addlinespace[1.6pt]
\botrule
\end{tabular}
{\removelastskip\vskip3pt\tablefootnotefont\raggedright \textit{The six trainings that also saw the 30~GeV dark photon are not given for Tier B, which holds it.}\par}
{\removelastskip\vskip3pt\tablefootnotefont\raggedright \textit{c: the difference from the DHT on the same events}\par}
{\removelastskip\vskip3pt\tablefootnotefont\raggedright \textit{Errors: first row of each block, value \ensuremath{\pm} statistical uncertainty \ensuremath{\pm} spread over plane draws \ensuremath{\pm} spread over trainings; other rows, the full uncertainty of the difference; \ensuremath{\dagger}, an upper bound.}\par}
\end{table*}
\begin{table*}[t]
\footnotesize\setlength{\tabcolsep}{3pt}
\addtocounter{table}{-1}\caption{(continued)}
\begin{tabular}{>{\raggedright\arraybackslash}p{58mm}>{\centering\arraybackslash}p{\dimexpr(\textwidth-58mm-10\tabcolsep)/4\relax}>{\centering\arraybackslash}p{\dimexpr(\textwidth-58mm-10\tabcolsep)/4\relax}>{\centering\arraybackslash}p{\dimexpr(\textwidth-58mm-10\tabcolsep)/4\relax}>{\centering\arraybackslash}p{\dimexpr(\textwidth-58mm-10\tabcolsep)/4\relax}}
\toprule
\hyphenpenalty=10000  & \hyphenpenalty=10000 1~\% of the HLT output (75~Hz) & \hyphenpenalty=10000 5~\% of the HLT output (375~Hz) & \hyphenpenalty=10000 10~\% of the HLT output (750~Hz) & \hyphenpenalty=10000 25~\% of the HLT output (1,875~Hz)\\
\midrule
\multicolumn{5}{l}{{\boldmath\bfseries Tier C, five processes}}\\[1pt]
DHT, mean of eight trainings by 20 plane draws & \ALtwo{\ALwb{{\boldmath\bfseries +0.00\kern2pt$\pm$\kern2pt0.00}}{\ALib{{\boldmath\bfseries +0}}{3}.72\kern2pt$\pm$\kern2pt0.10}}{{\boldmath\bfseries +0.00\kern2pt$\pm$\kern2pt0.00}}{$\pm$\,0.04\,$\pm$\,0.09} & \ALtwo{\ALwb{{\boldmath\bfseries +00.00\kern2pt$\pm$\kern2pt0.00}}{\ALib{{\boldmath\bfseries +00}}{6}.77\kern2pt$\pm$\kern2pt0.10}}{{\boldmath\bfseries +00.00\kern2pt$\pm$\kern2pt0.00}}{$\pm$\,0.05\,$\pm$\,0.15} & \ALtwo{\ALwb{{\boldmath\bfseries +00.00\kern2pt$\pm$\kern2pt0.00}}{\ALib{{\boldmath\bfseries +00}}{8}.58\kern2pt$\pm$\kern2pt0.10}}{{\boldmath\bfseries +00.00\kern2pt$\pm$\kern2pt0.00}}{$\pm$\,0.06\,$\pm$\,0.18} & \ALtwo{\ALwb{{\boldmath\bfseries +00.00\kern2pt$\pm$\kern2pt0.00}}{\ALib{{\boldmath\bfseries +00}}{11}.85\kern2pt$\pm$\kern2pt0.11}}{{\boldmath\bfseries +00.00\kern2pt$\pm$\kern2pt0.00}}{$\pm$\,0.06\,$\pm$\,0.20}\\\addlinespace[1.6pt]
\multicolumn{5}{l}{\textit{references}}\\[1pt]
SC, cut directly, four trainings & \ALwb{{\boldmath\bfseries +0.00\kern2pt$\pm$\kern2pt0.00}}{\ALib{{\boldmath\bfseries +0}}{+0}.35\kern2pt$\pm$\kern2pt0.59} & {\boldmath\bfseries \ALwb{{\boldmath\bfseries +00.00\kern2pt$\pm$\kern2pt0.00}}{\ALib{{\boldmath\bfseries +00}}{+1}.68\kern2pt$\pm$\kern2pt0.51}} & {\boldmath\bfseries \ALwb{{\boldmath\bfseries +00.00\kern2pt$\pm$\kern2pt0.00}}{\ALib{{\boldmath\bfseries +00}}{+1}.41\kern2pt$\pm$\kern2pt0.50}} & \ALwb{{\boldmath\bfseries +00.00\kern2pt$\pm$\kern2pt0.00}}{\ALib{{\boldmath\bfseries +00}}{\ensuremath{-}0}.03\kern2pt$\pm$\kern2pt0.51}\\\addlinespace[1.6pt]
standard menu loosened to the same rate & {\boldmath\bfseries \ALwb{{\boldmath\bfseries +0.00\kern2pt$\pm$\kern2pt0.00}}{\ALib{{\boldmath\bfseries +0}}{\ensuremath{-}3}.59\kern2pt$\pm$\kern2pt0.14}} & {\boldmath\bfseries \ALwb{{\boldmath\bfseries +00.00\kern2pt$\pm$\kern2pt0.00}}{\ALib{{\boldmath\bfseries +00}}{\ensuremath{-}6}.32\kern2pt$\pm$\kern2pt0.19}} & {\boldmath\bfseries \ALwb{{\boldmath\bfseries +00.00\kern2pt$\pm$\kern2pt0.00}}{\ALib{{\boldmath\bfseries +00}}{\ensuremath{-}7}.81\kern2pt$\pm$\kern2pt0.21}} & {\boldmath\bfseries \ALwb{{\boldmath\bfseries +00.00\kern2pt$\pm$\kern2pt0.00}}{\ALib{{\boldmath\bfseries +00}}{\ensuremath{-}10}.34\kern2pt$\pm$\kern2pt0.24}}\\\addlinespace[1.6pt]
\multicolumn{5}{l}{\textit{other density estimates on the embedding}}\\[1pt]
Gaussian mixture, eight components, one fit per training\ensuremath{\dagger} & \ALwb{{\boldmath\bfseries +0.00\kern2pt$\pm$\kern2pt0.00}}{\ALib{{\boldmath\bfseries +0}}{+0}.02\kern2pt$\pm$\kern2pt0.21} & \ALwb{{\boldmath\bfseries +00.00\kern2pt$\pm$\kern2pt0.00}}{\ALib{{\boldmath\bfseries +00}}{+0}.26\kern2pt$\pm$\kern2pt0.27} & \ALwb{{\boldmath\bfseries +00.00\kern2pt$\pm$\kern2pt0.00}}{\ALib{{\boldmath\bfseries +00}}{+0}.31\kern2pt$\pm$\kern2pt0.28} & \ALwb{{\boldmath\bfseries +00.00\kern2pt$\pm$\kern2pt0.00}}{\ALib{{\boldmath\bfseries +00}}{\ensuremath{-}0}.50\kern2pt$\pm$\kern2pt0.30}\\\addlinespace[1.6pt]
RS-Hash, 100,000\ensuremath{\dagger} & \ALwb{{\boldmath\bfseries +0.00\kern2pt$\pm$\kern2pt0.00}}{\ALib{{\boldmath\bfseries +0}}{+0}.05\kern2pt$\pm$\kern2pt0.18} & \ALwb{{\boldmath\bfseries +00.00\kern2pt$\pm$\kern2pt0.00}}{\ALib{{\boldmath\bfseries +00}}{+0}.11\kern2pt$\pm$\kern2pt0.21} & \ALwb{{\boldmath\bfseries +00.00\kern2pt$\pm$\kern2pt0.00}}{\ALib{{\boldmath\bfseries +00}}{+0}.23\kern2pt$\pm$\kern2pt0.24} & {\boldmath\bfseries \ALwb{{\boldmath\bfseries +00.00\kern2pt$\pm$\kern2pt0.00}}{\ALib{{\boldmath\bfseries +00}}{+0}.63\kern2pt$\pm$\kern2pt0.29}}\\\addlinespace[1.6pt]
RS-Hash, 1,000 & {\boldmath\bfseries \ALwb{{\boldmath\bfseries +0.00\kern2pt$\pm$\kern2pt0.00}}{\ALib{{\boldmath\bfseries +0}}{\ensuremath{-}0}.43\kern2pt$\pm$\kern2pt0.15}} & {\boldmath\bfseries \ALwb{{\boldmath\bfseries +00.00\kern2pt$\pm$\kern2pt0.00}}{\ALib{{\boldmath\bfseries +00}}{\ensuremath{-}0}.60\kern2pt$\pm$\kern2pt0.20}} & \ALwb{{\boldmath\bfseries +00.00\kern2pt$\pm$\kern2pt0.00}}{\ALib{{\boldmath\bfseries +00}}{\ensuremath{-}0}.14\kern2pt$\pm$\kern2pt0.24} & {\boldmath\bfseries \ALwb{{\boldmath\bfseries +00.00\kern2pt$\pm$\kern2pt0.00}}{\ALib{{\boldmath\bfseries +00}}{+1}.42\kern2pt$\pm$\kern2pt0.27}}\\\addlinespace[1.6pt]
angular kernel, exponent \ensuremath{\kappa} 22\ensuremath{\dagger} & \ALwb{{\boldmath\bfseries +0.00\kern2pt$\pm$\kern2pt0.00}}{\ALib{{\boldmath\bfseries +0}}{+0}.10\kern2pt$\pm$\kern2pt0.18} & \ALwb{{\boldmath\bfseries +00.00\kern2pt$\pm$\kern2pt0.00}}{\ALib{{\boldmath\bfseries +00}}{\ensuremath{-}0}.16\kern2pt$\pm$\kern2pt0.22} & \ALwb{{\boldmath\bfseries +00.00\kern2pt$\pm$\kern2pt0.00}}{\ALib{{\boldmath\bfseries +00}}{+0}.03\kern2pt$\pm$\kern2pt0.25} & {\boldmath\bfseries \ALwb{{\boldmath\bfseries +00.00\kern2pt$\pm$\kern2pt0.00}}{\ALib{{\boldmath\bfseries +00}}{+1}.08\kern2pt$\pm$\kern2pt0.32}}\\\addlinespace[1.6pt]
angular kernel, exponent \ensuremath{\kappa} 18\ensuremath{\dagger} & \ALwb{{\boldmath\bfseries +0.00\kern2pt$\pm$\kern2pt0.00}}{\ALib{{\boldmath\bfseries +0}}{\ensuremath{-}0}.04\kern2pt$\pm$\kern2pt0.17} & \ALwb{{\boldmath\bfseries +00.00\kern2pt$\pm$\kern2pt0.00}}{\ALib{{\boldmath\bfseries +00}}{\ensuremath{-}0}.42\kern2pt$\pm$\kern2pt0.23} & \ALwb{{\boldmath\bfseries +00.00\kern2pt$\pm$\kern2pt0.00}}{\ALib{{\boldmath\bfseries +00}}{+0}.13\kern2pt$\pm$\kern2pt0.28} & {\boldmath\bfseries \ALwb{{\boldmath\bfseries +00.00\kern2pt$\pm$\kern2pt0.00}}{\ALib{{\boldmath\bfseries +00}}{+1}.69\kern2pt$\pm$\kern2pt0.26}}\\\addlinespace[1.6pt]
angular kernel, exponent \ensuremath{\kappa} 12 & \ALwb{{\boldmath\bfseries +0.00\kern2pt$\pm$\kern2pt0.00}}{\ALib{{\boldmath\bfseries +0}}{\ensuremath{-}0}.14\kern2pt$\pm$\kern2pt0.17} & {\boldmath\bfseries \ALwb{{\boldmath\bfseries +00.00\kern2pt$\pm$\kern2pt0.00}}{\ALib{{\boldmath\bfseries +00}}{\ensuremath{-}0}.79\kern2pt$\pm$\kern2pt0.23}} & \ALwb{{\boldmath\bfseries +00.00\kern2pt$\pm$\kern2pt0.00}}{\ALib{{\boldmath\bfseries +00}}{\ensuremath{-}0}.17\kern2pt$\pm$\kern2pt0.24} & {\boldmath\bfseries \ALwb{{\boldmath\bfseries +00.00\kern2pt$\pm$\kern2pt0.00}}{\ALib{{\boldmath\bfseries +00}}{+1}.46\kern2pt$\pm$\kern2pt0.28}}\\\addlinespace[1.6pt]
Gaussian, full covariance & {\boldmath\bfseries \ALwb{{\boldmath\bfseries +0.00\kern2pt$\pm$\kern2pt0.00}}{\ALib{{\boldmath\bfseries +0}}{\ensuremath{-}0}.55\kern2pt$\pm$\kern2pt0.17}} & {\boldmath\bfseries \ALwb{{\boldmath\bfseries +00.00\kern2pt$\pm$\kern2pt0.00}}{\ALib{{\boldmath\bfseries +00}}{\ensuremath{-}0}.87\kern2pt$\pm$\kern2pt0.19}} & {\boldmath\bfseries \ALwb{{\boldmath\bfseries +00.00\kern2pt$\pm$\kern2pt0.00}}{\ALib{{\boldmath\bfseries +00}}{\ensuremath{-}0}.73\kern2pt$\pm$\kern2pt0.19}} & \ALwb{{\boldmath\bfseries +00.00\kern2pt$\pm$\kern2pt0.00}}{\ALib{{\boldmath\bfseries +00}}{\ensuremath{-}0}.18\kern2pt$\pm$\kern2pt0.23}\\\addlinespace[1.6pt]
nearest neighbours, k 128 & {\boldmath\bfseries \ALwb{{\boldmath\bfseries +0.00\kern2pt$\pm$\kern2pt0.00}}{\ALib{{\boldmath\bfseries +0}}{\ensuremath{-}1}.03\kern2pt$\pm$\kern2pt0.19}} & {\boldmath\bfseries \ALwb{{\boldmath\bfseries +00.00\kern2pt$\pm$\kern2pt0.00}}{\ALib{{\boldmath\bfseries +00}}{\ensuremath{-}2}.02\kern2pt$\pm$\kern2pt0.18}} & {\boldmath\bfseries \ALwb{{\boldmath\bfseries +00.00\kern2pt$\pm$\kern2pt0.00}}{\ALib{{\boldmath\bfseries +00}}{\ensuremath{-}2}.60\kern2pt$\pm$\kern2pt0.17}} & {\boldmath\bfseries \ALwb{{\boldmath\bfseries +00.00\kern2pt$\pm$\kern2pt0.00}}{\ALib{{\boldmath\bfseries +00}}{\ensuremath{-}3}.80\kern2pt$\pm$\kern2pt0.21}}\\\addlinespace[1.6pt]
\multicolumn{5}{l}{\textit{the training}}\\[1pt]
six trainings that also saw the 30~GeV dark photon, minus the eight plain trainings on the same events\textsuperscript{c} & \ALwb{{\boldmath\bfseries +0.00\kern2pt$\pm$\kern2pt0.00}}{\ALib{{\boldmath\bfseries +0}}{+0}.14\kern2pt$\pm$\kern2pt0.21} & \ALwb{{\boldmath\bfseries +00.00\kern2pt$\pm$\kern2pt0.00}}{\ALib{{\boldmath\bfseries +00}}{+0}.21\kern2pt$\pm$\kern2pt0.33} & \ALwb{{\boldmath\bfseries +00.00\kern2pt$\pm$\kern2pt0.00}}{\ALib{{\boldmath\bfseries +00}}{+0}.23\kern2pt$\pm$\kern2pt0.40} & \ALwb{{\boldmath\bfseries +00.00\kern2pt$\pm$\kern2pt0.00}}{\ALib{{\boldmath\bfseries +00}}{+0}.23\kern2pt$\pm$\kern2pt0.51}\\\addlinespace[1.6pt]
\multicolumn{5}{l}{\textit{the hash}}\\[1pt]
DHT, planes chosen on the trained signals, which assumes steering & {\boldmath\bfseries \ALwb{{\boldmath\bfseries +0.00\kern2pt$\pm$\kern2pt0.00}}{\ALib{{\boldmath\bfseries +0}}{+1}.83\kern2pt$\pm$\kern2pt0.16}} & {\boldmath\bfseries \ALwb{{\boldmath\bfseries +00.00\kern2pt$\pm$\kern2pt0.00}}{\ALib{{\boldmath\bfseries +00}}{+2}.30\kern2pt$\pm$\kern2pt0.16}} & {\boldmath\bfseries \ALwb{{\boldmath\bfseries +00.00\kern2pt$\pm$\kern2pt0.00}}{\ALib{{\boldmath\bfseries +00}}{+2}.41\kern2pt$\pm$\kern2pt0.15}} & {\boldmath\bfseries \ALwb{{\boldmath\bfseries +00.00\kern2pt$\pm$\kern2pt0.00}}{\ALib{{\boldmath\bfseries +00}}{+3}.23\kern2pt$\pm$\kern2pt0.17}}\\\addlinespace[1.6pt]
DHT, 80 tables in place of 20\ensuremath{\dagger} & \ALwb{{\boldmath\bfseries +0.00\kern2pt$\pm$\kern2pt0.00}}{\hfill{}--\hfill{}} & {\boldmath\bfseries \ALwb{{\boldmath\bfseries +00.00\kern2pt$\pm$\kern2pt0.00}}{\ALib{{\boldmath\bfseries +00}}{+0}.49\kern2pt$\pm$\kern2pt0.18}} & {\boldmath\bfseries \ALwb{{\boldmath\bfseries +00.00\kern2pt$\pm$\kern2pt0.00}}{\ALib{{\boldmath\bfseries +00}}{+0}.50\kern2pt$\pm$\kern2pt0.18}} & {\boldmath\bfseries \ALwb{{\boldmath\bfseries +00.00\kern2pt$\pm$\kern2pt0.00}}{\ALib{{\boldmath\bfseries +00}}{+0}.63\kern2pt$\pm$\kern2pt0.21}}\\\addlinespace[1.6pt]
DHT, whitened planes at tail quantiles & \ALwb{{\boldmath\bfseries +0.00\kern2pt$\pm$\kern2pt0.00}}{\ALib{{\boldmath\bfseries +0}}{\ensuremath{-}0}.20\kern2pt$\pm$\kern2pt0.12} & {\boldmath\bfseries \ALwb{{\boldmath\bfseries +00.00\kern2pt$\pm$\kern2pt0.00}}{\ALib{{\boldmath\bfseries +00}}{\ensuremath{-}0}.44\kern2pt$\pm$\kern2pt0.17}} & {\boldmath\bfseries \ALwb{{\boldmath\bfseries +00.00\kern2pt$\pm$\kern2pt0.00}}{\ALib{{\boldmath\bfseries +00}}{\ensuremath{-}0}.67\kern2pt$\pm$\kern2pt0.17}} & {\boldmath\bfseries \ALwb{{\boldmath\bfseries +00.00\kern2pt$\pm$\kern2pt0.00}}{\ALib{{\boldmath\bfseries +00}}{\ensuremath{-}1}.42\kern2pt$\pm$\kern2pt0.18}}\\\addlinespace[1.6pt]
\multicolumn{5}{l}{\textit{other representations}}\\[1pt]
DHT on the output sphere of SC, four trainings of SC, minus the DHT on the same rows\textsuperscript{c} & \ALwb{{\boldmath\bfseries +0.00\kern2pt$\pm$\kern2pt0.00}}{\ALib{{\boldmath\bfseries +0}}{\ensuremath{-}0}.27\kern2pt$\pm$\kern2pt0.30} & \ALwb{{\boldmath\bfseries +00.00\kern2pt$\pm$\kern2pt0.00}}{\ALib{{\boldmath\bfseries +00}}{\ensuremath{-}0}.08\kern2pt$\pm$\kern2pt0.57} & \ALwb{{\boldmath\bfseries +00.00\kern2pt$\pm$\kern2pt0.00}}{\ALib{{\boldmath\bfseries +00}}{+0}.56\kern2pt$\pm$\kern2pt0.56} & {\boldmath\bfseries \ALwb{{\boldmath\bfseries +00.00\kern2pt$\pm$\kern2pt0.00}}{\ALib{{\boldmath\bfseries +00}}{+1}.10\kern2pt$\pm$\kern2pt0.36}}\\\addlinespace[1.6pt]
\textit{total uncertainty of the DHT row, the three joined} & \ALwb{{\boldmath\bfseries +0.00\kern2pt$\pm$\kern2pt0.00}}{\ALib{{\boldmath\bfseries +0}}{0}.14} & \ALwb{{\boldmath\bfseries +00.00\kern2pt$\pm$\kern2pt0.00}}{\ALib{{\boldmath\bfseries +00}}{0}.19} & \ALwb{{\boldmath\bfseries +00.00\kern2pt$\pm$\kern2pt0.00}}{\ALib{{\boldmath\bfseries +00}}{0}.21} & \ALwb{{\boldmath\bfseries +00.00\kern2pt$\pm$\kern2pt0.00}}{\ALib{{\boldmath\bfseries +00}}{0}.24}\\\addlinespace[1.6pt]
\botrule
\end{tabular}
{\removelastskip\vskip3pt\tablefootnotefont\raggedright \textit{c: the difference from the DHT on the same events}\par}
{\removelastskip\vskip3pt\tablefootnotefont\raggedright \textit{Errors: first row of each block, value \ensuremath{\pm} statistical uncertainty \ensuremath{\pm} spread over plane draws \ensuremath{\pm} spread over trainings; other rows, the full uncertainty of the difference; \ensuremath{\dagger}, an upper bound.}\par}
\end{table*}

\placemark{tab:7}%
\begin{table*}[t]
\footnotesize\setlength{\tabcolsep}{4pt}
\caption{Unique capture with the emulated Level-1 matched two ways, in \% of the signal either accepts at Level-1. In each group, the first row moves the thresholds, with its statistical uncertainty and spread over trainings; the second weights each crossing, as its paired difference from the first. Values of each: Tab.~S6.}
\label{tab:7}
\begin{tabular}{>{\raggedright\arraybackslash}p{75.3pt}>{\centering\arraybackslash}p{81.9pt}>{\centering\arraybackslash}p{85.9pt}>{\centering\arraybackslash}p{85.9pt}>{\centering\arraybackslash}p{85.9pt}}
\toprule
 & \multicolumn{4}{c}{\% of the HLT output}\\\cmidrule(l){2-5}
\hyphenpenalty=10000\exhyphenpenalty=10000  & \hyphenpenalty=10000\exhyphenpenalty=10000 1 (75~Hz) & \hyphenpenalty=10000\exhyphenpenalty=10000 5 (375~Hz) & \hyphenpenalty=10000\exhyphenpenalty=10000 10 (750~Hz) & \hyphenpenalty=10000\exhyphenpenalty=10000 25 (1,875~Hz)\\
\midrule
\multicolumn{5}{l}{\textit{all 13}}\\
thresholds moved & \mbox{\ALi{0}{3}.\ALd{00}{91}\ALc{~$\pm$~}{~\ensuremath{\pm}~}\ALi{0}{0}.\ALd{00}{12}\ALc{~$\pm$~}{~\ensuremath{\pm}~}\ALi{0}{0}.\ALd{00}{18}} & \mbox{\ALi{00}{8}.\ALd{00}{77}\ALc{~$\pm$~}{~\ensuremath{\pm}~}\ALi{0}{0}.\ALd{00}{13}\ALc{~$\pm$~}{~\ensuremath{\pm}~}\ALi{0}{0}.\ALd{00}{44}} & \mbox{\ALi{00}{12}.\ALd{00}{41}\ALc{~$\pm$~}{~\ensuremath{\pm}~}\ALi{0}{0}.\ALd{00}{13}\ALc{~$\pm$~}{~\ensuremath{\pm}~}\ALi{0}{0}.\ALd{00}{71}} & \mbox{\ALi{00}{18}.\ALd{00}{22}\ALc{~$\pm$~}{~\ensuremath{\pm}~}\ALi{0}{0}.\ALd{00}{11}\ALc{~$\pm$~}{~\ensuremath{\pm}~}\ALi{0}{0}.\ALd{00}{73}}\\
crossings weighted & \mbox{{\boldmath\bfseries \ensuremath{-}1.60~\ensuremath{\pm}~0.35}} & \mbox{{\boldmath\bfseries \ensuremath{-}3.15~\ensuremath{\pm}~0.41}} & \mbox{{\boldmath\bfseries \ensuremath{-}4.41~\ensuremath{\pm}~0.56}} & \mbox{{\boldmath\bfseries \ensuremath{-}5.00~\ensuremath{\pm}~0.81}}\\
\addlinespace[3pt]
\multicolumn{5}{l}{\textit{Tier B}}\\
thresholds moved & \mbox{\ALi{0}{4}.\ALd{00}{09}\ALc{~$\pm$~}{~\ensuremath{\pm}~}\ALi{0}{0}.\ALd{00}{14}\ALc{~$\pm$~}{~\ensuremath{\pm}~}\ALi{0}{0}.\ALd{00}{31}} & \mbox{\ALi{00}{10}.\ALd{00}{15}\ALc{~$\pm$~}{~\ensuremath{\pm}~}\ALi{0}{0}.\ALd{00}{16}\ALc{~$\pm$~}{~\ensuremath{\pm}~}\ALi{0}{0}.\ALd{00}{73}} & \mbox{\ALi{00}{14}.\ALd{00}{99}\ALc{~$\pm$~}{~\ensuremath{\pm}~}\ALi{0}{0}.\ALd{00}{17}\ALc{~$\pm$~}{~\ensuremath{\pm}~}\ALi{0}{1}.\ALd{00}{17}} & \mbox{\ALi{00}{22}.\ALd{00}{56}\ALc{~$\pm$~}{~\ensuremath{\pm}~}\ALi{0}{0}.\ALd{00}{13}\ALc{~$\pm$~}{~\ensuremath{\pm}~}\ALi{0}{1}.\ALd{00}{16}}\\
crossings weighted & \mbox{{\boldmath\bfseries \ensuremath{-}1.03~\ensuremath{\pm}~0.45}} & \mbox{{\boldmath\bfseries \ensuremath{-}2.72~\ensuremath{\pm}~0.52}} & \mbox{{\boldmath\bfseries \ensuremath{-}4.45~\ensuremath{\pm}~0.72}} & \mbox{{\boldmath\bfseries \ensuremath{-}5.35~\ensuremath{\pm}~1.03}}\\
\addlinespace[3pt]
\multicolumn{5}{l}{\textit{Tier C}}\\
thresholds moved & \mbox{\ALi{0}{3}.\ALd{00}{63}\ALc{~$\pm$~}{~\ensuremath{\pm}~}\ALi{0}{0}.\ALd{00}{10}\ALc{~$\pm$~}{~\ensuremath{\pm}~}\ALi{0}{0}.\ALd{00}{10}} & \mbox{\ALi{00}{6}.\ALd{00}{56}\ALc{~$\pm$~}{~\ensuremath{\pm}~}\ALi{0}{0}.\ALd{00}{10}\ALc{~$\pm$~}{~\ensuremath{\pm}~}\ALi{0}{0}.\ALd{00}{16}} & \mbox{\ALi{00}{8}.\ALd{00}{28}\ALc{~$\pm$~}{~\ensuremath{\pm}~}\ALi{0}{0}.\ALd{00}{10}\ALc{~$\pm$~}{~\ensuremath{\pm}~}\ALi{0}{0}.\ALd{00}{18}} & \mbox{\ALi{00}{11}.\ALd{00}{28}\ALc{~$\pm$~}{~\ensuremath{\pm}~}\ALi{0}{0}.\ALd{00}{11}\ALc{~$\pm$~}{~\ensuremath{\pm}~}\ALi{0}{0}.\ALd{00}{20}}\\
crossings weighted & \mbox{{\boldmath\bfseries \ensuremath{-}2.51~\ensuremath{\pm}~0.22}} & \mbox{{\boldmath\bfseries \ensuremath{-}3.85~\ensuremath{\pm}~0.28}} & \mbox{{\boldmath\bfseries \ensuremath{-}4.35~\ensuremath{\pm}~0.34}} & \mbox{{\boldmath\bfseries \ensuremath{-}4.43~\ensuremath{\pm}~0.49}}\\
\botrule
\end{tabular}
\end{table*}

Fig.~\ref{fig:6}\firstref{fig:6} shows the unique capture of the 13 never-trained processes against the rate added to the standard menu, from 0.1~\% to 100~\% of the HLT output. It compares the DHT with the standard menu loosened to the same rate, SC, and two other density estimates on the embedding, the full-covariance Gaussian and RS-Hash (Sect.~\ref{sec:8.1}). Table~\ref{tab:5}\firstref{tab:5} tabulates it at four budgets. Each value carries three uncertainties: the statistical uncertainty of the sample, the spread over plane draws and the spread over trainings. Each spread is given as the uncertainty it leaves on the mean. Each alternative is given as its difference from the DHT, with one uncertainty that joins all three.

We find a significant gain over the loosened menu at every budget: at 5~\% of the HLT output, the DHT adds about nine points of signal to what the standard menu keeps, while the loosened menu adds less than one. Throughout, points are percentage points. SC, which learns from the trained signals, keeps about three points more at the smallest budgets, and the two are comparable from 10~\% of the HLT output (Table~\ref{tab:5}). We also compare the DHT with scouting, a stream that writes reduced events at a much higher rate (Sect.~\ref{sec:2.1.2}). Beside an emulated HLT scouting stream of 30~kHz, we find that about half of the DHT's gain beyond the standard menu would also be written by scouting. With its cut set beside scouting, the DHT keeps about 6.5~\% of the signal, which neither the standard menu nor scouting keeps (part (b) of Tab.~S7).

Of the density estimates compared on the same embedding (Sect.~\ref{sec:8.1}), two are drawn in Fig.~\ref{fig:6}. RS-Hash captures one to two points more than the DHT at most budgets, but it costs more per event, does not stream, and varies more over trainings of the embedding. The full-covariance Gaussian, the simplest and cheapest of the estimates that perform well, captures more than the DHT from about 15 to 50~\% of the HLT output but markedly less at low rates.

\subsection{What the trigger keeps}\label{sec:5.2}

Fig.~\ref{fig:7}\firstref{fig:7} shows the unique capture of each process, never-trained and trained, at three budgets, for the DHT, SC and the standard menu loosened to the same rate, and for the targeted DHT and the targeted SC (Sect.~\ref{sec:7.1}).

Fig.~\ref{fig:8}\firstref{fig:8} shows the background rate the standard menu keeps, and what the DHT adds beyond it at 5~\% of the HLT output. We find that the DHT adds mostly QCD multijet events, with few minimum-bias events.

\subsection{Spread over trainings}\label{sec:5.3}

Trainings that differ only in their random seed give significantly different captures (Fig.~\ref{fig:6}). The spread is largely driven by the dark photons (Fig.~\ref{fig:9}\firstref{fig:9}). As a test, we added the 30~GeV dark photon to the training. Its own capture rises by about eighteen points, and the other dark photons rise with it, but the other processes do not move, and the trainings still differ as much as before.

A deployed trigger would need a way to choose one training, but the training highest on Tier B is not the highest on Tier C, nor the reverse (Fig.~\ref{fig:10}\firstref{fig:10}; Tables~\ref{tab:6}\firstref{tab:6} and S19). We therefore quote every result as the mean of the trainings, with their range. We find that the targeted DHT (Sect.~\ref{sec:7.1}), which is also given the density of the signal, varies much less over the same trainings than the novelty DHT, except at the smallest budgets. This suggests that knowing the distributions in the embedding space can compensate for differences in the embedding. The bands of Figs.~\ref{fig:6} and \ref{fig:12}\firstref{fig:12} show this spread for SC and the other methods too, and the lower panel of Fig.~\ref{fig:12} gives its standard deviation over trainings.

Table~\ref{tab:6} gives the unique capture for each fold, Tier B and Tier C, in the form of Table~\ref{tab:5}.

\subsection{Matching the emulated Level-1}\label{sec:5.4}

Section~\ref{sec:4} matches the emulated Level-1 by moving its thresholds. Weighting each crossing at the published thresholds instead lowers the unique capture, but does not change the conclusions of this paper (Table~\ref{tab:7}\firstref{tab:7}).

\subsection{The targeted DHT against a targeted SC}\label{sec:7.1}

\placemark{tab:9}%
\begin{table*}[t]
\footnotesize\setlength{\tabcolsep}{4pt}
\caption{The targeted trigger: mean unique capture of the 13 channels, in \% of each channel's test half that passes Level-1. The first row is the targeted DHT, with its statistical uncertainty, then the spread over trainings and plane draws. Each other row is another trigger minus the targeted DHT, as in Table~\ref{tab:5}. More budgets are in Tab.~S14, each channel in Fig.~\ref{fig:7}.}
\label{tab:9}
\begin{tabular}{>{\raggedright\arraybackslash}p{125.3pt}>{\centering\arraybackslash}p{72.0pt}>{\centering\arraybackslash}p{72.2pt}>{\centering\arraybackslash}p{72.4pt}>{\centering\arraybackslash}p{72.8pt}}
\toprule
\hyphenpenalty=10000\exhyphenpenalty=10000  & \hyphenpenalty=10000\exhyphenpenalty=10000 1~\% of the HLT output (75~Hz) & \hyphenpenalty=10000\exhyphenpenalty=10000 5~\% of the HLT output (375~Hz) & \hyphenpenalty=10000\exhyphenpenalty=10000 10~\% of the HLT output (750~Hz) & \hyphenpenalty=10000\exhyphenpenalty=10000 25~\% of the HLT output (1,875~Hz)\\
\midrule
targeted DHT, mean of eight trainings & \mbox{19.57~\ensuremath{\pm}~0.15~\ensuremath{\pm}~0.11} & \mbox{26.21~\ensuremath{\pm}~0.11~\ensuremath{\pm}~0.08} & \mbox{29.36~\ensuremath{\pm}~0.10~\ensuremath{\pm}~0.08} & \mbox{34.03~\ensuremath{\pm}~0.10~\ensuremath{\pm}~0.10}\\\addlinespace[3pt]
the targeted SC, three trainings & \mbox{{\boldmath\bfseries \ALib{+00}{+3}.\ALdb{00}{88}\ALcb{~$\pm$~}{~\ensuremath{\pm}~}\ALib{0}{0}.\ALdb{00}{28}}} & \mbox{{\boldmath\bfseries \ALib{+00}{+4}.\ALdb{00}{24}\ALcb{~$\pm$~}{~\ensuremath{\pm}~}\ALib{0}{0}.\ALdb{00}{23}}} & \mbox{{\boldmath\bfseries \ALib{+00}{+3}.\ALdb{00}{69}\ALcb{~$\pm$~}{~\ensuremath{\pm}~}\ALib{0}{0}.\ALdb{00}{19}}} & \mbox{{\boldmath\bfseries \ALib{+00}{+1}.\ALdb{00}{97}\ALcb{~$\pm$~}{~\ensuremath{\pm}~}\ALib{0}{0}.\ALdb{00}{18}}}\\\addlinespace[3pt]
targeted DHT, planes chosen on half of each channel's own events & \mbox{{\boldmath\bfseries \ALib{+00}{+1}.\ALdb{00}{52}\ALcb{~$\pm$~}{~\ensuremath{\pm}~}\ALib{0}{0}.\ALdb{00}{19}}} & \mbox{{\boldmath\bfseries \ALib{+00}{+0}.\ALdb{00}{64}\ALcb{~$\pm$~}{~\ensuremath{\pm}~}\ALib{0}{0}.\ALdb{00}{16}}} & \mbox{\ALib{+00}{+0}.\ALdb{00}{13}\ALcb{~$\pm$~}{~\ensuremath{\pm}~}\ALib{0}{0}.\ALdb{00}{16}} & \mbox{\ALib{+00}{\ensuremath{-}0}.\ALdb{00}{20}\ALcb{~$\pm$~}{~\ensuremath{\pm}~}\ALib{0}{0}.\ALdb{00}{15}}\\\addlinespace[3pt]
planes chosen on the trained signals, carried to the channel\ensuremath{\dagger} & \mbox{{\boldmath\bfseries \ALib{+00}{\ensuremath{-}1}.\ALdb{00}{60}\ALcb{~$\pm$~}{~\ensuremath{\pm}~}\ALib{0}{0}.\ALdb{00}{21}}} & \mbox{{\boldmath\bfseries \ALib{+00}{\ensuremath{-}2}.\ALdb{00}{21}\ALcb{~$\pm$~}{~\ensuremath{\pm}~}\ALib{0}{0}.\ALdb{00}{16}}} & \mbox{{\boldmath\bfseries \ALib{+00}{\ensuremath{-}1}.\ALdb{00}{93}\ALcb{~$\pm$~}{~\ensuremath{\pm}~}\ALib{0}{0}.\ALdb{00}{15}}} & \mbox{{\boldmath\bfseries \ALib{+00}{\ensuremath{-}1}.\ALdb{00}{22}\ALcb{~$\pm$~}{~\ensuremath{\pm}~}\ALib{0}{0}.\ALdb{00}{15}}}\\\addlinespace[3pt]
SC, cut directly & \mbox{{\boldmath\bfseries \ALib{+00}{\ensuremath{-}12}.\ALdb{00}{21}\ALcb{~$\pm$~}{~\ensuremath{\pm}~}\ALib{0}{0}.\ALdb{00}{63}}} & \mbox{{\boldmath\bfseries \ALib{+00}{\ensuremath{-}14}.\ALdb{00}{15}\ALcb{~$\pm$~}{~\ensuremath{\pm}~}\ALib{0}{0}.\ALdb{00}{79}}} & \mbox{{\boldmath\bfseries \ALib{+00}{\ensuremath{-}14}.\ALdb{00}{84}\ALcb{~$\pm$~}{~\ensuremath{\pm}~}\ALib{0}{0}.\ALdb{00}{92}}} & \mbox{{\boldmath\bfseries \ALib{+00}{\ensuremath{-}15}.\ALdb{00}{89}\ALcb{~$\pm$~}{~\ensuremath{\pm}~}\ALib{0}{1}.\ALdb{00}{03}}}\\\addlinespace[3pt]
the novelty DHT on the same test halves\ensuremath{\dagger} & \mbox{{\boldmath\bfseries \ALib{+00}{\ensuremath{-}15}.\ALdb{00}{52}\ALcb{~$\pm$~}{~\ensuremath{\pm}~}\ALib{0}{0}.\ALdb{00}{34}}} & \mbox{{\boldmath\bfseries \ALib{+00}{\ensuremath{-}16}.\ALdb{00}{81}\ALcb{~$\pm$~}{~\ensuremath{\pm}~}\ALib{0}{0}.\ALdb{00}{60}}} & \mbox{{\boldmath\bfseries \ALib{+00}{\ensuremath{-}15}.\ALdb{00}{94}\ALcb{~$\pm$~}{~\ensuremath{\pm}~}\ALib{0}{0}.\ALdb{00}{86}}} & \mbox{{\boldmath\bfseries \ALib{+00}{\ensuremath{-}14}.\ALdb{00}{25}\ALcb{~$\pm$~}{~\ensuremath{\pm}~}\ALib{0}{0}.\ALdb{00}{84}}}\\
\botrule
\end{tabular}
{\removelastskip\vskip3pt\tablefootnotefont\raggedright \textit{Errors: other rows, the full uncertainty of the difference; \ensuremath{\dagger}, an upper bound.}\par}
\end{table*}

The reference here is a targeted SC: for each channel, a two-class classifier of the same set-transformer family as the encoder, trained on half of that channel's events against the background, with three trainings. It is distinct from SC, which is trained on all the Tier A signals together and is the reference for the novelty trigger.

Fig.~\ref{fig:12} compares the targeted DHT with the targeted SC and with the novelty DHT on the same events (Table~\ref{tab:9}\firstref{tab:9}). We find that the signal model raises the capture well beyond the novelty DHT, by about a factor of three at 5~\% of the HLT output. The targeted SC captures a few points more, the gap narrowing at large budgets. Channel by channel (Fig.~\ref{fig:7}), the classifier leads on a few channels, and the two are close on the rest.

We also consider adding steering to the targeted DHT, choosing its planes on half of each channel's own events rather than at random. We find that this gains marginally at the tightest budget, about a point and a half on top of 20, and that the gain fades at larger budgets (Fig.~\ref{fig:12}; Table~\ref{tab:9}). The supplementary material gives it channel by channel (Fig.~S1).

The targeted SC captures the most, but each new signal needs a network of its own, since it learns the signal and the background together. The DHT factorizes the two (Sect.~\ref{sec:3.3}): one embedding serves every signal, and each needs only a hashed density, filled from simulation with no new training. It comes close to the classifier on many channels. This makes it cheap to run many targets at once, and a new one could be added during a run by loading its density into the cells.

\raggedbottom
\subsection{Higgs to invisible}\label{sec:7.2}

Unlike the 13 channels, Higgs to invisible is one of the signals the embedding was trained on, and it is measured on events held out of that training. The baseline is what experiments do now~\cite{CMS:2022qva}: two vector boson fusion lines, requiring two jets and missing momentum, which we loosen beyond the standard menu at several settings of their thresholds. Fig.~\ref{fig:14}\firstref{fig:14} compares the DHT with that baseline. We find that the novelty DHT adds a little more than the hand-built lines, while the targeted DHT and a targeted SC both keep significantly more, and come close to each other.

Whether the target is new to the embedding, like the 13 channels, or one it was trained on, like Higgs to invisible, the targeted DHT keeps significantly more than the novelty trigger, the loosened menu or, for Higgs to invisible, a hand-built line, and comes close to a targeted SC. So the same hashed cells give, on their own, a strong targeted trigger, for signals one can simulate.

\section{Placement at Level-1, the HLT, or both}\label{sec:6}

This section asks two questions. First, does the embedding depend on the population it is trained on, events before or after the Level-1 selection? Second, where should a DHT sit, beside the standard menus: at the HLT, at Level-1, or at both?

\placemark{tab:8}%
\begin{table*}[t]
\footnotesize\setlength{\tabcolsep}{4pt}
\caption{Signal kept, in \% of the signal produced, split by the Level-1 line that sent it up and the HLT line that kept it, at four budgets of the DHT at the HLT, alone and with a DHT at Level-1.}
\label{tab:8}
\begin{threeparttable}
\begin{tabular}{>{\raggedright\arraybackslash}p{181.0pt}>{\centering\arraybackslash}p{43.3pt}>{\centering\arraybackslash}p{63.2pt}>{\centering\arraybackslash}p{63.2pt}>{\centering\arraybackslash}p{63.9pt}}
\toprule
\hyphenpenalty=10000\exhyphenpenalty=10000 DHT at the HLT, \% of its output, and line & \hyphenpenalty=10000\exhyphenpenalty=10000 HLT DHT alone & \hyphenpenalty=10000\exhyphenpenalty=10000 plus a Level-1 DHT at 1~\% of its rate & \hyphenpenalty=10000\exhyphenpenalty=10000 plus a Level-1 DHT at 5~\% of its rate & \hyphenpenalty=10000\exhyphenpenalty=10000 plus a Level-1 DHT at 10~\% of its rate\\
\midrule
1~\%: standard Level-1 menu & \mbox{\ALi{0}{1}.\ALd{00}{96}\ALc{~$\pm$~}{~\ensuremath{\pm}~}\ALi{0}{0}.\ALd{00}{17}} & \mbox{\ALi{0}{1}.\ALd{00}{62}\ALc{~$\pm$~}{~\ensuremath{\pm}~}\ALi{0}{0}.\ALd{00}{17}} & \mbox{\ALi{0}{1}.\ALd{00}{56}\ALc{~$\pm$~}{~\ensuremath{\pm}~}\ALi{0}{0}.\ALd{00}{16}} & \mbox{\ALi{0}{1}.\ALd{00}{54}\ALc{~$\pm$~}{~\ensuremath{\pm}~}\ALi{0}{0}.\ALd{00}{15}}\\
1~\%: only the Level-1 DHT & -- & \mbox{\ALi{0}{0}.\ALd{00}{33}\ALc{~$\pm$~}{~\ensuremath{\pm}~}\ALi{0}{0}.\ALd{00}{07}} & \mbox{\ALi{0}{0}.\ALd{00}{28}\ALc{~$\pm$~}{~\ensuremath{\pm}~}\ALi{0}{0}.\ALd{00}{06}} & \mbox{\ALi{0}{0}.\ALd{00}{25}\ALc{~$\pm$~}{~\ensuremath{\pm}~}\ALi{0}{0}.\ALd{00}{06}}\\
5~\%: standard Level-1 menu & \mbox{\ALi{0}{3}.\ALd{00}{51}\ALc{~$\pm$~}{~\ensuremath{\pm}~}\ALi{0}{0}.\ALd{00}{27}} & \mbox{\ALi{0}{3}.\ALd{00}{11}\ALc{~$\pm$~}{~\ensuremath{\pm}~}\ALi{0}{0}.\ALd{00}{23}} & \mbox{\ALi{0}{2}.\ALd{00}{88}\ALc{~$\pm$~}{~\ensuremath{\pm}~}\ALi{0}{0}.\ALd{00}{21}} & \mbox{\ALi{0}{2}.\ALd{00}{82}\ALc{~$\pm$~}{~\ensuremath{\pm}~}\ALi{0}{0}.\ALd{00}{19}}\\
5~\%: only the Level-1 DHT & -- & \mbox{\ALi{0}{0}.\ALd{00}{82}\ALc{~$\pm$~}{~\ensuremath{\pm}~}\ALi{0}{0}.\ALd{00}{09}} & \mbox{\ALi{0}{0}.\ALd{00}{82}\ALc{~$\pm$~}{~\ensuremath{\pm}~}\ALi{0}{0}.\ALd{00}{10}} & \mbox{\ALi{0}{0}.\ALd{00}{76}\ALc{~$\pm$~}{~\ensuremath{\pm}~}\ALi{0}{0}.\ALd{00}{10}}\\
10~\%: standard Level-1 menu & \mbox{\ALi{0}{4}.\ALd{00}{42}\ALc{~$\pm$~}{~\ensuremath{\pm}~}\ALi{0}{0}.\ALd{00}{26}} & \mbox{\ALi{0}{3}.\ALd{00}{95}\ALc{~$\pm$~}{~\ensuremath{\pm}~}\ALi{0}{0}.\ALd{00}{25}} & \mbox{\ALi{0}{3}.\ALd{00}{72}\ALc{~$\pm$~}{~\ensuremath{\pm}~}\ALi{0}{0}.\ALd{00}{25}} & \mbox{\ALi{0}{3}.\ALd{00}{65}\ALc{~$\pm$~}{~\ensuremath{\pm}~}\ALi{0}{0}.\ALd{00}{24}}\\
10~\%: only the Level-1 DHT & -- & \mbox{\ALi{0}{1}.\ALd{00}{10}\ALc{~$\pm$~}{~\ensuremath{\pm}~}\ALi{0}{0}.\ALd{00}{10}} & \mbox{\ALi{0}{1}.\ALd{00}{23}\ALc{~$\pm$~}{~\ensuremath{\pm}~}\ALi{0}{0}.\ALd{00}{12}} & \mbox{\ALi{0}{1}.\ALd{00}{17}\ALc{~$\pm$~}{~\ensuremath{\pm}~}\ALi{0}{0}.\ALd{00}{13}}\\
25~\%: standard Level-1 menu & \mbox{\ALi{0}{5}.\ALd{00}{78}\ALc{~$\pm$~}{~\ensuremath{\pm}~}\ALi{0}{0}.\ALd{00}{21}} & \mbox{\ALi{0}{5}.\ALd{00}{28}\ALc{~$\pm$~}{~\ensuremath{\pm}~}\ALi{0}{0}.\ALd{00}{28}} & \mbox{\ALi{0}{5}.\ALd{00}{01}\ALc{~$\pm$~}{~\ensuremath{\pm}~}\ALi{0}{0}.\ALd{00}{31}} & \mbox{\ALi{0}{4}.\ALd{00}{93}\ALc{~$\pm$~}{~\ensuremath{\pm}~}\ALi{0}{0}.\ALd{00}{31}}\\
25~\%: only the Level-1 DHT & -- & \mbox{\ALi{0}{1}.\ALd{00}{48}\ALc{~$\pm$~}{~\ensuremath{\pm}~}\ALi{0}{0}.\ALd{00}{12}} & \mbox{\ALi{0}{1}.\ALd{00}{88}\ALc{~$\pm$~}{~\ensuremath{\pm}~}\ALi{0}{0}.\ALd{00}{17}} & \mbox{\ALi{0}{1}.\ALd{00}{88}\ALc{~$\pm$~}{~\ensuremath{\pm}~}\ALi{0}{0}.\ALd{00}{19}}\\
every budget: only the Level-1 DHT, standard HLT & -- & \mbox{0.018~\ensuremath{\pm}~0.004} & \mbox{0.022~\ensuremath{\pm}~0.004} & \mbox{0.023~\ensuremath{\pm}~0.004}\\
\botrule
\end{tabular}
{\removelastskip\vskip3pt\tablefootnotefont\raggedright Each row names what sent the signal up, the standard Level-1 menu or only the Level-1 DHT. The DHT keeps it at the HLT, unless the row says the standard HLT. Values are means over the trainings, \ensuremath{\pm} their uncertainty. Every budget: Tab.~S11.\par}
\end{threeparttable}
\end{table*}

\subsection{Level-1 training sample}\label{sec:6.1}

A DHT at Level-1 sees events before the Level-1 selection. We therefore train a second embedding on those events, on the same inputs as the HLT embedding, with inputs of offline quality, as everywhere in this study, and compare it with the HLT embedding. At Level-1, we find that the two give about the same capture (Tab.~S12). At the HLT, the embedding trained after the Level-1 selection tends to capture more (part (b) of Tab.~S12). The DHT at Level-1 studied here is clearly optimistic, and not only through the offline quality of its inputs: its embedding reads particles far softer than the tracks Level-1 reconstructs~\cite{Summers:2023l1jets}.

\placemark{fig:15}%
\begin{figure*}[t]
\centering
\includegraphics{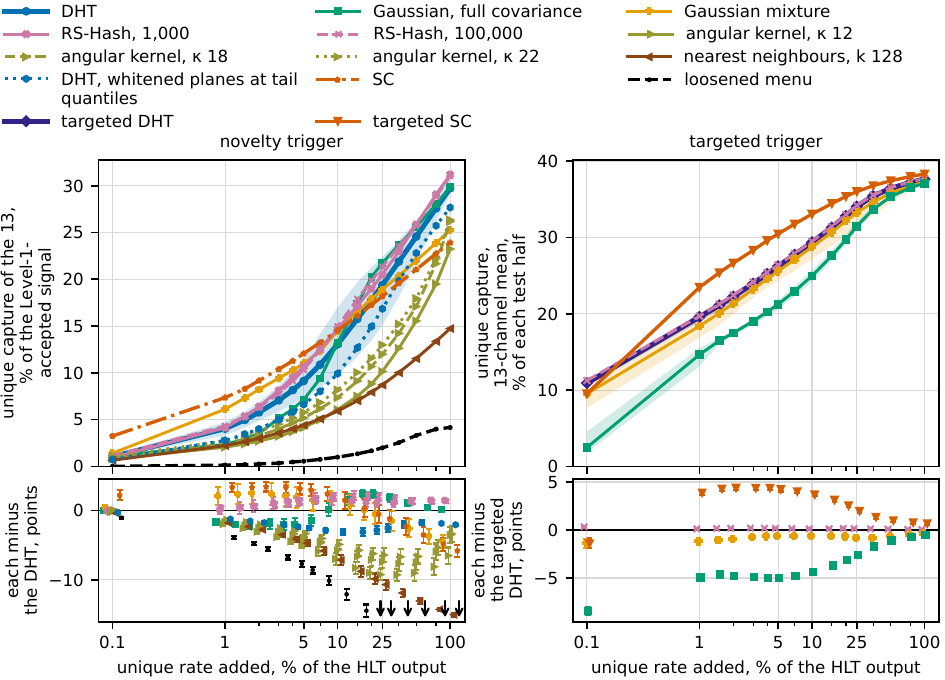}
\caption{Unique capture of the 13 never-trained processes against the unique rate added, for the DHT and each estimator on the same embedding, with SC and the loosened menu for reference. Right, the targeted trigger: the mean of the 13 channels, with each estimator used as the ratio of the signal and background densities, and the targeted SC for reference. Bands span the lowest to the highest training. Lower: the difference from the DHT (left) or the targeted DHT (right), in percentage points, positive where it keeps more. Arrows mark the loosened menu where it lies below the panel. The number after RS-Hash is its sample-size parameter.}
\label{fig:15}
\end{figure*}

\subsection{Second DHT at Level-1}\label{sec:6.2}

For this test only, we add a second DHT at Level-1, beside the standard Level-1 menu, whose thresholds do not change. Everywhere else in the HL-LHC study, the DHT runs at the HLT alone. The DHT at Level-1 takes 1, 5 or 10~\% of the 350~kHz Level-1 rate, and the DHT at the HLT runs on what Level-1 sends up. A Level-1 DHT changes what reaches the HLT, so here we measure the capture against all the signal produced, before any trigger. The measurement uses a sample simulated separately, before Level-1 (Tab.~S13). Adding a DHT at Level-1 raises the capture from about 10~\% of the HLT output, and more so at larger budgets (Fig.~\ref{fig:11}\firstref{fig:11}). Below that, it adds nothing we can resolve. We attribute this to two effects of the crossings the Level-1 DHT sends up, most of them background. First, they take part of the fixed HLT budget, leaving less for signal. Second, they join the background from which the DHT at the HLT estimates its density, changing which cells look rare. To see where the change in capture comes from, we split the kept signal by which Level-1 line sent it up, the standard menu or the DHT, and which HLT line kept it. As Table~\ref{tab:8}\firstref{tab:8} shows, what the Level-1 DHT sends up is kept almost only by the DHT at the HLT, and outweighs what it costs there from about 10~\% of the HLT output. With a DHT at Level-1, the rate added runs above the budget below about 5~\% (Fig.~\ref{fig:11}, right).

Taken together, even with these optimistic inputs, a DHT at Level-1 adds little, and only at large budgets, while it is harder to build, since Level-1 runs in hardware. These results therefore favour placing the DHT at the HLT.

\section{The estimator and the representation}\label{sec:8}

The DHT makes three choices: its score, how it estimates the density, and the space it hashes. This section tests them, for both the novelty and the targeted trigger. It first compares density estimators on the embedding, then the spaces the DHT can hash. We note that the settings of the DHT were tuned more than those of the other estimators.
\flushbottom

\subsection{Density estimators on the embedding}\label{sec:8.1}

\placemark{fig:16}%
\begin{figure*}[t]
\centering
\includegraphics{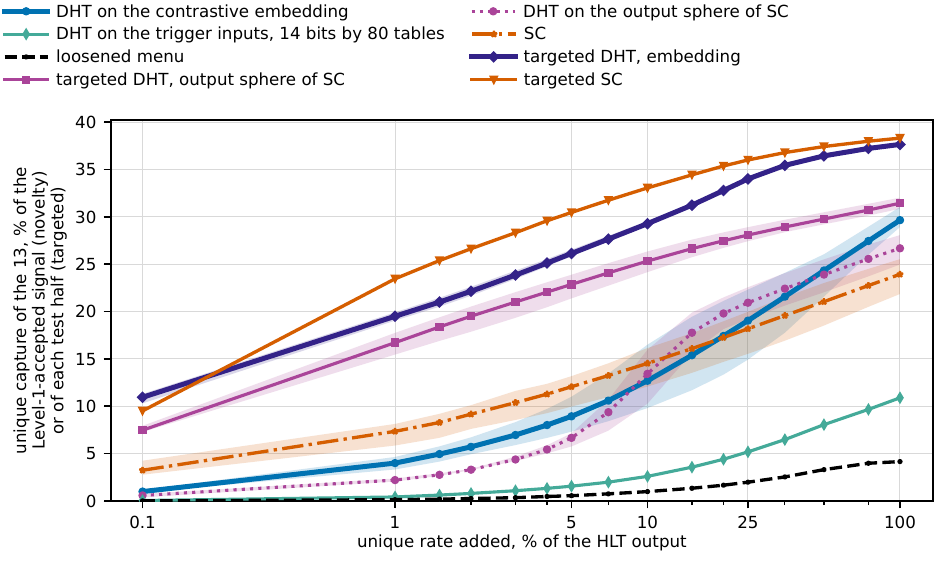}
\caption{Unique capture of the 13 never-trained processes against the unique rate added, for the DHT on the contrastive embedding, on the output of SC and on the trigger inputs, with SC itself and the loosened menu, and for the targeted trigger, the 13-channel mean on each channel's test half for the targeted DHT on the embedding and on the output sphere of SC, with the targeted SC. Bands span the lowest to the highest training.}
\label{fig:16}
\end{figure*}

Several of the estimators are tested in both triggers. In the targeted one, they model both the signal and the background density. The estimators are these.

\begin{enumerate}
\item The Gaussian with a full covariance, which scores an event by its Mahalanobis distance from the background, as in a CMS Level-1 scouting pipeline~\cite{Scheuller:2026aidascout}: fast, and performant. It streams and scores an event in 100~ns (Table~\ref{tab:2}). We find that it captures less than the DHT at low rates and marginally more at high ones (Fig.~\ref{fig:15}\firstref{fig:15}; Table~\ref{tab:5}). In the targeted trigger, as a ratio of two Gaussians, it captures markedly less (Fig.~\ref{fig:15}; Tab.~S14).
\item A Gaussian mixture of eight components, a more flexible fit of the same family. We find it level with the DHT over most of the range, but it does not stream, and in the targeted trigger it captures less (Fig.~\ref{fig:15}; Tab.~S14).
\item Nearest neighbours, the exact search that locality sensitive hashing approximates, at far higher cost. We find that it captures less than the DHT at every budget. It does not stream: it keeps the stored background, 155~MiB, and takes about 10~ms to score an event (Table~\ref{tab:2}).
\item The angular kernel, which the counts in randomly hashed cells estimate~\cite{Luo:2018ace,Coleman:2020race}, computed exactly over the stored background, at three widths. We find that it captures less than the DHT at every budget. Like nearest neighbours, it does not stream, and takes about 10~ms per event and 155~MiB (Table~\ref{tab:2}).
\item RS-Hash, an alternative hashing technique at higher cost, which counts events in randomly shifted grids over random subsets of the inputs~\cite{Sathe:2016rshash}. We find that it captures one to two points more than the DHT at most budgets, at either setting of its sample-size parameter. In the targeted trigger, it is slightly above the targeted DHT, by a fraction of a point. It does not stream: its model grows with the stream, and it costs more (Table~\ref{tab:2}).
\item The DHT with whitened planes at tail quantiles, the choice made for the raw trigger inputs, without an embedding (Sect.~\ref{sec:8.2}). We find that on the embedding it captures less than the DHT with random planes at every budget. Like the DHT, it streams.
\item The DHT with 80 tables in place of 20, at four times the counting memory. We find that it adds a little capture, a marginal gain for its cost. It streams, and updates about four times slower than with 20 tables (Table~\ref{tab:2}).
\item The DHT with planes chosen on the Tier A signals, those used in training, rather than drawn at random, one rung up the ladder of assumptions (Sect.~\ref{sec:3.3}). We find that it raises the novelty capture, by steering toward known signals, but in the targeted trigger it captures less than random planes (Table~\ref{tab:9}). Like the DHT, it streams.
\end{enumerate}

\subsection{The representation}\label{sec:8.2}

The DHT hashes the contrastive embedding, but it could hash other spaces. Fig.~\ref{fig:16}\firstref{fig:16} compares it with two others, the trigger inputs and the output of SC.

\begin{enumerate}
\item The trigger inputs, the 20 numbers the standard HLT lines cut on, one per line. The DHT runs on them unchanged, with the same score, so this shows what it adds to the existing trigger with no learning at all.

Since this space is not a sphere, we offset the planes into the tail of the background, as whitened planes at tail quantiles. A scan on the trained signals sets 14 bits and 80 tables here. We find that it gains over loosening the menu, but less than the embedding. Random planes through the origin fail on these inputs.
\item The output of SC, taken as the square root of its class probabilities so that it lies on a sphere: a learned space trained with labels. SC has four trainings. We find it level with the embedding over most of the range, with the embedding ahead at small budgets. In the targeted trigger, the embedding captures more at every budget, in each of the four trainings (Fig.~\ref{fig:16}).
\end{enumerate}

Through the course of our studies, we extensively explored other combinations of estimators and embedding spaces, but found no better combination that meets a trigger's requirements. The final numbers are computed for those worth showing.

\subsection{Interpretation}\label{sec:8.3}

On the trigger inputs alone, with the same score and no learning, the DHT already gains over loosening the menu, at little cost: scoring by density does better than cutting on thresholds. Hashing a learned space adds more, and the contrastive embedding does best. On that embedding, the DHT again stands out among the estimators. Nearest neighbours and the angular kernel are the exact methods that hashing approximates, so one might expect them to capture more. We find the reverse, and attribute it largely to the DHT's logarithmic score (Sect.~\ref{sec:3.5}). RS-Hash, which also averages the logarithm of its counts, keeps up with the DHT or beats it, but only the DHT does so while streaming at low cost (Table~\ref{tab:2}). Each of the three choices holds up when tested alone, and together they make a strong trigger, at a cost a trigger can carry.

\section{Offline searches}\label{sec:9}

\placemark{fig:17}%
\begin{figure*}[t]
\centering
\includegraphics{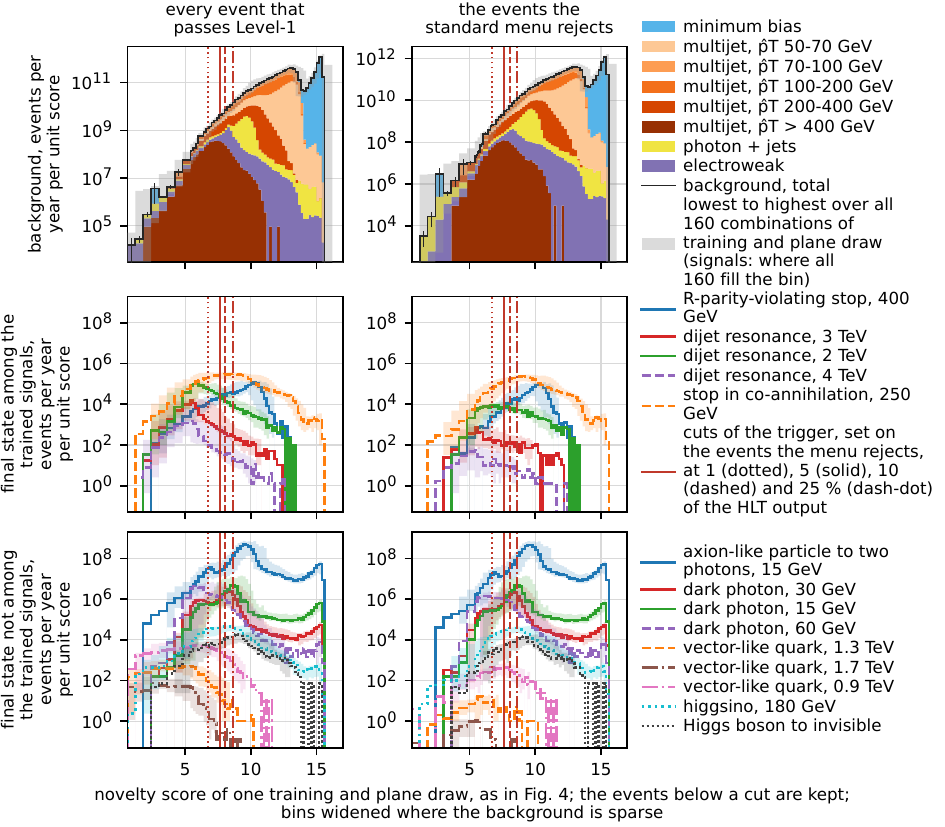}
\caption{The novelty score of the stored events over one year (300~fb\ensuremath{^{-1}}), for one training and plane draw, as in Fig.~\ref{fig:4}. Upper: the background, stacked by class. Middle and lower: the 13 never-trained processes, whose final state is or is not among the trained signals, and in the lower panel Higgs to invisible, a trained signal, in events per year at their benchmark cross-sections (Tabs.~S2 and S3). Bands span all combinations of training and plane draw. Left: every event that passes Level-1. Right: the events the standard menu rejects. Lines mark the cuts at 1, 5, 10 and 25~\% of the HLT output; the events below a cut are kept.}
\label{fig:17}
\end{figure*}

\placemark{fig:18}%
\begin{figure*}[t]
\centering
\includegraphics{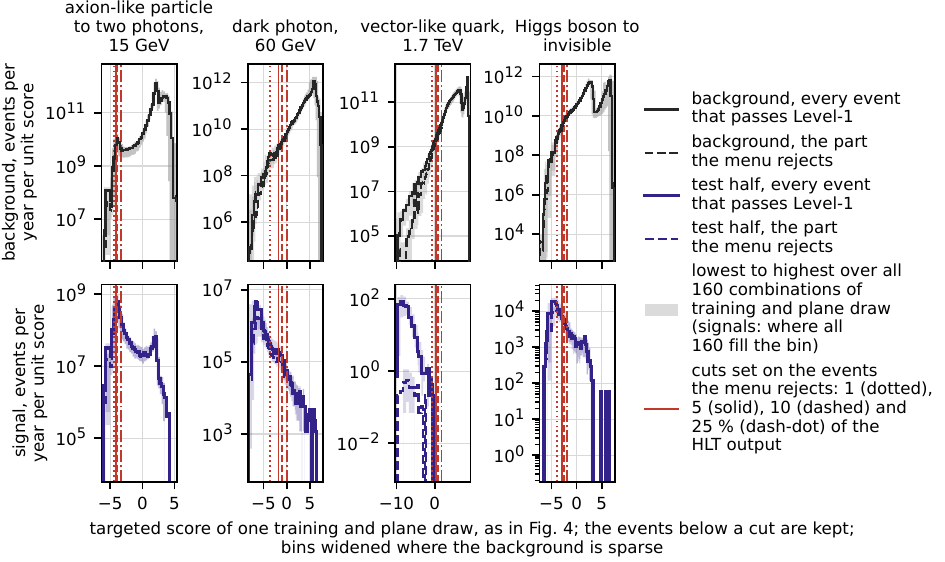}
\caption{The targeted score of the stored events for Higgs to invisible and three of the 13 channels, for one training and plane draw, as in Fig.~\ref{fig:4}. Upper: the background per year. Lower: each channel's test half, in events per year at their benchmark cross-sections (Tabs.~S2 and S3). Solid: every event that passes Level-1; dashed: the part the menu rejects. The three channels were fixed in advance: the closest to, the farthest from and the median against the targeted SC. Bands span all combinations of training and plane draw. Lines mark the cuts at 1, 5, 10 and 25~\% of the HLT output.}
\label{fig:18}
\end{figure*}

\placemark{fig:19}%
\begin{figure*}[t]
\centering
\includegraphics{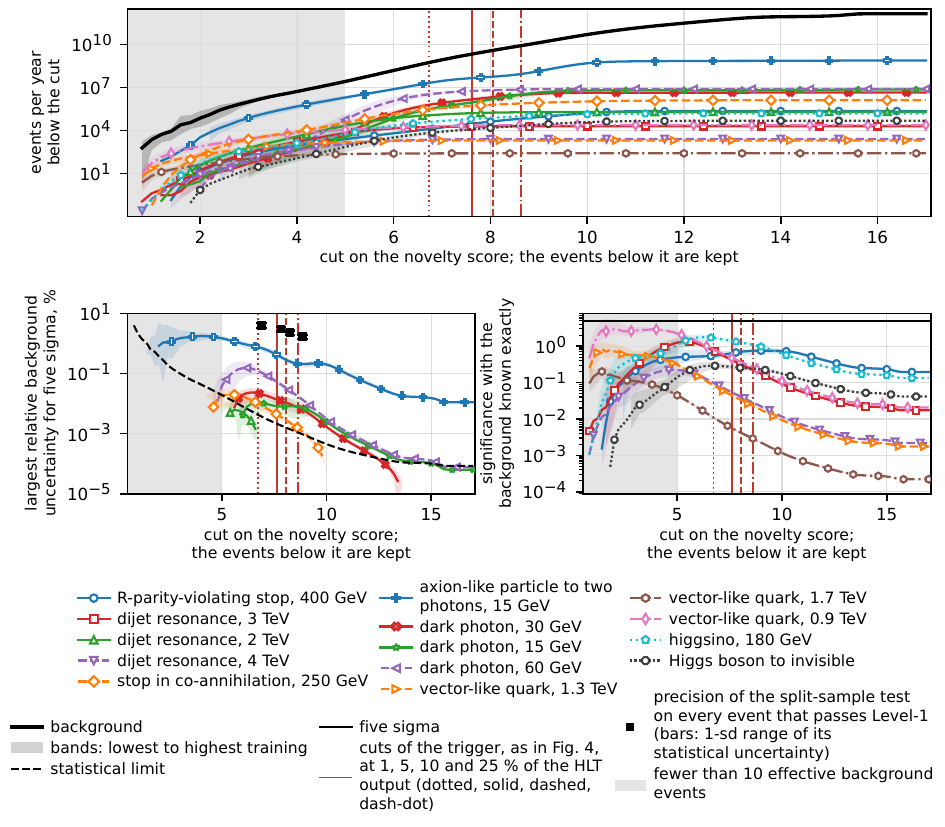}
\caption{An inclusive search on the novelty score, on every event that passes Level-1, over one year. Upper: the background and each process kept below the cut. Lower left: for the processes that can reach five sigma, the largest uncertainty on the background that still gives it; squares mark the precision of our split-sample test, the dashed line the statistical limit. Lower right: for the rest, the significance with the background known exactly. Lines mark the cuts at 1, 5, 10 and 25~\% of the HLT output; in the shaded region, fewer than ten effective background events lie below the cut.}
\label{fig:19}
\end{figure*}

The count tables of the DHT also record the events the trigger rejects: for every cell of the embedding they hold how many events of the stream fell there, a compact, continuously updated density estimate of the untriggered data. We leave a full general-search strategy to later work; here we make a first assessment of these tables for that use. This section first describes what can be kept from the trigger, then how well its score separates signal, what a search would need, and last the background prediction and the look-elsewhere effect. The simulated sample holds only a small fraction of a year's data, so these tests check how the method behaves, not the precision a real search would reach.

\subsection{Storage of the untriggered data}\label{sec:9.1}

Three things can be kept, alone or together:

\begin{enumerate}
\item The count tables, of fixed size, for each block or for the run, which give the density and the background prediction used here (about 1.25~MiB a copy, or about 200~GB a year kept once per luminosity section, about 23 seconds of data taking).
\item The hashed codes of every event, which allow the cells to be refilled or regrouped later (about 50 TB a year).
\item The embedding vectors of every event, which allow the events to be hashed another way or rescored with any estimator (about 90 TB a year in half precision).
\end{enumerate}

\placemark{tab:10}%
\begin{table*}[t]
\footnotesize\setlength{\tabcolsep}{4pt}
\caption{Searches for each signal within its final state, with a conventional cut, named by its variable, and the two DHT scores. Under ``menu accepts'' is the value in one year on the events the standard menu accepts. The last two columns are ratios to that value, with the DHT's events added and with every event that passes Level-1; above one is better. Other processes that do not reach five sigma are in Tab.~S18.}
\label{tab:10}
\begin{threeparttable}
\begin{tabular}{>{\raggedright\arraybackslash}p{115.4pt}>{\raggedright\arraybackslash}p{103.2pt}>{\centering\arraybackslash}p{68.4pt}>{\centering\arraybackslash}p{63.8pt}>{\centering\arraybackslash}p{63.8pt}}
\toprule
\hyphenpenalty=10000\exhyphenpenalty=10000 process & \hyphenpenalty=10000\exhyphenpenalty=10000 analysis & \hyphenpenalty=10000\exhyphenpenalty=10000 menu accepts & \hyphenpenalty=10000\exhyphenpenalty=10000 with the DHT's events, ratio & \hyphenpenalty=10000\exhyphenpenalty=10000 all Level-1 events, ratio\\
\midrule
\multicolumn{5}{l}{{\boldmath\bfseries Five sigma reached: largest relative background uncertainty, \%}}\\\addlinespace[3pt]
dark photon, 15~GeV & \mbox{mass window} & \mbox{\ALr{0.0092}{0.20}~$\pm$~\ALw{0.0029}{0.09}} & \mbox{\ALr{2.11}{2.11}~$\pm$~\ALw{0.17}{0.17}} & \mbox{\ALr{0.040}{0.040}~$\pm$~\ALw{0.015}{0.015}}\\
(two leptons) & \mbox{targeted score} & \mbox{\ALr{0.0092}{0.33}~$\pm$~\ALw{0.0029}{0.02}} & \mbox{\ALr{2.11}{2.55}~$\pm$~\ALw{0.17}{0.15}} & \mbox{\ALr{0.040}{6.6}~$\pm$~\ALw{0.015}{0.4}}\\
 & \mbox{novelty score} & \mbox{\ALr{0.0092}{0.079}~$\pm$~\ALw{0.0029}{0.008}} & \mbox{\ALr{2.11}{1.22}~$\pm$~\ALw{0.17}{0.05}} & \mbox{\ALr{0.040}{1.37}~$\pm$~\ALw{0.015}{0.10}}\\\addlinespace[3pt]
dark photon, 30~GeV & \mbox{mass window} & \mbox{\ALr{0.0092}{0.37}~$\pm$~\ALw{0.0029}{0.09}} & \mbox{\ALr{2.11}{1.39}~$\pm$~\ALw{0.17}{0.01}} & \mbox{\ALr{0.040}{0.14}~$\pm$~\ALw{0.015}{0.03}}\\
(two leptons) & \mbox{targeted score} & \mbox{\ALr{0.0092}{2.1}~$\pm$~\ALw{0.0029}{0.5}} & \mbox{\ALr{2.11}{1.02}~$\pm$~\ALw{0.17}{0.02}} & \mbox{\ALr{0.040}{0.99}~$\pm$~\ALw{0.015}{0.03}}\\
 & \mbox{novelty score} & \mbox{\ALr{0.0092}{0.26}~$\pm$~\ALw{0.0029}{0.02}} & \mbox{\ALr{2.11}{1.01}~$\pm$~\ALw{0.17}{0.04}} & \mbox{\ALr{0.040}{1.01}~$\pm$~\ALw{0.015}{0.04}}\\\addlinespace[3pt]
dark photon, 60~GeV & \mbox{mass window} & \mbox{\ALr{0.0092}{3.0}~$\pm$~\ALw{0.0029}{1.1}} & \mbox{\ALr{2.11}{1.16}~$\pm$~\ALw{0.17}{0.02}} & \mbox{\ALr{0.040}{0.15}~$\pm$~\ALw{0.015}{0.04}}\\
(two leptons) & \mbox{targeted score} & \mbox{\ALr{0.0092}{12.8}~$\pm$~\ALw{0.0029}{2.2}} & \mbox{\ALr{2.11}{1.00}~$\pm$~\ALw{0.17}{0.01}} & \mbox{\ALr{0.040}{1.00}~$\pm$~\ALw{0.015}{0.01}}\\
 & \mbox{novelty score} & \mbox{\ALr{0.0092}{1.77}~$\pm$~\ALw{0.0029}{0.16}} & \mbox{\ALr{2.11}{0.86}~$\pm$~\ALw{0.17}{0.03}} & \mbox{\ALr{0.040}{0.86}~$\pm$~\ALw{0.015}{0.03}}\\\addlinespace[3pt]
axion-like particle & \mbox{mass window} & \mbox{\ALr{0.0092}{12}~$\pm$~\ALw{0.0029}{8}} & \mbox{\ALr{2.11}{1.00}~$\pm$~\ALw{0.17}{0.06}} & \mbox{\ALr{0.040}{0.43}~$\pm$~\ALw{0.015}{0.21}}\\
(two photons) & \mbox{targeted score} & \mbox{\ALr{0.0092}{2.3}~$\pm$~\ALw{0.0029}{0.7}} & \mbox{\ALr{2.11}{1.09}~$\pm$~\ALw{0.17}{0.07}} & \mbox{\ALr{0.040}{1.12}~$\pm$~\ALw{0.015}{0.30}}\\
 & \mbox{novelty score} & \mbox{\ALr{0.0092}{0.93}~$\pm$~\ALw{0.0029}{0.11}} & \mbox{\ALr{2.11}{1.00}~$\pm$~\ALw{0.17}{0.06}} & \mbox{\ALr{0.040}{1.00}~$\pm$~\ALw{0.015}{0.06}}\\\addlinespace[3pt]
stop in co-annihilation & \mbox{missing momentum} & \mbox{\ALr{0.0092}{2.97}~$\pm$~\ALw{0.0029}{0.46}} & 1 & 1\\
(missing momentum and jets) & \mbox{targeted score} & \mbox{\ALr{0.0092}{0.154}~$\pm$~\ALw{0.0029}{0.018}} & \mbox{\ALr{2.11}{0.84}~$\pm$~\ALw{0.17}{0.04}} & \mbox{\ALr{0.040}{0.85}~$\pm$~\ALw{0.015}{0.04}}\\
 & \mbox{novelty score} & \mbox{\ALr{0.0092}{0.081}~$\pm$~\ALw{0.0029}{0.014}} & \mbox{\ALr{2.11}{0.73}~$\pm$~\ALw{0.17}{0.09}} & \mbox{\ALr{0.040}{0.73}~$\pm$~\ALw{0.015}{0.09}}\\\addlinespace[3pt]
dijet resonance, 2~TeV & \mbox{scalar sum} & \mbox{\ALr{0.0092}{0.034}~$\pm$~\ALw{0.0029}{0.015}} & 1 & 1\\
(jets) & \mbox{targeted score} & \mbox{\ALr{0.0092}{0.20}~$\pm$~\ALw{0.0029}{0.09}} & \mbox{\ALr{2.11}{0.99}~$\pm$~\ALw{0.17}{0.05}} & \mbox{\ALr{0.040}{0.99}~$\pm$~\ALw{0.015}{0.05}}\\
 & \mbox{novelty score} & \mbox{\ALr{0.0092}{0.0092}~$\pm$~\ALw{0.0029}{0.0029}} & \mbox{\ALr{2.11}{0.76}~$\pm$~\ALw{0.17}{0.03\rlap{\ensuremath{\dagger}}}} & \mbox{\ALr{0.040}{0.76}~$\pm$~\ALw{0.015}{0.03\rlap{\ensuremath{\dagger}}}}\\\addlinespace[3pt]
\midrule
\multicolumn{5}{l}{{\boldmath\bfseries Five sigma not reached: significance with the background known exactly}}\\\addlinespace[3pt]
Higgs to invisible & \mbox{vector-boson fusion~\cite{CMS:2022qva}} & \mbox{\ALr{0.0092}{1.46}~$\pm$~\ALw{0.0029}{0.20}} & 1 & 1\\
(missing momentum and jets) & \mbox{targeted score} & \mbox{\ALr{0.0092}{1.44}~$\pm$~\ALw{0.0029}{0.09}} & \mbox{\ALr{2.11}{1.09}~$\pm$~\ALw{0.17}{0.06}} & \mbox{\ALr{0.040}{1.18}~$\pm$~\ALw{0.015}{0.07}}\\
 & \mbox{novelty score} & \mbox{\ALr{0.0092}{0.62}~$\pm$~\ALw{0.0029}{0.05}} & \mbox{\ALr{2.11}{1.09}~$\pm$~\ALw{0.17}{0.03}} & \mbox{\ALr{0.040}{1.00}~$\pm$~\ALw{0.015}{0.06}}\\
\botrule
\end{tabular}
{\removelastskip\vskip3pt\tablefootnotefont\raggedright All cuts are set at the largest reach, the hash cuts keeping at least ten effective background events.\par A ratio of exactly 1: no events beyond those the menu records; \ensuremath{\dagger}: ratio of significances. \par \textit{Errors: value \ensuremath{\pm} its statistical uncertainty; ratios, \ensuremath{\pm} the uncertainty of the paired ratio.}\par}
\end{threeparttable}
\end{table*}

Since the hashing chosen for the trigger may not suit a search, keeping the embeddings is worthwhile. A search could then hash them again, and here we assess hashing as the tool for density estimation in such a search.

\subsection{Score of the stored events}\label{sec:9.2}

Every event that passes Level-1 can be scored from the same count tables the trigger uses, at one lookup per table (Sect.~\ref{sec:3.5}). As in the trigger, we use the mean of the logarithms of the counts, which separates signal from background better than the plain mean.

Fig.~\ref{fig:17}\firstref{fig:17} shows this novelty score over a year of running, for the background, the 13 never-trained processes and Higgs to invisible, on every event that passes Level-1 and on those the standard menu rejects. We find that every process sits at lower score than the bulk of the background, except a part of the two lightest, the axion-like particle and the 15~GeV dark photon, which sits in the minimum-bias peak (Fig.~\ref{fig:17}).

It is notable that the two panels of Fig.~\ref{fig:17} look much alike for most processes. It suggests that the standard menu rejects much of the signal, and that what it rejects still sits apart from the background. These are not events kept only to be cut later, but events a search can use.

The same tables can also serve a targeted search offline. Given a signal model, the targeted score (Sect.~\ref{sec:7.1}) separates most channels further from the background than the novelty score does (Fig.~\ref{fig:18}\firstref{fig:18}).

\subsection{Needs and gains of a search}\label{sec:9.3}

We first consider an inclusive search, which cuts on the score alone, with no requirement on the final state. It must know the background below its cut. Fig.~\ref{fig:19}\firstref{fig:19} shows how well, for a five-sigma discovery in one year, on every event that passes Level-1. We find that nearly half of the signals, mostly light ones, can reach five sigma, but only with the background known very precisely: to about a percent for the axion-like particle, and far better for the rest. Our split-sample test of the hashed density gets only to a few percent, limited by the size of our simulated sample (squares in Fig.~\ref{fig:19}).

A search can instead require a final state first, such as two leptons, two photons, or missing momentum with jets. Table~\ref{tab:10}\firstref{tab:10} applies such requirements and then cuts within them, either on a DHT score, novelty or targeted, or with a conventional cut. For the light signals, requiring the final state first helps a lot (Fig.~\ref{fig:19} against Table~\ref{tab:10}).

Table~\ref{tab:10} shows each search on three sets of stored events: what the standard menu records, that plus what the DHT adds at 5~\% of the HLT output, and every event that passes Level-1. The largest gain is for the 15~GeV dark photon. With the targeted score, its reach grows more than twofold with the DHT's events, and about sixfold on every event that passes Level-1. Higgs to invisible gains about a tenth. In contrast, for the stop in co-annihilation and the 2~TeV dijet resonance, the added events cost, since they are less pure than those already recorded. For the rest, they change little. So there is evidence that the stored scores help a search in select cases, mostly light, soft signals the standard menu records poorly.

Where one plain variable isolates the signal, the conventional cut beats the novelty score, as the mass window does for the dark photons and missing momentum for the stop in co-annihilation. The targeted score does better than the conventional cut for most signals, but not for the stop or the axion-like particle, and is level for Higgs to invisible. The DHT's events help the conventional cut too, for the soft dark photons. But on every event that passes Level-1, its mass windows fill with minimum-bias events and it loses.

\placemark{tab:11}%
\begin{table}[!tbp]
\footnotesize\setlength{\tabcolsep}{4pt}
\caption{Closure of the background estimate in the cells the DHT keeps. One part of the held-out background plays the data. The other, on which the threshold was set, is scaled to the same size and gives the expectation (Sect.~\ref{sec:9.4}). The last column is the chance that the test would detect a true excess of that size.}
\label{tab:11}
\begin{tabular}{>{\raggedright\arraybackslash}p{39.5pt}>{\centering\arraybackslash}p{52.9pt}>{\centering\arraybackslash}p{42.9pt}>{\centering\arraybackslash}p{48.4pt}}
\toprule
\hyphenpenalty=10000\exhyphenpenalty=10000 \% of the HLT output & \hyphenpenalty=10000\exhyphenpenalty=10000 observed over expected & \hyphenpenalty=10000\exhyphenpenalty=10000 95~\% interval & \hyphenpenalty=10000\exhyphenpenalty=10000 chance to detect a 10~\% excess\\
\midrule
1 & \mbox{\ALi{0}{1}.\ALd{00}{10}\ALc{~$\pm$~}{~\ensuremath{\pm}~}\ALi{0}{0}.\ALd{00}{08}} & 0.93 to 1.26 & 0.22\\
5 & \mbox{\ALi{0}{1}.\ALd{00}{04}\ALc{~$\pm$~}{~\ensuremath{\pm}~}\ALi{0}{0}.\ALd{00}{05}} & 0.95 to 1.13 & 0.59\\
10 & \mbox{\ALi{0}{1}.\ALd{00}{02}\ALc{~$\pm$~}{~\ensuremath{\pm}~}\ALi{0}{0}.\ALd{00}{03}} & 0.96 to 1.09 & 0.86\\
25 & \mbox{\ALi{0}{1}.\ALd{00}{00}\ALc{~$\pm$~}{~\ensuremath{\pm}~}\ALi{0}{0}.\ALd{00}{02}} & 0.96 to 1.05 & 0.99\\
\botrule
\end{tabular}
\end{table}

These results carry three caveats. The backgrounds with leptons or photons come mostly from the fast simulation's fake objects. The significances are statistical only, from one simulated block. And the Higgs to invisible selection is a simplified version of the published search (Tab.~S18).

\raggedbottom
\subsection{The background prediction}\label{sec:9.4}

A search on the kept cells needs the background in them predicted. Here we test whether the tables can do that: whether counts filled from one sample predict the counts of another. The test is small, far from a full year of data, but it shows whether the idea works.

We split the held-out simulated background in two. One part plays the data, and the other, scaled to the same size, gives the expected count in the cells the trigger keeps. We check two things. On average, the ratio of observed to expected is consistent with one at every budget, though at small budgets an excess of a tenth is not yet excluded (Table~\ref{tab:11}\firstref{tab:11}). And across many cells and blocks, a test for an excess, set to give false alarms 5~\% of the time, gives them about as often as set (part (b) of Tab.~S16). Its power is low, since it watches only the cells where the trigger keeps background at least once per block.

This is a closure test in simulation, and others have found that an estimate can close in simulation yet fail on recorded data, after a selection on a strong learned score~\cite{Mikuni:2026fmsearch}. So we also ran the same test on two Run 3 zero-bias runs, where it again gives false alarms only as often as it is set to (Sect.~\ref{sec:10.4}). That covers one run at a time; a full search over a year would need its own look-elsewhere correction, which we leave to later work~\cite{Hein:2512.13787,Gross:2010qma,Araz:2606.13780}.

Within the statistics of our simulated sample and the Run 3 open data, these tests illustrate that density hashing can serve as a tool for background estimation. A general search could estimate its background in the hashed cells, by whatever method it chooses, in place of bins in hand-chosen variables.

Taken together, these tests cover many of the pieces a search needs. The tables are cheap to keep, and their scores separate signal from background, even in the events the standard menu rejects. Within a signature, the events the DHT adds help a search for some light signals, and the tables predict the background, in simulation and on Run 3 data. What remains is a background estimate precise enough for a discovery, and a look-elsewhere correction over a full year.

\section{Validation on Run 3 data at Level-1}\label{sec:10}

The results of Sects.~\ref{sec:5} to \ref{sec:9} rest on simulation, where the stream is stationary. This section serves two purposes on real data. First, we validate the DHT against the Level-1 menu that actually ran and the AXOL1TL autoencoder deployed in it. Second, we test what simulation cannot: updating the counts from one block of a real, changing stream to the next. The test is at Level-1, because the open data holds only Level-1 objects. Its inputs and rates differ from the HLT of the preceding sections, so this is a validation, not an argument for running the DHT at Level-1 (Sect.~\ref{sec:6}). This section first describes the data and the method, then compares the capture against the rate added, and last tests the block-to-block update.
\flushbottom

\subsection{Data}\label{sec:10.1}

\placemark{tab:12}%
\begin{table*}[t]
\footnotesize\setlength{\tabcolsep}{3pt}
\caption{Run 3 at Level-1: mean unique capture of the 19 simulated families, against the rate added to the rebuilt Level-1 menu, in \% of the recorded Level-1 accept rate. The first row is the DHT with its uncertainties; each other row is another method minus the DHT, as in Table~\ref{tab:5}. AXOL1TL is its one released model.}
\label{tab:12}
\begin{tabular}{>{\raggedright\arraybackslash}p{58mm}>{\centering\arraybackslash}p{\dimexpr(\textwidth-58mm-8\tabcolsep)/3\relax}>{\centering\arraybackslash}p{\dimexpr(\textwidth-58mm-8\tabcolsep)/3\relax}>{\centering\arraybackslash}p{\dimexpr(\textwidth-58mm-8\tabcolsep)/3\relax}}
\toprule
\hyphenpenalty=10000 budget, \% of the recorded Level-1 accept rate & \hyphenpenalty=10000 1 & \hyphenpenalty=10000 5 & \hyphenpenalty=10000 10\\
\midrule
DHT, three trainings by three plane draws & \ALtwo{\ALwb{{\boldmath\bfseries +0.00\kern2pt$\pm$\kern2pt0.00}}{\ALib{{\boldmath\bfseries +0}}{0}.81\kern2pt$\pm$\kern2pt0.02}}{{\boldmath\bfseries +0.00\kern2pt$\pm$\kern2pt0.00}}{$\pm$\,0.01\,$\pm$\,0.02} & \ALtwo{\ALwb{{\boldmath\bfseries +0.00\kern2pt$\pm$\kern2pt0.00}}{\ALib{{\boldmath\bfseries +0}}{1}.57\kern2pt$\pm$\kern2pt0.02}}{{\boldmath\bfseries +0.00\kern2pt$\pm$\kern2pt0.00}}{$\pm$\,0.03\,$\pm$\,0.04} & \ALtwo{\ALwb{{\boldmath\bfseries +0.00\kern2pt$\pm$\kern2pt0.00}}{\ALib{{\boldmath\bfseries +0}}{2}.19\kern2pt$\pm$\kern2pt0.02}}{{\boldmath\bfseries +0.00\kern2pt$\pm$\kern2pt0.00}}{$\pm$\,0.04\,$\pm$\,0.05}\\\addlinespace[2pt]
AXOL1TL v5, emulated & {\boldmath\bfseries \ALwb{{\boldmath\bfseries +0.00\kern2pt$\pm$\kern2pt0.00}}{\ALib{{\boldmath\bfseries +0}}{\ensuremath{-}0}.15\kern2pt$\pm$\kern2pt0.04}} & {\boldmath\bfseries \ALwb{{\boldmath\bfseries +0.00\kern2pt$\pm$\kern2pt0.00}}{\ALib{{\boldmath\bfseries +0}}{+0}.25\kern2pt$\pm$\kern2pt0.06}} & {\boldmath\bfseries \ALwb{{\boldmath\bfseries +0.00\kern2pt$\pm$\kern2pt0.00}}{\ALib{{\boldmath\bfseries +0}}{+0}.45\kern2pt$\pm$\kern2pt0.08}}\\\addlinespace[2pt]
the classifier on the same inputs, trained on simulation alone, five trainings & {\boldmath\bfseries \ALwb{{\boldmath\bfseries +0.00\kern2pt$\pm$\kern2pt0.00}}{\ALib{{\boldmath\bfseries +0}}{\ensuremath{-}0}.47\kern2pt$\pm$\kern2pt0.04}} & {\boldmath\bfseries \ALwb{{\boldmath\bfseries +0.00\kern2pt$\pm$\kern2pt0.00}}{\ALib{{\boldmath\bfseries +0}}{\ensuremath{-}0}.19\kern2pt$\pm$\kern2pt0.07}} & \ALwb{{\boldmath\bfseries +0.00\kern2pt$\pm$\kern2pt0.00}}{\ALib{{\boldmath\bfseries +0}}{+0}.18\kern2pt$\pm$\kern2pt0.09}\\\addlinespace[2pt]
the recorded Level-1 menu loosened by one common factor & {\boldmath\bfseries \ALwb{{\boldmath\bfseries +0.00\kern2pt$\pm$\kern2pt0.00}}{\ALib{{\boldmath\bfseries +0}}{\ensuremath{-}0}.62\kern2pt$\pm$\kern2pt0.03}} & {\boldmath\bfseries \ALwb{{\boldmath\bfseries +0.00\kern2pt$\pm$\kern2pt0.00}}{\ALib{{\boldmath\bfseries +0}}{\ensuremath{-}1}.07\kern2pt$\pm$\kern2pt0.06}} & {\boldmath\bfseries \ALwb{{\boldmath\bfseries +0.00\kern2pt$\pm$\kern2pt0.00}}{\ALib{{\boldmath\bfseries +0}}{\ensuremath{-}1}.23\kern2pt$\pm$\kern2pt0.07}}\\\addlinespace[2pt]
\textit{total uncertainty of the DHT row} & \ALwb{{\boldmath\bfseries +0.00\kern2pt$\pm$\kern2pt0.00}}{\ALib{{\boldmath\bfseries +0}}{0}.03} & \ALwb{{\boldmath\bfseries +0.00\kern2pt$\pm$\kern2pt0.00}}{\ALib{{\boldmath\bfseries +0}}{0}.05} & \ALwb{{\boldmath\bfseries +0.00\kern2pt$\pm$\kern2pt0.00}}{\ALib{{\boldmath\bfseries +0}}{0}.07}\\\addlinespace[2pt]
\botrule
\end{tabular}
\par\vspace{6pt}
\begin{tabular}{>{\raggedright\arraybackslash}p{58mm}>{\centering\arraybackslash}p{\dimexpr(\textwidth-58mm-8\tabcolsep)/3\relax}>{\centering\arraybackslash}p{\dimexpr(\textwidth-58mm-8\tabcolsep)/3\relax}>{\centering\arraybackslash}p{\dimexpr(\textwidth-58mm-8\tabcolsep)/3\relax}}
\toprule
\hyphenpenalty=10000 budget, \% of the recorded Level-1 accept rate & \hyphenpenalty=10000 25 & \hyphenpenalty=10000 50 & \hyphenpenalty=10000 100\\
\midrule
DHT, three trainings by three plane draws & \ALtwo{\ALwb{{\boldmath\bfseries +0.00\kern2pt$\pm$\kern2pt0.00}}{\ALib{{\boldmath\bfseries +0}}{3}.60\kern2pt$\pm$\kern2pt0.03}}{{\boldmath\bfseries +0.00\kern2pt$\pm$\kern2pt0.00}}{$\pm$\,0.07\,$\pm$\,0.08} & \ALtwo{\ALwb{{\boldmath\bfseries +0.00\kern2pt$\pm$\kern2pt0.00}}{\ALib{{\boldmath\bfseries +0}}{5}.40\kern2pt$\pm$\kern2pt0.03}}{{\boldmath\bfseries +0.00\kern2pt$\pm$\kern2pt0.00}}{$\pm$\,0.09\,$\pm$\,0.09} & \ALtwo{\ALwb{{\boldmath\bfseries +0.00\kern2pt$\pm$\kern2pt0.00}}{\ALib{{\boldmath\bfseries +0}}{7}.86\kern2pt$\pm$\kern2pt0.03}}{{\boldmath\bfseries +0.00\kern2pt$\pm$\kern2pt0.00}}{$\pm$\,0.09\,$\pm$\,0.04}\\\addlinespace[2pt]
AXOL1TL v5, emulated & {\boldmath\bfseries \ALwb{{\boldmath\bfseries +0.00\kern2pt$\pm$\kern2pt0.00}}{\ALib{{\boldmath\bfseries +0}}{+0}.48\kern2pt$\pm$\kern2pt0.12}} & \ALwb{{\boldmath\bfseries +0.00\kern2pt$\pm$\kern2pt0.00}}{\ALib{{\boldmath\bfseries +0}}{\ensuremath{-}0}.03\kern2pt$\pm$\kern2pt0.13} & {\boldmath\bfseries \ALwb{{\boldmath\bfseries +0.00\kern2pt$\pm$\kern2pt0.00}}{\ALib{{\boldmath\bfseries +0}}{\ensuremath{-}0}.93\kern2pt$\pm$\kern2pt0.10}}\\\addlinespace[2pt]
the classifier on the same inputs, trained on simulation alone, five trainings & {\boldmath\bfseries \ALwb{{\boldmath\bfseries +0.00\kern2pt$\pm$\kern2pt0.00}}{\ALib{{\boldmath\bfseries +0}}{+0}.78\kern2pt$\pm$\kern2pt0.12}} & {\boldmath\bfseries \ALwb{{\boldmath\bfseries +0.00\kern2pt$\pm$\kern2pt0.00}}{\ALib{{\boldmath\bfseries +0}}{+0}.99\kern2pt$\pm$\kern2pt0.14}} & {\boldmath\bfseries \ALwb{{\boldmath\bfseries +0.00\kern2pt$\pm$\kern2pt0.00}}{\ALib{{\boldmath\bfseries +0}}{+0}.94\kern2pt$\pm$\kern2pt0.11}}\\\addlinespace[2pt]
the recorded Level-1 menu loosened by one common factor & {\boldmath\bfseries \ALwb{{\boldmath\bfseries +0.00\kern2pt$\pm$\kern2pt0.00}}{\ALib{{\boldmath\bfseries +0}}{\ensuremath{-}1}.80\kern2pt$\pm$\kern2pt0.11}} & {\boldmath\bfseries \ALwb{{\boldmath\bfseries +0.00\kern2pt$\pm$\kern2pt0.00}}{\ALib{{\boldmath\bfseries +0}}{\ensuremath{-}2}.37\kern2pt$\pm$\kern2pt0.14}} & {\boldmath\bfseries \ALwb{{\boldmath\bfseries +0.00\kern2pt$\pm$\kern2pt0.00}}{\ALib{{\boldmath\bfseries +0}}{\ensuremath{-}2}.88\kern2pt$\pm$\kern2pt0.10}}\\\addlinespace[2pt]
\textit{total uncertainty of the DHT row} & \ALwb{{\boldmath\bfseries +0.00\kern2pt$\pm$\kern2pt0.00}}{\ALib{{\boldmath\bfseries +0}}{0}.11} & \ALwb{{\boldmath\bfseries +0.00\kern2pt$\pm$\kern2pt0.00}}{\ALib{{\boldmath\bfseries +0}}{0}.13} & \ALwb{{\boldmath\bfseries +0.00\kern2pt$\pm$\kern2pt0.00}}{\ALib{{\boldmath\bfseries +0}}{0}.10}\\\addlinespace[2pt]
\botrule
\end{tabular}
{\removelastskip\vskip3pt\tablefootnotefont\raggedright \textit{Errors: first row, value \ensuremath{\pm} statistical uncertainty \ensuremath{\pm} spread over plane draws \ensuremath{\pm} spread over trainings; other rows, the full uncertainty of the difference.}\par}
\end{table*}

The CMS open-data release behind AXOL1TL provides zero-bias data and simulated signals at 13.6~TeV~\cite{Zenodo:cmsl1t2025}. We use two zero-bias runs of 2025, about 8.4 million crossings recorded as Level-1 trigger objects, and 19 simulated signal families (Tab.~S4). Thresholds are set on one half of the crossings and every result is measured on the other. We rebuild the recorded Level-1 menu seed by seed from the objects, and it reproduces nearly all of the recorded accepts. Of the crossings the recorded menu accepted, among 500,000 zero-bias crossings not used to build it, the rebuilt menu accepts 95.2~\ensuremath{\pm}~0.5~\%. As at the HL-LHC, the reference is that menu loosened to spend the same added rate.

A twentieth signal, h \ensuremath{\rightarrow} aa \ensuremath{\rightarrow} 4b, is the one on which AXOL1TL's released model was chosen, among its many trainings, so we show it too. It is simulated without pileup and overlaid on a recorded crossing, so it mixes data and simulation in one event. We found that using it in training teaches a method to tell data from simulation rather than signal from background, so we hold it out of all training, show it apart, and leave it out of the mean.

\subsection{Method}\label{sec:10.2}

The embedding is trained as at the HL-LHC (Sect.~\ref{sec:3.4}), with two differences: it reads the Level-1 objects, up to 44 objects and 4 energy sums, and maps them to a 16-dimensional sphere. Instead of the tiers of the HL-LHC study, we hold out one signal family at a time: for each family, we train the encoder on all the others, with three seeds, and measure it on the one held out. The background in training is simulated single-neutrino crossings, since a method trained against recorded crossings learns to tell simulation from data. After a scan on these families, we use 16 bits and 20 tables.

\subsection{Capture against the rate}\label{sec:10.3}

\placemark{fig:20}%
\begin{figure*}[p]
\centering
\includegraphics{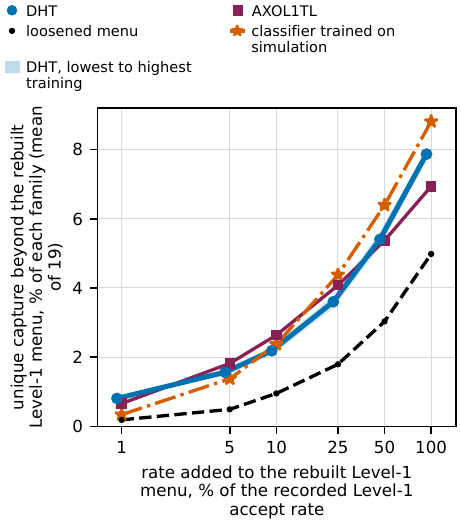}\hfill\includegraphics{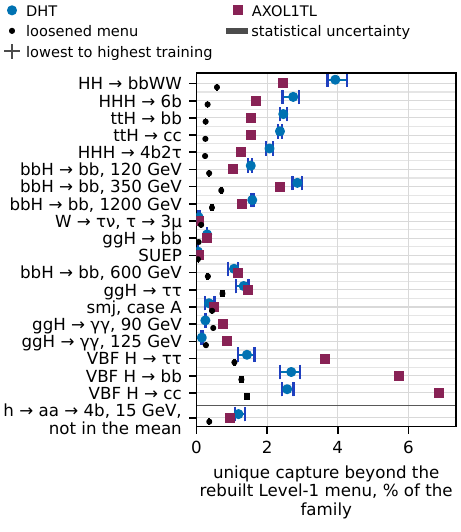}
\caption{Run 3 at Level-1, recorded zero-bias crossings with simulated signals. Left: mean unique capture of the 19 families against the rate added to the rebuilt Level-1 menu, for the DHT, AXOL1TL, the classifier trained on simulation and the loosened menu. The band spans the trainings of the DHT. Right: at 5~\% of the recorded Level-1 accept rate, the capture of each family for the DHT, AXOL1TL and the loosened menu, ordered from the DHT's largest lead to AXOL1TL's. Below the line, h \ensuremath{\rightarrow} aa \ensuremath{\rightarrow} 4b at 15~GeV, which is not in the mean.}
\label{fig:20}
\end{figure*}

As a validation, we check that on recorded data the DHT behaves as in simulation. Fig.~\ref{fig:20}\firstref{fig:20}, left, compares it with three alternatives, against the rate added to the rebuilt Level-1 menu (Table~\ref{tab:12}\firstref{tab:12}).

\begin{enumerate}
\item The Level-1 menu loosened to the same rate. As in simulation, the DHT adds more at every rate, about three times as much at 5~\% of the recorded Level-1 accept rate.
\item A supervised classifier on the same inputs, trained on simulation like the encoder, the counterpart of SC. It is below the DHT at small rates and above it from about 10~\% up.
\item AXOL1TL, the deployed anomaly trigger, as its released model, since we could not reproduce it from its published recipe. It is comparable to the DHT, ahead in the middle of the range and behind at the ends, and each reaches signals the other misses (Fig.~\ref{fig:20}, right): AXOL1TL keeps more of the VBF signals, and the DHT more of those with many b quarks, such as Higgs pairs and triples, ttH and bbH. We did not look into why, for this validation study.
\end{enumerate}

\subsection{Tests on recorded data}\label{sec:10.4}

Recorded data also allows tests that simulation cannot. We run two on the two runs, in the order they were recorded.

\placemark{fig:21}%
\begin{figure*}[p]
\centering
\includegraphics{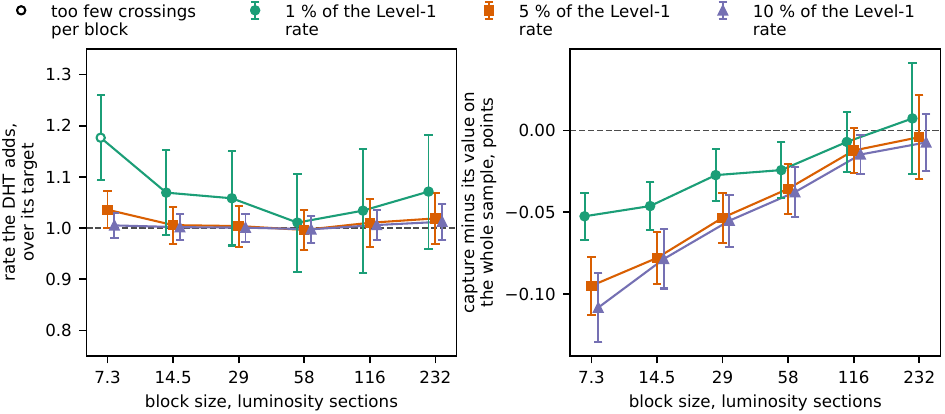}
\caption{Block size on Run 3 data, at 1, 5 and 10~\% of the recorded Level-1 accept rate. Left: the rate the DHT adds, over its target, against the block size in luminosity sections. Right: the capture minus its value on the whole sample, in percentage points.}
\label{fig:21}
\end{figure*}

\begin{enumerate}
\item The update from block to block. A running trigger scores each block with the counts and threshold of the one before (Sect.~\ref{sec:3.2}). Varying the block from 7 to 232 luminosity sections, we find that the rate added holds at its target, and that small blocks lose a little capture. Above about a million crossings per block, the capture no longer depends on the block size (Fig.~\ref{fig:21}\firstref{fig:21}). The HL-LHC simulation agrees, though it is a weaker test, since its sample is much smaller (Tab.~S16).
\item The background prediction of Sect.~\ref{sec:9.4}. Calibrated on half the crossings of each run and tested on the other half, the test for an excess gives false alarms only as often as it is set to, with no dependence on the budget or the block size (Tab.~S17). It has little power here, since the DHT keeps few signal events beyond what the menu takes.
\end{enumerate}

\section{Discussion and conclusions}\label{sec:11}

We proposed density hashing, which estimates the background density from the stream and the signal density from simulation by counting events in hashed cells of a learned representation, and its trigger, the DHT. Our main findings, in the order of the paper, are:

\begin{enumerate}
\item {\boldmath\bfseries The gain beside the standard trigger.} At the HLT, the novelty DHT adds significantly more signal from never-trained processes than loosening the standard menu to the same rate, and at larger budgets it keeps about as much as SC (Sect.~\ref{sec:5}). Its capture spreads widely over trainings, so a deployed trigger needs a procedure for choosing one (Sect.~\ref{sec:5.3}).
\item {\boldmath\bfseries The targeted trigger.} Given a signal model, the same counts give a targeted trigger that comes close to a targeted SC, with no network per signal: one embedding serves every signal, and each enters only as a hashed density (Sect.~\ref{sec:7.1}). On Higgs to invisible, it keeps several times as much as the dedicated lines experiments run today.
\item {\boldmath\bfseries Placement.} A DHT at Level-1, even with optimistic inputs, adds little, and only at larger budgets of the HLT, and it would run in hardware, favouring the DHT at the HLT (Sect.~\ref{sec:6}).
\item {\boldmath\bfseries The estimator.} Of the estimators on the same embedding, the DHT and RS-Hash, which both count in hashed cells, are among those that capture the most, and of those two, only the DHT streams at low cost (Sect.~\ref{sec:8.1}). The DHT also captures more than the angular kernel its counts approximate, which we attribute largely to its score, built to rank rare events rather than to estimate the density without bias.
\item {\boldmath\bfseries Density over thresholds.} On the trigger inputs alone, with the same score and no learning, the DHT gains over loosening the menu at little cost (Sect.~\ref{sec:8.2}).
\item {\boldmath\bfseries The representation.} The contrastive embedding adds significantly more, comparable to a classifier's output for the novelty trigger, and more than it for the targeted trigger (Sect.~\ref{sec:8.2}).
\item {\boldmath\bfseries Searches.} The tables are cheap to keep, and their scores separate signal from background, even in the events the standard menu rejects. Within a signature, the events the DHT adds help a search for some light signals, and the tables can predict the background, in simulation and on Run 3 data. A discovery would still need a more precise background estimate (Sect.~\ref{sec:9}).
\item {\boldmath\bfseries Validation on recorded data.} On CMS Run 3 data at Level-1, the DHT again adds signal beyond the loosened menu at every rate, is comparable to AXOL1TL, and holds its rate when its counts are updated from block to block of a real stream (Sect.~\ref{sec:10}).
\end{enumerate}

We read these results with the limits of the study in mind. The HL-LHC results rest on a fast simulation and an emulated menu, a best effort rather than a validated one (Sect.~\ref{sec:4}), and the simulated background is far smaller than a year of data (Sect.~\ref{sec:9}). The novelty DHT cannot see a signal the embedding places among ordinary events. And the effect of calibration and alignment on the stored counts is not measured.

We proposed density hashing for triggering and searches at the HL-LHC. In each study, it performs comparably to the strongest alternative for that test, and it is the only method we tested that does so across all of them while meeting the requirements of a trigger. This makes it a compelling technique to apply at the HL-LHC.

A natural next step is to run the DHT inside the standard HLT of an experiment. The challenge there is that not every event is fully reconstructed, since an event is rejected as soon as a line fails, whereas the DHT's embedding needs the full event. Two routes may close that gap. Machine-learning reconstruction, already running or in R\&D, such as A-GHOST~\cite{Xiotidis:2026aghost} and MLPF at CMS~\cite{CMS:2026mlpf}, could provide the full event online. Alternatively, the embedding could take as its input the coarser, full-event reconstruction available at Level-1, such as that of the Global Event Processor at ATLAS~\cite{ATLAS:2024gep}.

Larger samples, of zero-bias data and of HL-LHC simulation, would carry this work from the trigger to the searches beyond it. There, the next problems are a precise background estimate~\cite{Mikuni:2026fmsearch} and interpreting an excess, since a density says an event is rare, not what produced it; first methods exist, such as the template fit of ORCA~\cite{Jia:2026pes}. And since the DHT records the density of the untriggered data, it opens the way to searches that combine the trigger and the offline analysis.

\bmhead{Acknowledgements}

This research was supported by the Munich Institute for Astro-, Particle and BioPhysics (MIAPbP) which is funded by the Deutsche Forschungsgemeinschaft (DFG, German Research Foundation) under Germany's Excellence Strategy -- EXC-2094 -- 390783311. The author's work on trigger and machine-learning software that led to this study was supported by the U.S. Department of Energy, Office of Science, Office of High Energy Physics, under award DE-SC0011686.

\bmhead{Use of AI assistants}

This work was carried out with extensive use of AI assistants (Anthropic's Claude Opus 5, 5.5 and 5.6, Claude Sonnet 5 and 5.5, and Claude Fable 5, 5.1 and 5.2, August to December 2026), working within a research harness developed by the author. Building on the author's original code, and under the author's direction, they extended and ran the software for event generation, simulation, training and analysis, wrote and ran the plotting code that produced the figures and tables from the analysis outputs, and carried out cross-checks of the results. The results were checked through dedicated validation procedures, adversarial reviews, and explorations of the results and validation outputs. The narrative, the arguments and the claims of the paper are the author's: the text was dictated and revised by the author over many drafts, with the assistants transcribing, drafting at the author's direction and editing. In accordance with the journal's policy, no AI tool is listed as an author. The author reviewed the results and the text and takes full responsibility for the content of this paper.


\begin{thebibliography}{136}

\bibitem{Rucio:2026Exabyte}
``Rucio crosses the exabyte horizon'', (2026), CERN EP Newsletter, \url{https://ep-news-wp.web.cern.ch/rucio-crosses-exabyte-horizon/}.

\bibitem{deBlas:2025gyz}
J. de Blas et al., ``Physics Briefing Book: Input for the 2026 update of the European Strategy for Particle Physics'', \href{https://arxiv.org/abs/2511.03883}{\mbox{arXiv:2511.03883}}.

\bibitem{CERN:2024Schedule}
M. Lamont, ``Updated schedule for CERN's accelerators'', (2024), CERN news, 4 October 2024, \url{https://home.cern/updated-schedule-cerns-accelerators}.

\bibitem{CERN:2026Courier}
``The LHC completes its third run'', (2026), CERN Courier, 23 July 2026, \url{https://cerncourier.com/a/the-lhc-completes-its-third-run/}.

\bibitem{CERN:2026LS3}
CERN, ``CERN bids farewell to the LHC and enters Long Shutdown 3'', (2026), press release, 29 June 2026, \url{https://home.cern/cern-bids-farewell-to-the-lhc-and-enters-long-shutdown-3/}.

\bibitem{ATLAS:2026HiLumi}
ATLAS Collaboration, ``ATLAS enters the high-luminosity era'', (2026), press statement, 29 June 2026, \url{https://atlas-public.web.cern.ch/Updates/Press-Statement/ATLAS-Enters-HiLumi-Era}.

\bibitem{CMS:2021TDR022}
CMS Collaboration, ``The Phase-2 Upgrade of the CMS Data Acquisition and High Level Trigger'', (2021), \url{https://cds.cern.ch/record/2759072}.

\bibitem{ATLAS:2025eii}
ATLAS, CMS Collaboration, ``Highlights of the HL-LHC physics projections by ATLAS and CMS'', \href{https://arxiv.org/abs/2504.00672}{\mbox{arXiv:2504.00672}}.

\bibitem{Zabi:2020gjd}
CMS Collaboration, ``The Phase-2 Upgrade of the CMS Level-1 Trigger'', CERN-LHCC-2020-004, CMS-TDR-021 (2020).

\bibitem{Tomei:2003.06460}
T. R. Fernandez Perez Tomei (CMS Collaboration), ``The CMS Trigger Upgrade for the HL-LHC'', EPJ Web Conf. 245, 01031 (2020), \href{https://arxiv.org/abs/2003.06460}{\mbox{arXiv:2003.06460}}.

\bibitem{FernandezPerezTomei:2022saj}
T. R. Fernandez Perez Tomei (CMS Collaboration), ``The High-Level Trigger for the CMS Phase-2 Upgrade'', PoS ICHEP2022, 209 (2022), \href{https://arxiv.org/abs/2211.03684}{\mbox{arXiv:2211.03684}}.

\bibitem{Xiotidis:2026versal}
I. Xiotidis et al., ``AMD Versal AI-Engines for fixed latency environments'', Mach. Learn.: Sci. Technol. 7, 055024 (2026), \href{https://arxiv.org/abs/2603.13852}{\mbox{arXiv:2603.13852}}.

\bibitem{H1:2004general}
H1 Collaboration, ``A general search for new phenomena in ep scattering at HERA'', Phys. Lett. B 602, 14 (2004), \href{https://arxiv.org/abs/hep-ex/0408044}{\mbox{arXiv:hep-ex/0408044}}.

\bibitem{CDF:2008vista}
CDF Collaboration, ``Model-Independent and Quasi-Model-Independent Search for New Physics at CDF'', Phys. Rev. D 78, 012002 (2008), \href{https://arxiv.org/abs/0712.1311}{\mbox{arXiv:0712.1311}}.

\bibitem{ATLAS:2018general}
ATLAS Collaboration, ``A strategy for a general search for new phenomena using data-derived signal regions and its application within the ATLAS experiment'', Eur. Phys. J. C 79 (2019) 120, \href{https://arxiv.org/abs/1807.07447}{\mbox{arXiv:1807.07447}}.

\bibitem{CMS:2020music}
CMS Collaboration, ``MUSiC: a model-unspecific search for new physics in proton-proton collisions at \ensuremath{\sqrt{s}} = 13 TeV'', Eur. Phys. J. C 81 (2021) 629, \href{https://arxiv.org/abs/2010.02984}{\mbox{arXiv:2010.02984}}.

\bibitem{Gross:2010qma}
E. Gross and O. Vitells, ``Trial factors for the look elsewhere effect in high energy physics'', Eur. Phys. J. C 70, 525 (2010), \href{https://arxiv.org/abs/1005.1891}{\mbox{arXiv:1005.1891}}.

\bibitem{Nachman:2020anode}
B. Nachman and D. Shih, ``Anomaly Detection with Density Estimation'', Phys. Rev. D 101, 075042 (2020), \href{https://arxiv.org/abs/2001.04990}{\mbox{arXiv:2001.04990}}.

\bibitem{Hallin:2021cathode}
A. Hallin et al., ``Classifying Anomalies THrough Outer Density Estimation (CATHODE)'', Phys. Rev. D 106, 055006 (2022), \href{https://arxiv.org/abs/2109.00546}{\mbox{arXiv:2109.00546}}.

\bibitem{Collins:2018cwolahunt}
J. H. Collins, K. Howe and B. Nachman, ``Anomaly Detection for Resonant New Physics with Machine Learning'', Phys. Rev. Lett. 121, 241803 (2018), \href{https://arxiv.org/abs/1805.02664}{\mbox{arXiv:1805.02664}}.

\bibitem{Kasieczka:2021xcg}
G. Kasieczka et al., ``The LHC Olympics 2020: A Community Challenge for Anomaly Detection in High Energy Physics'', Rept. Prog. Phys. 84, 124201 (2021), \href{https://arxiv.org/abs/2101.08320}{\mbox{arXiv:2101.08320}}.

\bibitem{Belis:2023mqs}
V. Belis, P. Odagiu and T. K. Årrestad, ``Machine Learning for Anomaly Detection in Particle Physics'', Rev. Phys. 12, 100091 (2024), \href{https://arxiv.org/abs/2312.14190}{\mbox{arXiv:2312.14190}}.

\bibitem{ClarkeHall:2026e2e}
N. Clarke Hall et al., ``End-to-end optimisation of HEP triggers'', \href{https://arxiv.org/abs/2603.08428}{\mbox{arXiv:2603.08428}}.

\bibitem{ATLAS:2024trigrun3}
ATLAS Collaboration, ``The ATLAS trigger system for LHC Run 3 and trigger performance in 2022'', JINST 19, P06029 (2024), \href{https://arxiv.org/abs/2401.06630}{\mbox{arXiv:2401.06630}}.

\bibitem{CMS:2024zhe}
CMS Collaboration, ``Enriching the physics program of the CMS experiment via data scouting and data parking'', Phys. Rept. 1115, 678 (2025), \href{https://arxiv.org/abs/2403.16134}{\mbox{arXiv:2403.16134}}.

\bibitem{Aaij:2019rta}
R. Aaij et al., ``A comprehensive real-time analysis model at the LHCb experiment'', JINST 14, P04006 (2019), \href{https://arxiv.org/abs/1903.01360}{\mbox{arXiv:1903.01360}}.

\bibitem{CMS:2026l1scout}
CMS Collaboration, ``Search for heavy long-lived charged particles with level-1 trigger scouting data from proton-proton collisions at \ensuremath{\sqrt{s}} = 13.6 TeV'', Phys. Lett. B 878, 140498 (2026), \href{https://arxiv.org/abs/2601.20063}{\mbox{arXiv:2601.20063}}.

\bibitem{ATLAS:2025tladijet}
ATLAS Collaboration, ``Search for electroweak-scale dijet resonances using trigger-level analysis with the ATLAS detector in 132 fb\ensuremath{^{-1}} of pp collisions at \ensuremath{\sqrt{s}} = 13 TeV'', Phys. Rev. D 112, 092015 (2025), \href{https://arxiv.org/abs/2509.01219}{\mbox{arXiv:2509.01219}}.

\bibitem{Vami:2026cmsad}
T. A. Vami (CMS Collaboration), ``Model-independent searches and anomaly detection at the CMS experiment'', CMS-CR-2026/180, submitted to PoS (ICHEP), \href{https://arxiv.org/abs/2609.31739}{\mbox{arXiv:2609.31739}}.

\bibitem{ATLAS:2025GELATO}
K. Jia and ATLAS Collaboration, ``GELATO: A Generic Event-Level Anomaly detection Trigger for ATLAS'', (2025), Talk at the Fast Machine Learning for Science Conference 2025, \url{https://indico.cern.ch/event/1496673/contributions/6640029/}.

\bibitem{Gonski:2026mlhequpp}
J. Gonski et al., ``Machine Learning on Heterogeneous, Edge, and Quantum Hardware for Particle Physics (ML-HEQUPP)'', PRX Intelligence 1, 021201 (2026), \href{https://arxiv.org/abs/2602.22248}{\mbox{arXiv:2602.22248}}.

\bibitem{ATLAS:2020cwola}
ATLAS Collaboration, ``Dijet resonance search with weak supervision using \ensuremath{\sqrt{s}}=13 TeV pp collisions in the ATLAS detector'', Phys. Rev. Lett. 125, 131801 (2020), \href{https://arxiv.org/abs/2005.02983}{\mbox{arXiv:2005.02983}}.

\bibitem{ATLAS:2023yxh}
ATLAS Collaboration, ``Anomaly detection search for new resonances decaying into a Higgs boson and a generic new particle X in hadronic final states using \ensuremath{\sqrt{s}} = 13 TeV pp collisions with the ATLAS detector'', Phys. Rev. D 108, 052009 (2023), \href{https://arxiv.org/abs/2306.03637}{\mbox{arXiv:2306.03637}}.

\bibitem{ATLAS:2023ae2body}
ATLAS Collaboration, ``Search for new phenomena in two-body invariant mass distributions using unsupervised machine learning for anomaly detection at \ensuremath{\sqrt{s}} = 13 TeV with the ATLAS detector'', Phys. Rev. Lett. 132, 081801 (2024), \href{https://arxiv.org/abs/2307.01612}{\mbox{arXiv:2307.01612}}.

\bibitem{ATLAS:2025wsdijet}
ATLAS Collaboration, ``Weakly supervised anomaly detection for resonant new physics in the dijet final state using proton-proton collisions at \ensuremath{\sqrt{s}}=13 TeV with the ATLAS detector'', Phys. Rev. D 112, 072009 (2025), \href{https://arxiv.org/abs/2502.09770}{\mbox{arXiv:2502.09770}}.

\bibitem{ATLAS:2025svj}
ATLAS Collaboration, ``Search for new physics in final states with semi-visible jets or anomalous signatures using the ATLAS detector'', Phys. Rev. D 112, 012021 (2025), \href{https://arxiv.org/abs/2505.01634}{\mbox{arXiv:2505.01634}}.

\bibitem{ATLAS:2025multilep}
ATLAS Collaboration, ``Search for Beyond the Standard Model physics with anomaly detection in multilepton final states in pp collisions at \ensuremath{\sqrt{s}}=13 TeV with the ATLAS detector'', Eur. Phys. J. C 86, 247 (2026), \href{https://arxiv.org/abs/2508.19778}{\mbox{arXiv:2508.19778}}.

\bibitem{Raine:2022curtains}
J. A. Raine et al., ``CURTAINs for your Sliding Window: Constructing Unobserved Regions by Transforming Adjacent Intervals'', Front. Big Data 6, 899345 (2023), \href{https://arxiv.org/abs/2203.09470}{\mbox{arXiv:2203.09470}}.

\bibitem{Hallin:2022lacathode}
A. Hallin et al., ``Resonant anomaly detection without background sculpting'', Phys. Rev. D 107, 114012 (2023), \href{https://arxiv.org/abs/2210.14924}{\mbox{arXiv:2210.14924}}.

\bibitem{Golling:2022feta}
T. Golling et al., ``FETA: Flow-Enhanced Transportation for Anomaly Detection'', Phys. Rev. D 107, 096025 (2023), \href{https://arxiv.org/abs/2212.11285}{\mbox{arXiv:2212.11285}}.

\bibitem{Das:2023ranode}
R. Das, G. Kasieczka and D. Shih, ``Residual ANODE'', \href{https://arxiv.org/abs/2312.11629}{\mbox{arXiv:2312.11629}}.

\bibitem{Bai:2023nonres}
K. Bai, R. Mastandrea and B. Nachman, ``Non-resonant Anomaly Detection with Background Extrapolation'', JHEP 04, 059 (2024), \href{https://arxiv.org/abs/2311.12924}{\mbox{arXiv:2311.12924}}.

\bibitem{Metodiev:2017cwola}
E. M. Metodiev, B. Nachman and J. Thaler, ``Classification without labels: Learning from mixed samples in high energy physics'', JHEP 10, 174 (2017), \href{https://arxiv.org/abs/1708.02949}{\mbox{arXiv:1708.02949}}.

\bibitem{Andreassen:2020salad}
A. Andreassen, B. Nachman and D. Shih, ``Simulation Assisted Likelihood-free Anomaly Detection'', Phys. Rev. D 101, 095004 (2020), \href{https://arxiv.org/abs/2001.05001}{\mbox{arXiv:2001.05001}}.

\bibitem{Cheng:2508.13566}
C. L. Cheng et al., ``Weakly Supervised Anomaly Detection in Events with a Higgs Boson and Exotic Physics'', Phys. Rev. D 114, 012003 (2026), \href{https://arxiv.org/abs/2508.13566}{\mbox{arXiv:2508.13566}}.

\bibitem{H1:2009general}
H1 Collaboration, ``A General Search for New Phenomena at HERA'', Phys. Lett. B 674, 257 (2009), \href{https://arxiv.org/abs/0901.0507}{\mbox{arXiv:0901.0507}}.

\bibitem{CDF:2009global}
CDF Collaboration, ``Global Search for New Physics with 2.0/fb at CDF'', Phys. Rev. D 79, 011101 (2009), \href{https://arxiv.org/abs/0809.3781}{\mbox{arXiv:0809.3781}}.

\bibitem{DAgnolo:2018cun}
R. T. D'Agnolo and A. Wulzer, ``Learning New Physics from a Machine'', Phys. Rev. D 99, 015014 (2019), \href{https://arxiv.org/abs/1806.02350}{\mbox{arXiv:1806.02350}}.

\bibitem{dAgnolo:2021imperfect}
R. T. d'Agnolo et al., ``Learning New Physics from an Imperfect Machine'', Eur. Phys. J. C 82, 275 (2022), \href{https://arxiv.org/abs/2111.13633}{\mbox{arXiv:2111.13633}}.

\bibitem{Park:2020quak}
S. E. Park et al., ``Quasi anomalous knowledge: searching for new physics with embedded knowledge'', JHEP 06, 030 (2021), \href{https://arxiv.org/abs/2011.03550}{\mbox{arXiv:2011.03550}}.

\bibitem{CMS:2024adijet}
CMS Collaboration, ``Model-agnostic search for dijet resonances with anomalous jet substructure in proton-proton collisions at \ensuremath{\sqrt{s}} = 13 TeV'', Rep. Prog. Phys. 88, 067802 (2025), \href{https://arxiv.org/abs/2412.03747}{\mbox{arXiv:2412.03747}}.

\bibitem{CMS:2025mlgdijet}
CMS Collaboration, ``Machine-learning techniques for model-independent searches in dijet final states'', Mach. Learn.: Sci. Technol. 7, 045008 (2026), \href{https://arxiv.org/abs/2512.20395}{\mbox{arXiv:2512.20395}}.

\bibitem{Vaselli:2026fad}
F. Vaselli et al., ``It's not a FAD: first results in using Flows for unsupervised Anomaly Detection at 40 MHz at the Large Hadron Collider'', Mach. Learn.: Sci. Technol. 7, 025052 (2026), \href{https://arxiv.org/abs/2508.11594}{\mbox{arXiv:2508.11594}}.

\bibitem{Tahseen:2026distil}
T. P. A. Tahseen et al., ``Distilling Normalizing Flows for Real-Time Anomaly Detection at the LHC'', \href{https://arxiv.org/abs/2608.19912}{\mbox{arXiv:2608.19912}}.

\bibitem{Govorkova:2021hqu}
E. Govorkova et al., ``LHC physics dataset for unsupervised New Physics detection at 40 MHz'', Sci. Data 9, 118 (2022), \href{https://arxiv.org/abs/2107.02157}{\mbox{arXiv:2107.02157}}.

\bibitem{Bergh:2026openlab}
J. Bergh, P. Mart\'inez Su\'arez and S. Veneziano, ``Low latency anomaly detection for the ATLAS trigger system'', (2026), CERN openlab report, Zenodo, doi:10.5281/zenodo.22045281.

\bibitem{Abson:2026mnp}
J. Abson et al., ``Knowledge Distillation of a Normalising Flow for Real-Time Anomaly Detection at LHC Level-1 Trigger'', \href{https://arxiv.org/abs/2609.15295}{\mbox{arXiv:2609.15295}}.

\bibitem{Cohen:2026chop}
M. Cohen et al., ``Chopping and distilling variational autoencoders for real-time anomaly detection in high energy physics'', \href{https://arxiv.org/abs/2606.14857}{\mbox{arXiv:2606.14857}}.

\bibitem{Gerlach:2025kd}
L. Gerlach, E. Kauffman and A. Mallampalli, ``Evaluation of Novel Fast Machine Learning Algorithms for Knowledge-Distillation-Based Anomaly Detection at CMS'', \href{https://arxiv.org/abs/2510.15672}{\mbox{arXiv:2510.15672}}.

\bibitem{Gerlach:2025lgn}
L. Gerlach et al., ``Rapid Inference of Logic Gate Neural Networks for Anomaly Detection in High Energy Physics'', \href{https://arxiv.org/abs/2511.01908}{\mbox{arXiv:2511.01908}}.

\bibitem{Butter:2022ephemeral}
A. Butter et al., ``Ephemeral Learning -- Augmenting Triggers with Online-Trained Normalizing Flows'', SciPost Phys. 13, 087 (2022), \href{https://arxiv.org/abs/2202.09375}{\mbox{arXiv:2202.09375}}.

\bibitem{Emami:2026zhi}
S. Emami et al., ``Towards a self-driving trigger at the LHC: adaptive response in real time'', Mach. Learn.: Sci. Technol. 7, 030501 (2026), \href{https://arxiv.org/abs/2601.08910}{\mbox{arXiv:2601.08910}}.

\bibitem{Ding:2026rltrigger}
Z. Ding et al., ``Learning to Trigger: Reinforcement Learning at the Large Hadron Collider'', \href{https://arxiv.org/abs/2606.23993}{\mbox{arXiv:2606.23993}}.

\bibitem{Mikuni:2021online}
V. Mikuni, B. Nachman and D. Shih, ``Online-compatible Unsupervised Non-resonant Anomaly Detection'', Phys. Rev. D 105, 055006 (2022), \href{https://arxiv.org/abs/2111.06417}{\mbox{arXiv:2111.06417}}.

\bibitem{Metzger:2025ecl}
K. Metzger et al., ``Anomaly-preserving contrastive neural embeddings for end-to-end model-independent searches at the LHC'', Phys. Rev. D 112, 072011 (2025), \href{https://arxiv.org/abs/2502.15926}{\mbox{arXiv:2502.15926}}.

\bibitem{BrightThonney:2025autoscidact}
S. Bright-Thonney et al., ``AutoSciDACT: Automated Scientific Discovery through Contrastive Embedding and Hypothesis Testing'', \href{https://arxiv.org/abs/2510.21935}{\mbox{arXiv:2510.21935}}.

\bibitem{Dillon:2023zac}
B. M. Dillon et al., ``Anomalies, representations, and self-supervision'', SciPost Phys. Core 7, 056 (2024), \href{https://arxiv.org/abs/2301.04660}{\mbox{arXiv:2301.04660}}.

\bibitem{Genovese:2026localdiag}
D. Genovese et al., ``Local Diagnostics of Learned Event Representations for Anomaly Detection at the HL-LHC'', \href{https://arxiv.org/abs/2610.13437}{\mbox{arXiv:2610.13437}}.

\bibitem{Li:2026azw}
R. Li, B. Nachman and D. Noll, ``Signal-Aware Contrastive Latent Spaces for Anomaly Detection'', \href{https://arxiv.org/abs/2603.25794}{\mbox{arXiv:2603.25794}}.

\bibitem{Scheuller:2026aidascout}
K. Ulmer et al., ``AI-Inclusive Discovery of Anomalies in Scouting (AIDA-Scout)'', (2026), Talk by E. Scheuller, ``Anomaly detection on L1 Scouting'', LHC BSM Working Group general meeting, CERN, 20 October 2026.

\bibitem{Ardino:2023l1ds}
R. Ardino et al., ``A 40 MHz Level-1 trigger scouting system for the CMS Phase-2 upgrade'', Nucl. Instrum. Meth. A 1047, 167805 (2023).

\bibitem{Meschi:2025l1ds}
E. Meschi (CMS Collaboration), ``The CMS Level-1 Trigger Data Scouting system for the HL-LHC upgrade'', in PoS(ICHEP2024), pp. 864 (2024), doi:10.22323/1.476.0864.

\bibitem{Jia:2026pes}
H. Jia, S. Addepalli and J. Gonski, ``Contrastive Learning for Interpretable Anomaly Detection at Collider Experiments'', \href{https://arxiv.org/abs/2608.13652}{\mbox{arXiv:2608.13652}}.

\bibitem{ClarkeHall:2025oiz}
N. Clarke Hall and N. Konstantinidis, ``DECADE: Decorrelated anomaly detection triggers to enhance the low-mass discovery potential of the LHC'', \href{https://arxiv.org/abs/2508.10224}{\mbox{arXiv:2508.10224}}.

\bibitem{Dillon:2021jetclr}
B. M. Dillon et al., ``Symmetries, Safety, and Self-Supervision'', SciPost Phys. 12, 188 (2022), \href{https://arxiv.org/abs/2108.04253}{\mbox{arXiv:2108.04253}}.

\bibitem{Dillon:2022ssad}
B. M. Dillon, R. Mastandrea and B. Nachman, ``Self-supervised Anomaly Detection for New Physics'', Phys. Rev. D 106, 056005 (2022), \href{https://arxiv.org/abs/2205.10380}{\mbox{arXiv:2205.10380}}.

\bibitem{Favaro:2023darkclr}
L. Favaro et al., ``Semi-visible jets, energy-based models, and self-supervision'', SciPost Phys. 18, 042 (2025), \href{https://arxiv.org/abs/2312.03067}{\mbox{arXiv:2312.03067}}.

\bibitem{Gandrakota:2024ruu}
A. Gandrakota et al., ``Robust anomaly detection for particle physics using multi-background representation learning'', Mach. Learn.: Sci. Technol. 5, 035082 (2024), \href{https://arxiv.org/abs/2401.08777}{\mbox{arXiv:2401.08777}}.

\bibitem{Tong:2026covclr}
S. Tong, P. Harris and G. Grosso, ``Covariant Contrastive Learning for Uncertainty-Aware Anomaly Detection'', \href{https://arxiv.org/abs/2609.35755}{\mbox{arXiv:2609.35755}}.

\bibitem{Bardes:2021vicreg}
A. Bardes, J. Ponce and Y. LeCun, ``VICReg: Variance-Invariance-Covariance Regularization for Self-Supervised Learning'', \href{https://arxiv.org/abs/2105.04906}{\mbox{arXiv:2105.04906}}.

\bibitem{TechStudent24:axol1tl}
dc250601, ``TechStudent24: AXOL1TL-Training (AXOL1TL version 5 training code)'', \url{https://github.com/dc250601/TechStudent24}.

\bibitem{Golling:2024mpm}
T. Golling et al., ``Masked Particle Modeling on Sets: Towards Self-Supervised High Energy Physics Foundation Models'', Mach. Learn.: Sci. Technol. 5, 035074 (2024), \href{https://arxiv.org/abs/2401.13537}{\mbox{arXiv:2401.13537}}.

\bibitem{Harris:2024rs3l}
P. Harris et al., ``Re-Simulation-based Self-Supervised Learning for Pre-Training Foundation Models'', Phys. Rev. D 111, 032010 (2025), \href{https://arxiv.org/abs/2403.07066}{\mbox{arXiv:2403.07066}}.

\bibitem{Birk:2024omnijet}
J. Birk, A. Hallin and G. Kasieczka, ``OmniJet-\ensuremath{\alpha}: The first cross-task foundation model for particle physics'', Mach. Learn.: Sci. Technol. 5, 035031 (2024), \href{https://arxiv.org/abs/2403.05618}{\mbox{arXiv:2403.05618}}.

\bibitem{Hsu:2026evenet}
T.-H. Hsu et al., ``Foundation model for particle collision data analysis'', Nature Mach. Intell. 8, 1682 (2026), \href{https://arxiv.org/abs/2601.17126}{\mbox{arXiv:2601.17126}}.

\bibitem{Sun:2022knn}
Y. Sun et al., ``Out-of-Distribution Detection with Deep Nearest Neighbors'', in Proceedings of the 39th International Conference on Machine Learning, PMLR 162 (2022), \href{https://arxiv.org/abs/2204.06507}{\mbox{arXiv:2204.06507}}.

\bibitem{Bergman:2020dn2}
L. Bergman, N. Cohen and Y. Hoshen, ``Deep Nearest Neighbor Anomaly Detection'', \href{https://arxiv.org/abs/2002.10445}{\mbox{arXiv:2002.10445}}.

\bibitem{Lee:2018mahalanobis}
K. Lee et al., ``A Simple Unified Framework for Detecting Out-of-Distribution Samples and Adversarial Attacks'', in Advances in Neural Information Processing Systems 31 (NeurIPS 2018) (2018), \href{https://arxiv.org/abs/1807.03888}{\mbox{arXiv:1807.03888}}.

\bibitem{Sehwag:2021ssd}
V. Sehwag, M. Chiang and P. Mittal, ``SSD: A Unified Framework for Self-Supervised Outlier Detection'', in International Conference on Learning Representations (ICLR 2021) (2021), \href{https://arxiv.org/abs/2103.12051}{\mbox{arXiv:2103.12051}}.

\bibitem{Ruff:2018deepsvdd}
L. Ruff et al., ``Deep One-Class Classification'', in Proceedings of the 35th International Conference on Machine Learning, PMLR 80 (2018).

\bibitem{Tack:2020csi}
J. Tack et al., ``CSI: Novelty Detection via Contrastive Learning on Distributionally Shifted Instances'', in Advances in Neural Information Processing Systems 33 (NeurIPS 2020) (2020), \href{https://arxiv.org/abs/2007.08176}{\mbox{arXiv:2007.08176}}.

\bibitem{Liu:2008iforest}
F. T. Liu, K. M. Ting and Z.-H. Zhou, ``Isolation Forest'', in 2008 Eighth IEEE International Conference on Data Mining, pp. 413--422 (2008), doi:10.1109/ICDM.2008.17.

\bibitem{Tan:2011hstrees}
S. C. Tan, K. M. Ting and T. F. Liu, ``Fast Anomaly Detection for Streaming Data'', in Proceedings of the Twenty-Second International Joint Conference on Artificial Intelligence (2011), \url{https://www.ijcai.org/Proceedings/11/Papers/254.pdf}.

\bibitem{Manzoor:2018xstream}
E. Manzoor, H. Lamba and L. Akoglu, ``xStream: Outlier Detection in Feature-Evolving Data Streams'', in Proceedings of the 24th ACM SIGKDD International Conference on Knowledge Discovery and Data Mining, pp. 1963--1972 (2018), doi:10.1145/3219819.3220107.

\bibitem{Sathe:2016rshash}
S. Sathe and C. C. Aggarwal, ``Subspace Outlier Detection in Linear Time with Randomized Hashing'', in 2016 IEEE 16th International Conference on Data Mining (ICDM), pp. 459--468 (2016), doi:10.1109/ICDM.2016.0057.

\bibitem{Indyk:1998ann}
P. Indyk and R. Motwani, ``Approximate nearest neighbors: towards removing the curse of dimensionality'', in Proceedings of the 30th Annual ACM Symposium on Theory of Computing (STOC '98), pp. 604--613 (1998), doi:10.1145/276698.276876.

\bibitem{Charikar:2002simhash}
M. S. Charikar, ``Similarity estimation techniques from rounding algorithms'', in Proceedings of the 34th Annual ACM Symposium on Theory of Computing (STOC '02), pp. 380--388 (2002), doi:10.1145/509907.509965.

\bibitem{Datar:2004pstable}
M. Datar et al., ``Locality-sensitive hashing scheme based on p-stable distributions'', in Proceedings of the 20th Annual Symposium on Computational Geometry (SCG '04), pp. 253--262 (2004), doi:10.1145/997817.997857.

\bibitem{Luo:2018ace}
C. Luo and A. Shrivastava, ``Arrays of (Locality-Sensitive) Count Estimators (ACE): Anomaly Detection on the Edge'', in Proceedings of the 2018 World Wide Web Conference (WWW '18), pp. 1439--1448 (2018), \href{https://arxiv.org/abs/1706.06664}{\mbox{arXiv:1706.06664}}.

\bibitem{Coleman:2020race}
B. Coleman and A. Shrivastava, ``Sub-linear RACE Sketches for Approximate Kernel Density Estimation on Streaming Data'', in Proceedings of the 2020 World Wide Web Conference (WWW '20) (2020), \href{https://arxiv.org/abs/1912.02283}{\mbox{arXiv:1912.02283}}.

\bibitem{Rastogi:2020US10778707}
R. Rastogi, ``Outlier detection for streaming data using locality sensitive hashing'', (2020), \url{https://patents.google.com/patent/US10778707}.

\bibitem{Coleman:2022onepass}
B. Coleman et al., ``One-Pass Diversified Sampling with Application to Terabyte-Scale Genomic Sequence Streams'', in Proceedings of the 39th International Conference on Machine Learning, PMLR 162, pp. 4202--4218 (2022), \url{https://proceedings.mlr.press/v162/coleman22a.html}.

\bibitem{Zhang:2018dbslsh}
X. Zhang et al., ``Density Biased Sampling with Locality Sensitive Hashing for Outlier Detection'', in Web Information Systems Engineering (WISE 2018), LNCS 11234 (2018), doi:\href{https://doi.org/10.1007/978-3-030-02925-8_19}{10.1007/978-3-030-02925-8{\ttfamily\char95}19}.

\bibitem{Amrouche:2021tlm}
S. Amrouche et al., ``Hashing and metric learning for charged particle tracking'', in 33rd Annual Conference on Neural Information Processing Systems (2021), \href{https://arxiv.org/abs/2101.06428}{\mbox{arXiv:2101.06428}}.

\bibitem{Miao:2024oqy}
S. Miao et al., ``Locality-Sensitive Hashing-Based Efficient Point Transformer with Applications in High-Energy Physics'', \href{https://arxiv.org/abs/2402.12535}{\mbox{arXiv:2402.12535}}.

\bibitem{Govil:2025hept}
S. Govil et al., ``Locality-Sensitive Hashing-Based Efficient Point Transformer for Charged Particle Reconstruction'', \href{https://arxiv.org/abs/2510.07594}{\mbox{arXiv:2510.07594}}.

\bibitem{Miao:2026heptv2}
S. Miao et al., ``HEPTv2: End-to-End Efficient Point Transformer for Charged Particle Reconstruction'', \href{https://arxiv.org/abs/2606.20437}{\mbox{arXiv:2606.20437}}.

\bibitem{Jawahar:2025phaze}
P. Jawahar, C. Doglioni and M. Pierini, ``Knowledge is Overrated: A zero-knowledge machine learning and cryptographic hashing-based framework for verifiable, low latency inference at the LHC'', \href{https://arxiv.org/abs/2511.12592}{\mbox{arXiv:2511.12592}}.

\bibitem{Duarte:2018ite}
J. Duarte et al., ``Fast inference of deep neural networks in FPGAs for particle physics'', \href{https://arxiv.org/abs/1804.06913}{\mbox{arXiv:1804.06913}}.

\bibitem{Aaij:2019zbu}
R. Aaij et al., ``Allen: A high level trigger on GPUs for LHCb'', Comput. Softw. Big Sci. 4, 7 (2020), \href{https://arxiv.org/abs/1912.09161}{\mbox{arXiv:1912.09161}}.

\bibitem{Bocci:2020pmi}
A. Bocci et al., ``Heterogeneous reconstruction of tracks and primary vertices with the CMS pixel tracker'', Front. Big Data 3, 601728 (2020), \href{https://arxiv.org/abs/2008.13461}{\mbox{arXiv:2008.13461}}.

\bibitem{Xiotidis:2026aghost}
I. Xiotidis et al., ``A-GHOST: High-rate streaming of trigger-level data to programmable GPU inference'', JINST 21, P12004 (2026), \href{https://arxiv.org/abs/2610.01761}{\mbox{arXiv:2610.01761}}.

\bibitem{Baldi:2014kfa}
P. Baldi, P. Sadowski and D. Whiteson, ``Searching for Exotic Particles in High-Energy Physics with Deep Learning'', Nature Commun. 5, 4308 (2014), \href{https://arxiv.org/abs/1402.4735}{\mbox{arXiv:1402.4735}}.

\bibitem{ATLAS:2306.09738}
ATLAS Collaboration, ``Fast b-tagging at the high-level trigger of the ATLAS experiment in LHC Run 3'', JINST 18, P11006 (2023), \href{https://arxiv.org/abs/2306.09738}{\mbox{arXiv:2306.09738}}.

\bibitem{Scaling:2602.15781}
M. Vigl et al., ``Neural Scaling Laws for Boosted Jet Tagging'', \href{https://arxiv.org/abs/2602.15781}{\mbox{arXiv:2602.15781}}.

\bibitem{Scaling:2607.23377}
J.-L. Uslu, B. Nachman and C. R\'e, ``Predict before you train: Scaling Laws for particle physics foundation models'', \href{https://arxiv.org/abs/2607.23377}{\mbox{arXiv:2607.23377}}.

\bibitem{Neyman:1933}
J. Neyman and E. S. Pearson, ``On the problem of the most efficient tests of statistical hypotheses'', Phil. Trans. Roy. Soc. Lond. A 231, 289 (1933).

\bibitem{Finke:2021aeoad}
T. Finke et al., ``Autoencoders for unsupervised anomaly detection in high energy physics'', JHEP 06, 161 (2021), \href{https://arxiv.org/abs/2104.09051}{\mbox{arXiv:2104.09051}}.

\bibitem{Fraser:2021lxm}
K. Fraser et al., ``Challenges for unsupervised anomaly detection in particle physics'', JHEP 03, 066 (2022), \href{https://arxiv.org/abs/2110.06948}{\mbox{arXiv:2110.06948}}.

\bibitem{AbreuDeSouza:2025untunable}
F. Abreu de Souza et al., ``Sensitivity to New Physics Phenomena in Anomaly Detection: A Study of Untunable Hyperparameters'', Phys. Rev. D 113, 035003 (2026), \href{https://arxiv.org/abs/2505.13228}{\mbox{arXiv:2505.13228}}.

\bibitem{Hein:2025argos}
M. Hein et al., ``How to pick the best anomaly detector?'', Phys. Rev. D 114, 014034 (2026), \href{https://arxiv.org/abs/2511.14832}{\mbox{arXiv:2511.14832}}.

\bibitem{Amram:2026review}
O. Amram, M. Letizia and M. Kuusela, ``Model-Agnostic Signal Discovery with Machine Learning: Bridging the Gap Between Theory and Practice'', \href{https://arxiv.org/abs/2605.31103}{\mbox{arXiv:2605.31103}}.

\bibitem{Lee:2018settransformer}
J. Lee et al., ``Set Transformer: A Framework for Attention-based Permutation-Invariant Neural Networks'', \href{https://arxiv.org/abs/1810.00825}{\mbox{arXiv:1810.00825}}.

\bibitem{Khosla:2020supcon}
P. Khosla et al., ``Supervised Contrastive Learning'', \href{https://arxiv.org/abs/2004.11362}{\mbox{arXiv:2004.11362}}.

\bibitem{Alwall:2014mg5amc}
J. Alwall et al., ``The automated computation of tree-level and next-to-leading order differential cross sections, and their matching to parton shower simulations'', JHEP 07, 079 (2014), \href{https://arxiv.org/abs/1405.0301}{\mbox{arXiv:1405.0301}}.

\bibitem{Bierlich:2022pythia83}
C. Bierlich et al., ``A comprehensive guide to the physics and usage of PYTHIA 8.3'', SciPost Phys. Codebases 8 (2022), \href{https://arxiv.org/abs/2203.11601}{\mbox{arXiv:2203.11601}}.

\bibitem{deFavereau:2014delphes3}
J. de Favereau et al., ``DELPHES 3, A modular framework for fast simulation of a generic collider experiment'', JHEP 02, 057 (2014), \href{https://arxiv.org/abs/1307.6346}{\mbox{arXiv:1307.6346}}.

\bibitem{Apollinari:1705.08830}
G. Apollinari et al., ``High Luminosity Large Hadron Collider HL-LHC'', CERN Yellow Rep. (2015), \href{https://arxiv.org/abs/1705.08830}{\mbox{arXiv:1705.08830}}.

\bibitem{CMS:2022qva}
CMS Collaboration, ``Search for invisible decays of the Higgs boson produced via vector boson fusion in proton-proton collisions at \ensuremath{\sqrt{s}} = 13 TeV'', Phys. Rev. D 105, 092007 (2022), \href{https://arxiv.org/abs/2201.11585}{\mbox{arXiv:2201.11585}}.

\bibitem{Summers:2023l1jets}
S. Summers, I. Bestintzanos and G. Petrucciani, ``Reconstructing jets in the Phase-2 upgrade of the CMS Level-1 Trigger with a seeded cone algorithm'', EPJ Web Conf. 295, 02024 (2024), \href{https://arxiv.org/abs/2310.08062}{\mbox{arXiv:2310.08062}}.

\bibitem{Mikuni:2026fmsearch}
V. Mikuni and B. Nachman, ``Searching for Anomalies with Foundation Models'', \href{https://arxiv.org/abs/2603.23593}{\mbox{arXiv:2603.23593}}.

\bibitem{Hein:2512.13787}
M. Hein, B. Nachman and D. Shih, ``Look everywhere effects in anomaly detection'', \href{https://arxiv.org/abs/2512.13787}{\mbox{arXiv:2512.13787}}.

\bibitem{Araz:2606.13780}
J. Y. Araz and M. Spannowsky, ``Conformal calibration and look-elsewhere effect in anomaly detection for new-physics searches'', \href{https://arxiv.org/abs/2606.13780}{\mbox{arXiv:2606.13780}}.

\bibitem{Zenodo:cmsl1t2025}
CMS Collaboration, ``Trigger Anomaly Detection for New Physics at the Large Hadron Collider'', (2026), doi:10.5281/zenodo.21787779.

\bibitem{CMS:2026mlpf}
CMS Collaboration, ``Full event interpretation with machine-learning-based particle-flow reconstruction in the CMS detector'', Eur. Phys. J. C 86, 1025 (2026), \href{https://arxiv.org/abs/2601.17554}{\mbox{arXiv:2601.17554}}.

\bibitem{ATLAS:2024gep}
Z. Jiang et al., ``Machine learning evaluation in the Global Event Processor FPGA for the ATLAS trigger upgrade'', JINST 19, P05031 (2024), \href{https://arxiv.org/abs/2406.12875}{\mbox{arXiv:2406.12875}}.

\end{thebibliography}
\end{document}